\pdfoutput=1
\documentclass[11pt]{article}
\usepackage[a4paper,margin=2.5cm]{geometry}
\usepackage[utf8]{inputenc}
\usepackage[T1]{fontenc}
\usepackage{lmodern}
\usepackage{amsmath,amssymb}
\usepackage{braket}
\usepackage{graphicx}
\usepackage{booktabs}
\usepackage{threeparttable}
\usepackage{cite}
\usepackage{setspace}
\usepackage{xcolor}
\usepackage[raggedright]{titlesec}
\usepackage[font={footnotesize,stretch=1.0},labelfont=bf,singlelinecheck=false]{caption}
\usepackage[hidelinks]{hyperref}
\hypersetup{pdftitle={Sequential LOCC Operation of Networked Quantum Batteries: Ising Criticality and Coherent versus Dissipative Feedback}}
\graphicspath{{figures/}}

\makeatletter\@secpenalty=0\makeatother %
\def\HasanAffil{}%
\begin{document}

\begin{center}
{\LARGE\bfseries Sequential LOCC Operation of Networked Quantum Batteries: Ising Criticality and Coherent versus Dissipative Feedback\par}

\vspace{1.2em}
Md Shoyib Hassan\textsuperscript{1,*} and Hasibul Hasan\ifx\HasanAffil\empty\else\textsuperscript{2}\fi

\vspace{0.6em}
{\small
\textsuperscript{1}Department of Electrical and Computer Engineering, North South University, Dhaka, Bangladesh\\
\ifx\HasanAffil\empty\else\textsuperscript{2}\HasanAffil\\\fi
\textsuperscript{*}Corresponding author. E-mail: \href{mailto:shoyib.hassan@northsouth.edu}{shoyib.hassan@northsouth.edu}\par}
\end{center}

\vspace{0.6em}

\vspace{0.6em}
\noindent\textbf{Abstract}

\noindent{}Networks of two-qubit quantum-energy-teleportation cells, prepared in the top eigenstate of the coupled Hamiltonian (fully charged) and operated by one-way local operations and classical communication (LOCC), are analyzed for path, star and ring topologies. Path and ring networks map exactly onto a dimerized transverse-field Ising chain, so the fully charged state has an Ising transition at a critical intercell coupling; equal field and couplings lie in the ordered phase. In this protocol class, sequential schedules reduce to information patterns, receiver operations that ignore the outcomes never raise a local energy, and the optimal feedback given neighboring outcomes is a closed-form measure-and-prepare map. Up to the critical point, where the fully charged state is unique, coherent own-outcome feedback falls to \ensuremath{29.95}\,\% of the single-cell optimum at criticality, whereas dissipative neighbor-outcome feedback retains \ensuremath{77.75}\,\% (bulk, equal field and intracell coupling). An exact identity assigns the coherent--dissipative difference on the same outcomes to conditional-state impurity. Above the critical point, the results depend on whether the state is a parity-cat eigenstate or symmetry broken. Noise-model simulations of a preparation-independent witness indicate that the communication advantage of one cell could be certified under explicit assumptions, but not yet that of a coupled network.

{}\section{Introduction}\label{sec:intro}

Quantum batteries are quantum systems that store energy and can exploit collective effects and correlations during charging and discharging \cite{AlickiFannes2013,Binder2015,Campaioli2017,Ferraro2018,Andolina2019,Campaioli2024RMP,Ferraro2026NRP}. Most of this work concerns global or collective dynamics, which are also required for an extensive charging advantage \cite{Gyhm2022}, and energy-storage experiments now exist on several platforms \cite{Quach2022,Hu2022,JoshiMahesh2022,Hu2026}. Nodes that are controlled separately, however, are restricted to local operations and classical communication (LOCC). What such operations can achieve is shaped by passivity \cite{PuszWoronowicz1978,Lenard1978}, by strong local passivity \cite{FreyFunoHotta2014,Alhambra2019}, and by the correlations that measurement outcomes make usable \cite{Francica2017}.

Quantum energy teleportation (QET) is the standard LOCC protocol of this kind \cite{Hotta2008PLA,Hotta2009JPSJ,Hotta2011review}. In the ground state of an interacting Hamiltonian, a receiver, Bob, cannot lower the energy with any operation on his own qubit. Once a sender, Alice, measures her qubit and communicates the outcome, Bob's conditional operation lowers his local energy, although only a classical bit travels between them. QET-type protocols have been implemented on nuclear magnetic resonance and superconducting platforms \cite{RodriguezBriones2023,Ikeda2023PRApplied}.

Hotta and Ikeda applied the mirror of this protocol, $H\to-H$, to a battery \cite{HottaIkeda2025}. The ground state of the QET model becomes the top eigenstate of a two-qubit cell, and Alice's measurement followed by Bob's conditional rotation raises Bob's local energy, with the coupling term assigned to Bob, above its value in that eigenstate. Two terms are used strictly throughout this article: \emph{fully charged} denotes the top eigenstate of the complete Hamiltonian, and \emph{supercharging} denotes an offset-free rise of a local energy above its fully charged value. Supercharging is a local statement. The total energy falls, because no operation can raise the energy of a top eigenstate, and Bob's control field supplies the energy that his qubit gains. In an isolated cell the Hotta--Ikeda rotation is optimal and reaches the same gain as a measure-and-prepare map; this coincidence does not generally survive in a coupled network.

Networks raise questions that a single cell cannot answer. Topology has been studied for battery networks under unitary or dissipative dynamics \cite{Liu2026PRA,Wang2026PRA,Cavazzoni2026,Sarkis2026}. Results that combine LOCC and topology concern state transformations \cite{SpeeKraft2024}, charge teleportation in star and chain ground states \cite{YonaOz2026}, and one-to-many QET \cite{Ikeda2024hyperbolic}. Measurement feedback has also been used to enhance battery capacity, including in a chain network built by entanglement swapping \cite{Long2026PLA,Zhang2024PRA,Yang2023}. Here, by contrast, the cells are coupled by Hamiltonian bonds, so that the fully charged state is the top eigenstate of the coupled network, and the question is how path, star and ring topologies shape its one-way LOCC operation.

Three shortcuts fail in this setting. First, a product of single-cell top states is not fully charged once the bonds are on: it is not an eigenstate, and for $N=4$ cells with equal couplings its overlap with the exact top eigenstate is only \ensuremath{0.466}, \ensuremath{0.311}\ and \ensuremath{0.448}\ for path, ring and star networks. Second, a single random measurement record does not characterize a protocol, because rankings read from single records can differ from the outcome-averaged ones. Third, a rise in a receiver's local energy is not energy extraction: local unitaries without communication discharge a fully charged cell by more than this LOCC protocol does, so the meaningful figure of merit is the communication advantage in the receiver's local energy.

This article analyzes networks of Hotta--Ikeda cells with field $h$, intracell coupling $k$ and intercell bonds of strength $g$, in the class of one-way LOCC protocols in which Alice qubits are measured in the $X$ basis and Bob qubits receive classical feedback. All reported gains are outcome averaged. Section~\ref{sec:model} shows that path and ring networks map exactly onto a dimerized transverse-field Ising chain, so that the standard bond-alternating transition \cite{LSM1961,Pfeuty1970,Perk1975} appears in the fully charged state at $g_c=h^2/(2k)$ and equal couplings $g=h=k$ lie at $g/g_c=\ensuremath{2}$, inside the ordered phase; QET signals of criticality in other models \cite{Ikeda2023AVS,Ikeda2023PRD,Haque2026} and unitary charging of dimerized chains \cite{Grazi2024PRL,Grazi2025Symmetry} are the closest precedents. Section~\ref{sec:locc} collects elementary but useful structural results: sequential schedules reduce to information patterns, receiver operations that ignore the outcomes never raise a local energy, and the optimal feedback given the neighboring outcomes is a closed-form measure-and-prepare map. Section~\ref{sec:transition} contains the main result, stated for $0\le g\le g_c$, where the fully charged state is unique. At $g_c$, in the bulk and for $h=k=1$, coherent feedback retains \ensuremath{29.95}\,\% of the single-cell optimum with the cell's own outcome and \ensuremath{47.92}\,\% with the neighboring outcomes, whereas dissipative (measure-and-prepare) feedback on the neighboring outcomes retains \ensuremath{77.75}\,\%. An exact identity assigns the difference between the last two values to the impurity of the receiver's conditional states. For $g>g_c$ the results depend on whether the state is the exact parity-cat eigenstate or a symmetry-broken (SB) state, and both are reported. Section~\ref{sec:topology} uses exact diagonalization (ED) up to $N=\ensuremath{8}$, together with free-fermion and reduced star calculations, to show that topology acts through the local environment of each receiver. Section~\ref{sec:product} quantifies what the product-state model gets wrong. Section~\ref{sec:hardware} introduces a preparation-independent witness of the communication advantage and a dynamic-circuit \cite{Corcoles2021} error budget; these results are simulations with noise models and fake backends, and they delimit what could be certified: one cell, under explicit assumptions, but not yet a network near the critical coupling. Section~\ref{sec:discussion} discusses implications and limitations, and Section~\ref{sec:conclusion} concludes.

Related QET studies from the same group concern ground-state protocols on superconducting hardware \cite{Hassan2026AQT,Khan2025}.
{}\section{Model and the Fully Charged Network State}\label{sec:model}

\subsection{Single Cell}\label{sec:model-cell}

Each cell $i$ holds a sender qubit $A_i$ (Alice) and a receiver qubit $B_i$ (Bob). The cell Hamiltonian is the battery of Hotta and Ikeda \cite{HottaIkeda2025}, the exact negative of Hotta's minimal QET model \cite{Hotta2010PLA},
\begin{equation}
H_i=-h\left(Z_{A_i}+Z_{B_i}\right)-2k\,X_{A_i}X_{B_i}-2\xi,\qquad \xi\equiv\sqrt{h^2+k^2},\quad h,k>0 .
\label{eq:model-cell}
\end{equation}
The field and coupling terms carry negative signs, so that the fully charged state of the battery corresponds to the ground state of the QET model. The constant collects the offsets that Hotta and Ikeda assign to these terms, and it fixes the top eigenvalue at zero. The other eigenvalues are $-2\xi\pm2k$ and $-4\xi$. With $Z|0\rangle=|0\rangle$, the nondegenerate top eigenvector is
\begin{equation}
|\tau\rangle=a|00\rangle-b|11\rangle,\qquad a=\sqrt{\tfrac12\left(1-h/\xi\right)},\quad b=\sqrt{\tfrac12\left(1+h/\xi\right)},
\label{eq:model-tau}
\end{equation}
with $\langle Z_A\rangle=\langle Z_B\rangle=-h/\xi$, $\langle X_AX_B\rangle=-k/\xi$ and $\langle X_A\rangle=\langle X_B\rangle=0$. Two constants recur below: $\kappa\equiv(h^2+2k^2)/\xi$ and $w\equiv\sqrt{h^2+4k^2}$. They are the expectation value in $|\tau\rangle$ and the largest eigenvalue of Bob's offset-free operator $-hZ_B-2kX_AX_B$. Because $w>\kappa$, the top state of the cell does not maximize this operator, and the LOCC protocols of Section~\ref{sec:locc} use that frustration.

\subsection{Network and Fully Charged State}\label{sec:model-network}

\begin{figure}[!htbp]
  \centering
  \includegraphics[width=\linewidth]{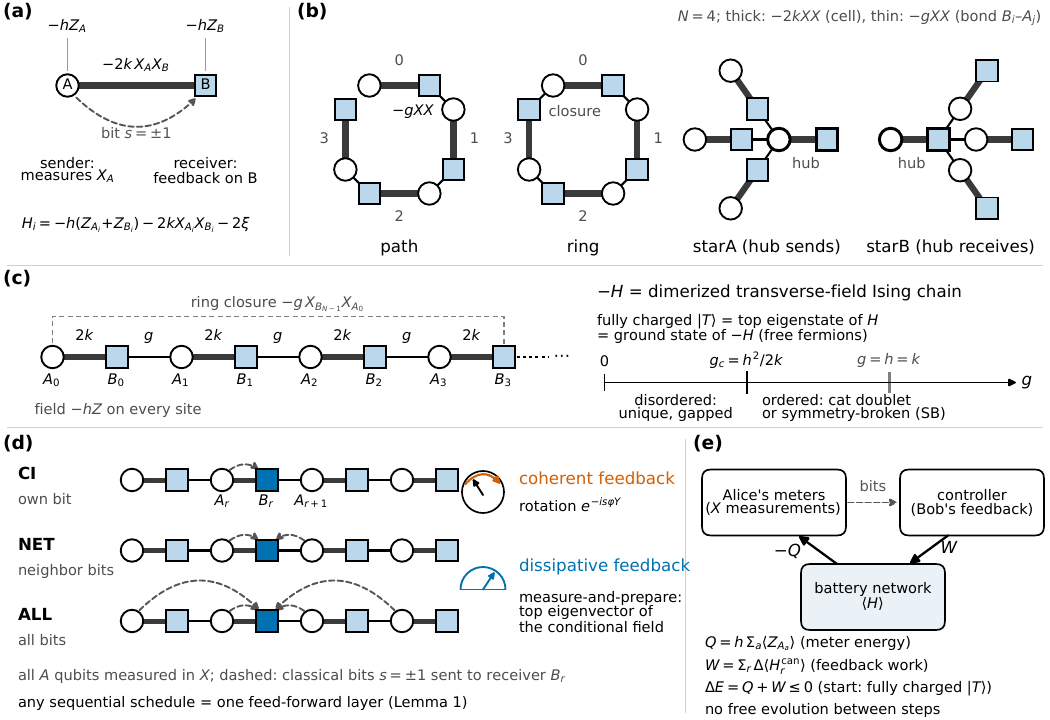}
  \caption{\textbf{Model, protocol class and energy ledger (schematic).}
  (a)~One cell~$i$: sender qubit~$A$ (circle), measured in the $X$ basis with outcome bit $s=\pm1$, and receiver
  qubit~$B$ (square), which receives the bit and applies feedback. Cell Hamiltonian
  $H_i=-h(Z_{A_i}+Z_{B_i})-2kX_{A_i}X_{B_i}-2\xi$ with $\xi=\sqrt{h^2+k^2}$, so that the top eigenvalue of an
  isolated cell is zero.
  (b)~The four $N=4$ networks as qubit graphs: path, ring (closure bond $B_3$--$A_0$), starA (hub sender $A_0$
  coupled to every leaf receiver; ``hub sends'') and starB (hub receiver $B_0$ coupled to every leaf sender; ``hub
  receives''). Thick lines: intracell coupling $-2kXX$; thin lines: intercell bonds $-gX_{B_i}X_{A_j}$; bold
  symbols: hub cell. Numbers label the cells.
  (c)~Path and ring networks unfold into a dimerized chain $A_0B_0A_1B_1\dots$ with alternating couplings $2k$
  (cell) and $g$ (bond) in a uniform field $-hZ$ (dashed: ring closure $-gX_{B_{N-1}}X_{A_0}$). $-H$ is a dimerized
  transverse-field Ising chain, so the fully charged state $|T\rangle$, the top eigenstate of the full coupled $H$,
  is the free-fermion ground state of $-H$. The chain has an Ising transition at $g_c=h^2/(2k)$: for $g<g_c$ the
  fully charged state is unique and gapped; for $g>g_c$ (ordered phase) the top level is a quasi-degenerate parity
  doublet, represented either by the exact parity (cat) eigenstate or by a symmetry-broken (SB) state. The
  equal-coupling point $g=h=k$ lies at $g=\ensuremath{2}\,g_c$.
  (d)~Information patterns for a receiver $B_r$ (dark square): CI, its own bit $s_r$ from $A_r$; NET, both
  neighbor bits ($A_r$ and $A_{r+1}$); ALL, every $A$ bit. All $A$ qubits are measured in $X$; dashed arrows are
  classical bits. Feedback operations: coherent, the conditional rotation $e^{-is\varphi Y}$ (Hotta--Ikeda
  family) or a general outcome-dependent unitary; dissipative, measure-and-prepare of the top eigenvector of the
  conditional field on $B_r$. Any sequential schedule of such steps is equivalent to one feed-forward layer
  (Lemma~1).
  (e)~First-law ledger for operations on $|T\rangle$: the $X$ measurements change only the $-hZ_A$ terms, giving the
  meter energy $Q=h\sum_a\langle Z_{A_a}\rangle$ ($-Q$ is absorbed by the meters); the controller supplies the
  feedback work $W=\sum_r\Delta\langle H_r^{\mathrm{can}}\rangle$, where $H_r^{\mathrm{can}}$ contains every term
  acting on $B_r$ at full weight; $\Delta E=Q+W\le0$ holds exactly (bookkeeping identity; the total energy cannot
  rise above that of the top eigenstate). There is no free evolution between steps.
  Schematic only; no data are plotted.}
  \label{fig:1}\label{fig:schematic}
\end{figure}

$N$ cells are joined by bonds of strength $g$ that each couple a $B$ qubit to the $A$ qubit of another cell:
\begin{equation}
H=\sum_{i=0}^{N-1}H_i-g\sum_{(B_i,A_j)\in E}X_{B_i}X_{A_j}.
\label{eq:model-network}
\end{equation}
The four topologies of Figure~\ref{fig:1}b have the following bond sets $E$. Path: $(B_i,A_{i+1})$ for $i=0,\dots,N-2$. Ring: the path bonds and the closure $(B_{N-1},A_0)$. StarB, in which the hub receives: $(B_0,A_j)$ for $j=1,\dots,N-1$. StarA, in which the hub sends: $(B_j,A_0)$ for $j=1,\dots,N-1$. The exchange $A_i\leftrightarrow B_i$ in every cell maps starA onto starB, so the two share a spectrum but assign the sender and receiver roles differently. No bond joins two $A$ qubits or two $B$ qubits, a fact used repeatedly in Section~\ref{sec:locc}.

{}

A network is \emph{fully charged} when it is in the top eigenstate $T$ of the complete $H$, with eigenvalue $\lambda_{\max}$; more generally, any state supported in the top eigenspace qualifies. The product $P=\bigotimes_i|\tau\rangle_i$ of cell top states is not fully charged for $g\ne0$. Because $H_i|\tau\rangle=0$ and $\langle X\rangle=0$, it has $\langle H\rangle_P=0$ and $H|P\rangle=-g\sum_{E}X_{B_i}X_{A_j}|P\rangle$. On a simple cell graph, where no two bonds join the same pair of cells, cross terms between bonds vanish and
\begin{equation}
\mathrm{Var}_P(H)=g^2|E|,
\label{eq:model-variance}
\end{equation}
which the numerics reproduce to \ifmmode\mbox{machine precision (\ensuremath{<10^{-13}})}\else machine precision (\ensuremath{<10^{-13}})\fi\ in \ensuremath{228}\ cases. The energy deficit of $P$ is $\lambda_{\max}$ itself. At second order bonds contribute independently (Figure~\ref{fig:S1}):
\begin{equation}
\lambda_{\max}=|E|\,C_2\,g^2+O(g^3),\qquad C_2=\frac{2h^4+5h^2k^2+4k^4}{8h^2\xi^3},
\label{eq:model-deficit}
\end{equation}
with $C_2=\ensuremath{0.4861359}/h$ at $h=k=1$. On bipartite simple cell graphs the remainder is $O(g^4)$, because conjugation with $Z_{A_i}Z_{B_i}$ on one part of the bipartition maps $g\to-g$. Odd rings are not bipartite: at $h=k=1$, in units of $h$, the three-cell ring has the cubic term $\ensuremath{1.209816}\,g^3$, and the first odd order of the five-cell ring is the fifth. The two-cell ring, with two bonds between the same cells, is excluded from Equations~(\ref{eq:model-variance}) and (\ref{eq:model-deficit}).

\begin{figure}[!htbp]
  \centering
  \includegraphics[width=\linewidth]{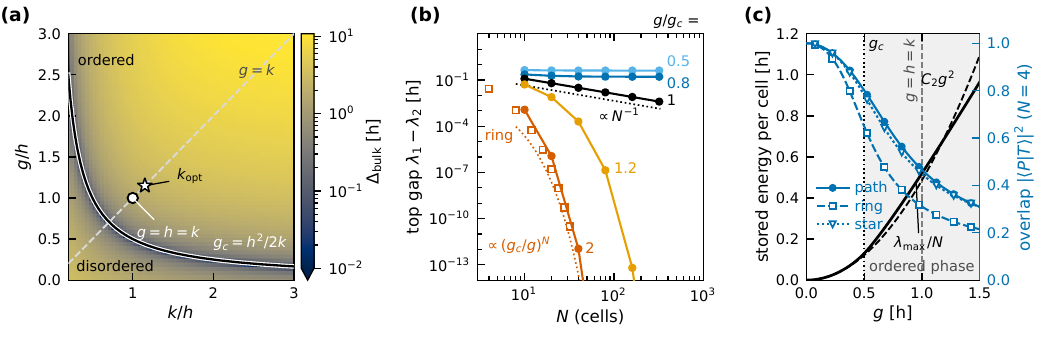}
  \caption{\textbf{The fully charged network is the ground state of a dimerized Ising chain.}
  (a)~Bulk (thermodynamic-limit) top gap $\Delta_{\mathrm{bulk}}=2\min_q\sigma_{\min}[M(q)]$ of the path/ring
  network (free fermions, Bloch quadrature with $n_q=4001$) on a $61\times61$ grid $k/h\in[0.2,3]$,
  $g/h\in[0,3]$; logarithmic color scale, values below $10^{-2}h$ shown in the darkest color. Black/white line:
  $g_c=h^2/(2k)$, where the gap vanishes to \ifmmode\mbox{machine precision (\ensuremath{<10^{-13}})}\else machine precision (\ensuremath{<10^{-13}})\fi{} (checked at \ensuremath{8}{} values of $(h,k)$; the
  golden-section minimum of $\Delta_{\mathrm{bulk}}(g)$ agrees with $h^2/(2k)$ to a relative deviation
  \ensuremath{<10^{-12}}). Dashed: $g=k$. Circle: the equal-coupling point $g=h=k$, at $g/g_c=\ensuremath{2}$. Star: the single-cell
  optimum $k_{\mathrm{opt}}=\ensuremath{(7/4)^{1/4}}\,h$, which maximizes $E_B^{\max}/h$ ($E_B^{\max}=\ensuremath{0.1162158}\,h$),
  placed on the line $g=k$, where $g/g_c=\ensuremath{\sqrt{7}}$ exactly.
  (b)~Top gap $\lambda_1-\lambda_2$ of open paths of $N=10$, 20, 40, 80, 160, 320 cells (free fermions, $h=k=1$) at
  $g/g_c=0.5$, 0.8, 1, 1.2, 2 (curve labels). At $g_c$ the gap closes as $N^{-z}$ with $z=\ensuremath{0.995}$ (fit over
  $N=\ensuremath{40}$--\ensuremath{320}); for $g>g_c$ it is the splitting of the parity (cat) doublet and decays as
  $(g_c/g)^N$, with decay rate per cell equal to $\ln(g/g_c)$ to \ifmmode\mbox{machine precision (\ensuremath{<10^{-13}})}\else machine precision (\ensuremath{<10^{-13}})\fi{} (relative) and
  prefactor \ensuremath{1.2}\,$h$ at $g=2g_c$. Open squares: parity-sector splitting of rings at $g=2g_c$
  ($N=4$--32; larger rings are below double precision). Dotted lines are guides with prefactors taken from the
  data and offset for clarity.
  (c)~$h=k=1$. Left axis (black): bulk stored energy per cell $\lambda_{\max}/N$ of the fully charged state above
  the product state $P$ of cell top states ($\langle H\rangle_P=0$), solid, and the leading-order value
  $C_2g^2$ with $C_2=\ensuremath{0.4861359}/h$, dashed; bulk values are \ensuremath{0.0307446}\,$h$, \ensuremath{0.129847}\,$h$ and
  \ensuremath{0.519847}\,$h$ per cell at $g=g_c/2$, $g_c$ and $2g_c$. Right axis (blue): overlap $|\langle P|T\rangle|^2$
  of $P$ with the exact top eigenvector $T$ of the $N=4$ path, ring and star networks (starA and starB coincide);
  at the equal-coupling point $g=h=k=2g_c$ it equals \ensuremath{0.466}{} (path), \ensuremath{0.311}{} (ring) and \ensuremath{0.448}{}
  (star). Dotted vertical line: $g_c$; dashed: equal couplings $g=h=k$; shading: ordered phase.
  All quantities are exact eigenstate properties; no averaging is involved.}
  \label{fig:2}\label{fig:phase}
\end{figure}

The deficit is not small at the couplings of interest. In the bulk at $h=k=1$, $\lambda_{\max}/N=\ensuremath{0.0307446}\,h$, $\ensuremath{0.129847}\,h$ and $\ensuremath{0.519847}\,h$ at $g=g_c/2$, $g_c$ and $2g_c$, with $g_c$ defined below. At $N=4$ and $g=2g_c$ the overlap $|\langle P|T\rangle|^2$ is \ensuremath{0.466}\ (path), \ensuremath{0.311}\ (ring) and \ensuremath{0.448}\ (star), with $T$ the exact parity eigenstate (Figure~\ref{fig:2}c).

{}

The unitary $\prod_iY_{A_i}X_{B_i}$ maps $H+2\xi N$ onto its negative in all four topologies, since it flips every field term and every $XX$ term. The global ergotropy is therefore $\lambda_{\max}-\lambda_{\min}=2\lambda_{\max}+4\xi N$ (Figure~\ref{fig:S2}), which simply reflects the larger bandwidth of the coupled $H$.

\subsection{Mapping onto a Dimerized Ising Chain}\label{sec:model-mapping}

Written on the line $A_0B_0A_1B_1\dots$ (Figure~\ref{fig:1}c), a path or ring network maps exactly onto a chain in a uniform field with alternating couplings $J_j\in\{2k,g\}$:
\begin{equation}
H=-h\sum_jZ_j-\sum_jJ_jX_jX_{j+1}-2\xi N .
\label{eq:model-chain}
\end{equation}
$-H$ is thus a dimerized transverse-field Ising chain whose ground state is $T$. A Jordan--Wigner transformation gives free fermions \cite{LSM1961,Pfeuty1970}. The bulk Bloch matrix is
\begin{equation}
M(q)=\begin{pmatrix}2h&-2g\,e^{-iq}\\-4k&2h\end{pmatrix},\qquad \det M(q)=4h^2-8gk\,e^{-iq},
\label{eq:model-bloch}
\end{equation}
its singular values are the single-particle energies $\varepsilon_\nu$, and $\lambda_{\max}=\tfrac12\sum_\nu\varepsilon_\nu-2\xi N$. On a ring the allowed $q$ depend on the parity sector (Experimental Section). Free-fermion and ED results agree to \ifmmode\mbox{machine precision (\ensuremath{<10^{-13}})}\else machine precision (\ensuremath{<10^{-13}})\fi\ for $N=2$--$6$ (Figure~\ref{fig:S3}).

The determinant vanishes only at $q=0$ and
\begin{equation}
g_c=\frac{h^2}{2k},
\label{eq:model-gc}
\end{equation}
the standard bond-alternating transition of $-H$ \cite{Pfeuty1970,Perk1975,LSM1961}, at $h^2=J_1J_2$ with $J_1=2k$ and $J_2=g$. The numerical bulk gap vanishes there to \ifmmode\mbox{machine precision (\ensuremath{<10^{-13}})}\else machine precision (\ensuremath{<10^{-13}})\fi\ (Figure~\ref{fig:2}a). Along $g=k$ one has $g/g_c=2k^2/h^2$, so the equal-coupling point $g=h=k$ lies at $g/g_c=\ensuremath{2}$, inside the ordered phase. The coupling $k_{\mathrm{opt}}=\ensuremath{(7/4)^{1/4}}\,h$ that maximizes the single-cell gain lies at $g/g_c=\ensuremath{\sqrt{7}}$ on the same line. The mapping covers path and ring only; stars are treated by ED and by a leaf-symmetric reduction (Section~\ref{sec:topology}).

For $g<g_c$ the fully charged state is unique and gapped: the bulk single-particle gap $\min_q\sigma_{\min}[M(q)]$ is $\ensuremath{0.407536}\,h$ at $g_c/2$ for $h=k=1$, and the parity-conserving gap shown in Figure~\ref{fig:2}a is twice this value. At $g_c$ the state remains unique at finite $N$, and the top gap of open paths closes as $N^{-z}$ with $z=\ensuremath{0.995}$ (fit over $N=\ensuremath{40}$--\ensuremath{320}, Figure~\ref{fig:2}b). The half-chain entropy gives the Ising central charge, $c=\ensuremath{0.5000}$ by $1/N$ extrapolation (Figure~\ref{fig:S5}).

\subsection{Ordered Phase: Cat and Symmetry-Broken States}\label{sec:model-ordered}

The global parity $\prod_iZ_{A_i}Z_{B_i}$ commutes with $H$. For $g>g_c$ the top levels of the two parity sectors form a doublet whose splitting decays as $(g_c/g)^N$. At $g=2g_c$ and $h=k=1$ the open-path splitting is $\ensuremath{0.00117}\,h$, $\ensuremath{1.14\times10^{-6}}\,h$ and $\ensuremath{1.09\times10^{-12}}\,h$ for $N=10$, 20 and 40. The exact finite-$N$ top eigenstate is therefore a parity eigenstate, a cat state, whereas an equal superposition of the two levels is an SB state with staggered $X$ order along the line; in the bulk at $2g_c$, $|\langle X\rangle|=\ensuremath{0.9213}$. The two differ strongly in entanglement: at $2g_c$ and $h=k=1$ the half-chain entropy of an open chain is \ensuremath{1.0098}\ bits (cat) and \ensuremath{0.0098}\ bits (SB).

In the thermodynamic limit the doublet is degenerate and both states are fully charged. At finite $N$ the SB state is not an eigenstate. Its energy deficit equals half the splitting, with a maximum over topologies and $g$ of $\ensuremath{0.078}\,h$ at $N=3$ and $\ensuremath{0.0094}\,h$ at $N=6$. SB values are thus taken from the bulk or from $N\ge6$, or they carry this caveat. Parity-even quantities such as $\lambda_{\max}$, $E_H$ and RST$_{\mathrm{nbr}}$ (Section~\ref{sec:locc}) coincide in the two states; parity-odd-sensitive quantities do not, and both values are reported above $g_c$ (Figure~\ref{fig:S4}). This ambiguity, together with the exponentially small gap above $g_c$, is why the main contrast of Section~\ref{sec:transition} is stated for $0\le g\le g_c$, where the fully charged state is unique.
{}\section{One-Way LOCC Protocol Class and Its Exact Structure}\label{sec:locc}

\subsection{Protocol Class, Local Energy and Meter Energy}\label{sec:locc-class}

A protocol of the class $\mathcal C$ measures a set $S$ of $A$ qubits projectively in $X$, with projectors $P_s=\tfrac12(1+sX)$ and $s=(-1)^\mu=\pm1$. Each receiver $B_r$ then applies a completely positive trace-preserving (CPTP) map conditioned on bits $K_r\subseteq S$ (Figure~\ref{fig:1}d). There is no free evolution between steps, and every quoted value is an exact outcome average. Coherent feedback means a conditional unitary; dissipative feedback means measure-and-prepare. Both are classical feedback within one-way LOCC.

The local energy of a receiver is the sum of all terms of $H$ that act on it, each at full weight:
\begin{equation}
H_r^{\mathrm{can}}\equiv H-\tfrac12\mathrm{Tr}_{B_r}(H)\otimes\mathbb{I}=-hZ_{B_r}-\sum_{a\in\mathcal N_r}J_{ar}X_{A_a}X_{B_r},
\label{eq:locc-canonical}
\end{equation}
where $\mathcal N_r$ contains the own $A$ qubit, with $J_{rr}=2k$, and the bonded $A$ qubits, with $J_{ar}=g$. This operator contains no offsets and does not depend on how $H$ is split into cell and bond terms. \emph{Supercharging} of $B_r$ means
\begin{equation}
\Delta_r\equiv\langle H_r^{\mathrm{can}}\rangle_{\mathrm f}-\langle H_r^{\mathrm{can}}\rangle_T>0 ,
\label{eq:locc-delta}
\end{equation}
which is bounded by the ceiling $\lambda_{\max}(H_r^{\mathrm{can}})-\langle H_r^{\mathrm{can}}\rangle_T$, with $\lambda_{\max}(H_r^{\mathrm{can}})=[h^2+(\sum_aJ_{ar})^2]^{1/2}$. For the whole receiver register, $H_B^{\mathrm{can}}\equiv\sum_rH_r^{\mathrm{can}}$ and $\Delta_B\equiv\sum_r\Delta_r$. Theorem~1 below protects only these full-weight operators; half-bond energies depend on the partition, for $T$ and $P$ alike (Figure~\ref{fig:S15}).

Each term of $H_r^{\mathrm{can}}$ contains $A$ qubits only through $X$, so $[X_{A_a},H_r^{\mathrm{can}}]=0$. Since no bond joins two $B$ qubits or two $A$ qubits, $H=H_B^{\mathrm{can}}-h\sum_aZ_{A_a}-2\xi N$. Non-selective $X$ measurements therefore change only the field terms of the measured qubits, by the \emph{meter energy}
\begin{equation}
Q=h\sum_{a\in S}\langle Z_{A_a}\rangle ,
\label{eq:locc-meter}
\end{equation}
which is $-h^2/\xi$ in an isolated cell: Alice's measurement discharges $h^2/\xi$ into the meter.

\subsection{Exact Structure}\label{sec:locc-structure}

The following statements are elementary. Short proofs are given here and full proofs in the Supporting Information.

\textbf{Lemma~1 (pattern reduction).} \emph{Any sequential schedule in $\mathcal C$ yields the outcome-averaged state of one feed-forward layer: measure $S$, then apply to each $B_r$ the composition of its conditional maps, a single map conditioned on the bits $K_r$ it received. The feedback work $W\equiv\sum_r\Delta\langle H_r^{\mathrm{can}}\rangle$ is additive, $W=\sum_rG_r$, where $G_r$ depends only on that map and on $K_r$. The optimum of $G_r$ over a map class closed under ignoring bits is nondecreasing in $K_r$.}

\emph{Proof.} Operations on disjoint qubits commute, so all measurements can precede all feedback. $H_r^{\mathrm{can}}$ has no support on another receiver, and measuring $a\notin K_r$ leaves its expectation unchanged. A map may ignore bits.

Sequential, relay and hub-revisit schedules therefore reduce to one layer, and revisits never beat one shot with the same bits. Order independence and additivity hold numerically to \ifmmode\mbox{machine precision (\ensuremath{<10^{-13}})}\else machine precision (\ensuremath{<10^{-13}})\fi, and no hub sequence exceeds the one-shot value in \ensuremath{32/32}\ rows for $T$ and $P$ (Figure~\ref{fig:S9}).

\textbf{Theorem~1 (no supercharging without communication).} \emph{Let $\Lambda$ be a CPTP map on the receivers, ancillas allowed, that does not use the outcomes, and let $\rho_{\mathrm f}=\Lambda(\sum_sP_s\rho_0P_s)$. For every initial state $\rho_0$,}
\begin{equation}
W\equiv\langle H_B^{\mathrm{can}}\rangle_{\mathrm f}+\langle H-H_B^{\mathrm{can}}\rangle_{\rho_0}-\lambda_{\max}\le0 .
\label{eq:locc-witness}
\end{equation}
\emph{If $\rho_0$ lies in the top eigenspace of $H$, then $W=\Delta_B$, so the no-communication gain is at most zero.}

\emph{Proof.} $\Lambda$ acts only on the receivers, so it leaves the expectation of $H-H_B^{\mathrm{can}}$ unchanged. Measurement commutes with $\Lambda$ and leaves $H_B^{\mathrm{can}}$ invariant. The left-hand side thus equals $\mathrm{Tr}[H\Lambda(\rho_0)]-\lambda_{\max}\le0$.

This is the $H\to-H$ mirror of strong local passivity \cite{FreyFunoHotta2014,Alhambra2019}. From $T$ the no-communication baseline is exactly zero, so each gain below is an exact communication advantage, that is, the best gain with the record minus the best gain without it. Numerically, the largest no-communication gain from $T$ is \ensuremath{0}\ up to round-off in \ensuremath{660}\ cases, and the semidefinite-programming (SDP) dual bound over all outcome-independent receiver maps is \ensuremath{0}\ at $N=4$. The finite-$N$ SB state is not an eigenstate, so Equation~(\ref{eq:locc-witness}) gives only $\Delta_B\le\lambda_{\max}-\langle H\rangle_{\mathrm{SB}}$. A small positive no-communication gain does occur there, up to $\ensuremath{2.6\times10^{-5}}\,h$, and the bound vanishes with the splitting as $N\to\infty$. For general $\rho_0$, $W>0$ certifies use of the record, not entanglement \cite{Haque2024aspects}; Section~\ref{sec:hardware} uses $W$ as a preparation-independent witness and lists its assumptions. From $T$ it equals the feedback work, hence the common symbol.

\textbf{Lemma~2 (general Hotta formula).} \emph{For any $H$ and $\rho$, let Alice measure $X_A$ and Bob apply $U_s=e^{-is\varphi G}$ with $G^2=\mathbb{I}$ supported on $B$, where $X_A$ commutes with the terms of $H$ acting on $B$. The rise of Bob's local energy is}
\begin{equation}
\Delta(\varphi)=\frac{\eta}{2}\sin2\varphi-\frac{\xi'}{2}\left(1-\cos2\varphi\right),\qquad
\eta=\langle X_A\,i[G,H]\rangle_\rho,\quad \xi'=\langle H-GHG\rangle_\rho ,
\label{eq:locc-hotta}
\end{equation}
\emph{with maximum $\tfrac12(\sqrt{\xi'^2+\eta^2}-\xi')$ at $(\cos2\varphi,\sin2\varphi)\propto(\xi',\eta)$.}

\emph{Proof.} Expand $U_s^\dagger HU_s=\cos^2\!\varphi\,H+\sin^2\!\varphi\,GHG+s\sin\varphi\cos\varphi\,i[G,H]$ and average with $\sum_ssP_sOP_s=\tfrac12\{X_A,O\}$.

For $G=Y_{B_r}$ every term of $H_r^{\mathrm{can}}$ anticommutes with $G$, so $\xi'=2\langle H_r^{\mathrm{can}}\rangle$. In an eigenstate $\langle[H,X_AY_{B_r}]\rangle=0$, and only $-hZ_A$ fails to commute with $X_A$, which gives $\eta=2h\langle Y_AY_{B_r}\rangle$. For the own bit, $A=A_r$, the Hotta--Ikeda gain in an eigenstate is therefore
\begin{equation}
E_H=\sqrt{\langle H_r^{\mathrm{can}}\rangle^2+h^2\langle Y_{A_r}Y_{B_r}\rangle^2}-\langle H_r^{\mathrm{can}}\rangle .
\label{eq:locc-EH}
\end{equation}
The identity for $\eta$ is elementary and holds to \ifmmode\mbox{machine precision (\ensuremath{<10^{-13}})}\else machine precision (\ensuremath{<10^{-13}})\fi\ for \ensuremath{9120}\ sender--receiver pairs in \ensuremath{264}\ eigenstates. A model-specific instance, and the corresponding closed form for the maximal receiver energy, appear in Ref.~\cite{Matsueda2025} (Equations~(17) and (B8) there). In an isolated cell $\langle H^{\mathrm{can}}\rangle=\kappa$ and $\langle Y_AY_B\rangle=k/\xi$, so $E_H=w-\kappa\equiv E_B^{\max}$, which equals the ceiling. At $h=k=1$, $E_B^{\max}=\ensuremath{0.114748}\,h$; at fixed $h$ its maximum over $k$ is $\ensuremath{0.1162158}\,h$, at $k_{\mathrm{opt}}$.

\textbf{Proposition~3 (exact optimum given neighbor bits).} \emph{If $K_r\supseteq\mathcal N_r$, then in branch $s$ the operator $H_r^{\mathrm{can}}$ acts on $B_r$ as $-hZ+f_r(s)X$, with $f_r(s)=-\sum_{a\in\mathcal N_r}J_{ar}s_a$ and top eigenvalue $\lambda_s=[h^2+f_r(s)^2]^{1/2}$. For every initial state, the best gain over all CPTP maps is}
\begin{equation}
W_r^*=\mathbb E_s\lambda_s-\langle H_r^{\mathrm{can}}\rangle ,
\label{eq:locc-opt}
\end{equation}
\emph{attained by preparing the top eigenvector in each branch. Further bits cannot raise it, and $\sum_rW_r^*$ is the optimum over all of $\mathcal C$.}

\emph{Proof.} No output state in branch $s$ exceeds $\lambda_s$. The branch operators of different receivers commute, so joint receiver maps gain nothing either.

Remote bits can therefore raise rotation gains, but they cannot raise this optimum. An interior path or ring receiver has $\mathcal N_r=\{A_r,A_{r+1}\}$, and $\lambda_s$ depends only on $s_rs_{r+1}$:
\begin{multline}
\mathrm{RST}_{\mathrm{nbr}}=\tfrac12(1+c_{AA})\sqrt{h^2+(2k+g)^2}+\tfrac12(1-c_{AA})\sqrt{h^2+(2k-g)^2}-\langle H_r^{\mathrm{can}}\rangle,\\
c_{AA}=\langle X_{A_r}X_{A_{r+1}}\rangle ,
\label{eq:locc-rst}
\end{multline}
which is parity even. On $P$ the bits are independent and uniform, so $W_r^*$ is a binomial average that depends only on the degree of $B_r$ (Section~\ref{sec:product}). The SDP dual bound and the all-bit value both match Equation~(\ref{eq:locc-opt}) to \ifmmode\mbox{machine precision (\ensuremath{<10^{-13}})}\else machine precision (\ensuremath{<10^{-13}})\fi.

\textbf{Lemma~4 (conditional purity).} \emph{For any state and $K_r=\mathcal N_r$, let $\mathbf r_s$ be the Bloch vector of $B_r$ in branch $s$. The best conditional unitaries give}
\begin{equation}
\mathrm{NET}_u=\mathbb E_s|\mathbf r_s|\lambda_s-\langle H_r^{\mathrm{can}}\rangle,\qquad
\mathrm{RST}_{\mathrm{nbr}}-\mathrm{NET}_u=\mathbb E_s\left(1-|\mathbf r_s|\right)\lambda_s\ge0 .
\label{eq:locc-purity}
\end{equation}
\emph{Rotation reaches the optimum if and only if every conditional state of nonzero probability is pure.}

\emph{Proof.} A unitary can at most align $\mathbf r_s$ with the field, whose norm is $\lambda_s\ge h>0$.

With further bits the same formula holds on finer branches. The field stays fixed, while by the triangle inequality the conditional Bloch vectors can only lengthen on average, so ALL$_u\ge$ NET$_u$. In an isolated cell the conditional states are pure and rotation equals reset. In a network the conditional state given the neighbor bits is generally mixed, mainly because unobserved cells are correlated with the receiver (Section~\ref{sec:transition-mechanism}). Equation~(\ref{eq:locc-purity}) holds to \ifmmode\mbox{machine precision (\ensuremath{<10^{-13}})}\else machine precision (\ensuremath{<10^{-13}})\fi\ in \ensuremath{648}\ ED cases and at \ensuremath{296}\ bulk points.

\textbf{First-law ledger.} Measurement changes only the field terms of the measured qubits, and feedback changes only the $H_r^{\mathrm{can}}$, so
\begin{equation}
\Delta E=Q+W
\label{eq:locc-ledger}
\end{equation}
exactly (residual \ifmmode\mbox{machine precision (\ensuremath{<10^{-13}})}\else machine precision (\ensuremath{<10^{-13}})\fi; Figure~\ref{fig:1}e). This is a bookkeeping identity. $Q$ is a meter energy, not a heat. For a conditional unitary, $W$ is the work of the controller. For a dissipative map the receiver also exchanges energy with its reset environment, the reset heat; $W$ is then the net energy delivered to the receivers and does not separate the two. From $T$ the total energy cannot rise, so $Q+W\le0$, and supercharging remains a local statement. Nor is a rise in $\langle H_r^{\mathrm{can}}\rangle$ an extraction advantage: in an isolated cell, local unitaries without communication discharge $4\xi$, whereas the complete measure-and-feedback protocol removes at most $w+2\xi<4\xi$.

\subsection{Protocol Classes}\label{sec:locc-classes}

Table~\ref{tab:1} lists the protocols, with the information patterns of Figure~\ref{fig:1}d. With the own bit, $E_H$ uses the antisymmetric Hotta rule $e^{-is\varphi Y}$ at the optimal angle of Lemma~2, CI$_{\mathrm{opt}}$ optimizes an independent SU(2) unitary per outcome, RST$_{\mathrm{own}}$ prepares the top eigenvector of $-hZ+\mathbb E[f_r|s_r]X$, with value $\mathbb E_{s_r}[h^2+\mathbb E[f_r|s_r]^2]^{1/2}-\langle H_r^{\mathrm{can}}\rangle$, and OPT$_{\mathrm{own}}$ is the optimum over all CPTP maps, bracketed by an SDP (Experimental Section). With neighbor bits, NET$_u$ optimizes SU(2) per pattern and RST$_{\mathrm{nbr}}=$ OPT$_{\mathrm{nbr}}$ (Proposition~3). With all bits, ALL$_u$ optimizes SU(2) per record.

{}\begin{table}[!htbp]
\centering
\caption{Protocol classes for one receiver $B_r$ and their per-cell values in the bulk fully charged network ($h=k=1$), in percent of the single-cell optimum $E_B^{\max}=w-\kappa$. $K_r$: Alice bits available to the receiver (own cell, all $A$-neighbors, all $A$ qubits). Above $g_c$ (ordered phase) values are given for the exact cat eigenstate and for the symmetry-broken (SB) state; parity-even quantities coincide in the two. All values are outcome averages.}
\label{tab:1}\label{tab:protocols}
\footnotesize
\setlength{\tabcolsep}{1.7pt}
\begin{threeparttable}
\begin{tabular}{@{}llllrrrrc@{}}
\toprule
Protocol & $K_r$ & Feedback & Optimization / result & $g=g_c/2$ & $g=g_c$ & $2g_c$ (cat) & $2g_c$ (SB) & Parity \\
\midrule
CI ($E_H$) & own & coherent & Hotta rule $e^{-is\varphi Y}$, Lemma~2 & \ensuremath{82.98} & \ensuremath{29.95} & \ensuremath{1.99} & \ensuremath{1.99} & even \\
CI$_{\rm opt}$ & own & coherent & SU(2) per outcome & \ensuremath{82.98} & \ensuremath{29.95} & \ensuremath{1.99} & \ensuremath{42.06} & odd \\
NET$_u$ & neighbors & coherent & SU(2) per pattern, Lemma~4 & \ensuremath{88.17} & \ensuremath{47.92} & \ensuremath{11.16} & \ensuremath{43.67} & odd \\
ALL$_u$\tnote{a)} & all & coherent & SU(2) per record (ED) & \ensuremath{92.29} & \ensuremath{73.69} & \ensuremath{43.59} & \ensuremath{43.80} & odd \\
RST$_{\rm own}$ & own & dissipative & top state of mean field & \ensuremath{91.78} & \ensuremath{71.56} & \ensuremath{34.84} & \ensuremath{38.72} & odd \\
RST$_{\rm nbr}$ = OPT$_{\rm nbr}$ & neighbors & dissipative & Proposition~3 (optimal) & \ensuremath{94.06} & \ensuremath{77.75} & \ensuremath{44.08} & \ensuremath{44.08} & even \\
OPT$_{\rm own}$\tnote{b)} & own & any CPTP & SDP primal/dual & \ensuremath{92.94} & \ensuremath{73.77} & \ensuremath{38.72} & \ensuremath{42.46} & odd \\
no $\mu$ & none & any & $=0$ (Theorem~1)\tnote{c)} & \ensuremath{0} & \ensuremath{0} & \ensuremath{0} & \ensuremath{0} & -- \\
ceiling & -- & bound & $\lambda_{\max}(H_r^{\rm can})-\langle H_r^{\rm can}\rangle$ & \ensuremath{244.47} & \ensuremath{246.37} & \ensuremath{155.90} & \ensuremath{155.90} & even \\
\bottomrule
\end{tabular}
\begin{tablenotes}\footnotesize
\item[a)] Finite network: ring, $N=8$, exact diagonalization (no bulk closed form).
\item[b)] Finite network: ring, $N=4$; midpoint of the semidefinite-programming [primal, dual] bracket; every bracket is narrower than \ensuremath{8.5\times10^{-8}}\,$h$ (Figure~S7).
\item[c)] Outcome-independent receiver operations never raise a local energy of an eigenstate (Theorem~1); the bulk SU(2) optimum vanishes to numerical precision in all columns.
\end{tablenotes}
\end{threeparttable}
\end{table}

For these real states an outcome-dependent rotation about $Y$ is optimal within SU(2) (to \ifmmode\mbox{machine precision (\ensuremath{<10^{-13}})}\else machine precision (\ensuremath{<10^{-13}})\fi\ for $T$). The two own-bit branches of a parity eigenstate are mirror images, so there $E_H=$ CI$_{\mathrm{opt}}$; an SB state breaks this symmetry, and CI$_{\mathrm{opt}}$ can exceed $E_H$. For a given state, monotonicity gives
\begin{equation}
E_H\le\mathrm{CI}_{\mathrm{opt}}\le\mathrm{NET}_u\le\mathrm{ALL}_u\le\mathrm{RST}_{\mathrm{nbr}},\qquad
\mathrm{CI}_{\mathrm{opt}},\mathrm{RST}_{\mathrm{own}}\le\mathrm{OPT}_{\mathrm{own}}\le\mathrm{RST}_{\mathrm{nbr}} .
\label{eq:locc-order}
\end{equation}
RST$_{\mathrm{own}}$ need not be positive: a reset discards the correlations of $B_r$ with unobserved $A$ qubits, and it can fall below the no-feedback value (Section~\ref{sec:transition-scope}).
{}\section{Coherent versus Dissipative Feedback across the Ising Transition}\label{sec:transition}

This section treats the bulk (thermodynamic-limit) network. Every gain below is the exact outcome average, per cell, of the rise of a receiver's local energy $\langle H_r^{\mathrm{can}}\rangle$ above its fully charged value, that is, of the supercharging defined in Section~\ref{sec:locc}. Gains are given in units of the single-cell optimum $E_B^{\max}(h,k)$, with $E_B^{\max}=\ensuremath{0.114748}\,h$ at $h=k=1$. The protocols are those of Table~\ref{tab:1}. The controller supplies these gains, and the total energy falls in every case.

\subsection{Unique Fully Charged State up to the Critical Point}\label{sec:transition-unique}

\begin{figure}[!htbp]
  \centering
  \includegraphics[width=\linewidth]{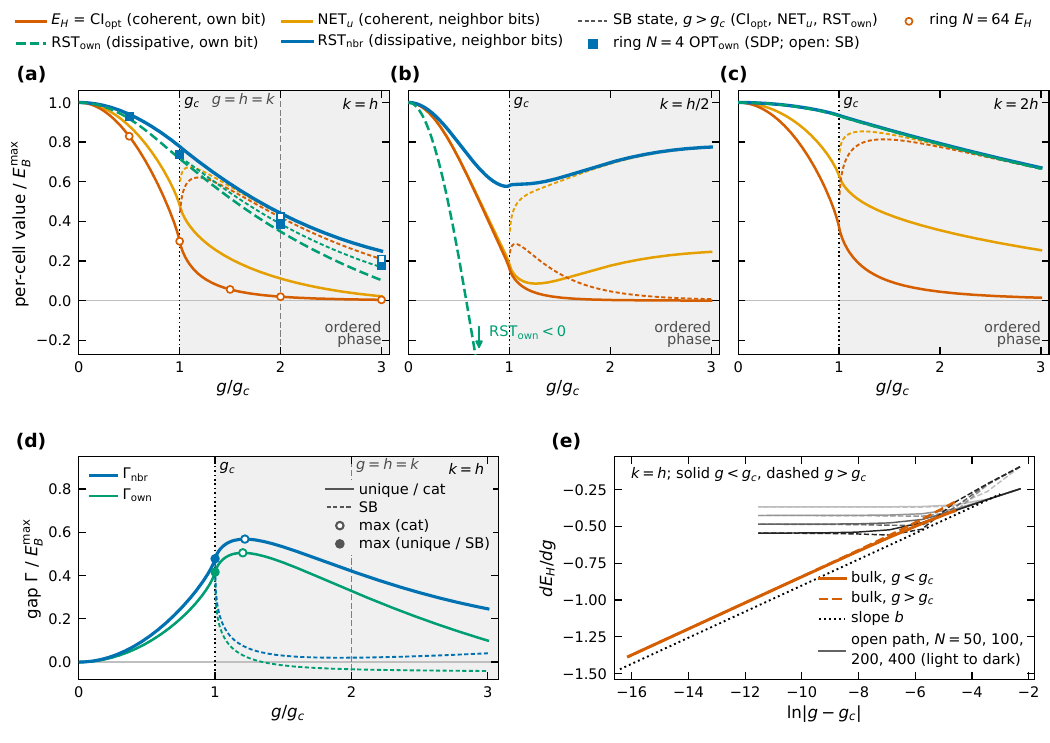}
  \caption{\textbf{Coherent versus dissipative feedback across the Ising transition.}
  (a--c)~Bulk per-cell feedback gain of a receiver (rise of its local energy above the fully charged value,
  exactly outcome-averaged) in units of the single-cell optimum $E_B^{\max}(h,k)$, versus $g/g_c$ for (a)~$k=h$,
  (b)~$k=h/2$, (c)~$k=2h$ ($h=1$). $E_H$: Hotta--Ikeda rotation with the own bit, equal to the optimal coherent
  own-bit value CI$_{\mathrm{opt}}$ in the unique state ($g\le g_c$) and in the cat eigenstate ($g>g_c$);
  NET$_u$: optimal unitary given both neighbor bits; RST$_{\mathrm{own}}$, RST$_{\mathrm{nbr}}$: measure-and-prepare
  given the own or the neighbor bits (RST$_{\mathrm{nbr}}$ is the exact optimum with these bits,
  Proposition~3). Shaded ordered phase: solid, cat eigenstate; thin short-dashed, SB state ($E_H$ and
  RST$_{\mathrm{nbr}}$ are parity-even and identical in both). At $g_c$ (percentages of $E_B^{\max}$),
  $E_H=\ensuremath{29.95}\,\%$ versus
  RST$_{\mathrm{nbr}}=\ensuremath{77.75}\,\%$ for $k=h$, \ensuremath{16.19}\,\% versus \ensuremath{58.08}\,\% for $k=h/2$
  and \ensuremath{37.00}\,\% versus \ensuremath{93.48}\,\% for $k=2h$. For $k=h/2$, RST$_{\mathrm{own}}$ is negative
  for $g/g_c>\ensuremath{0.573}$ (arrow) and on the whole SB branch; for $k=2h$ it nearly coincides with
  RST$_{\mathrm{nbr}}$. At $g=2g_c$ ($k=h$), $E_H=\ensuremath{1.99}\,\%$ and RST$_{\mathrm{nbr}}=\ensuremath{44.08}\,\%$ in both
  states, whereas CI$_{\mathrm{opt}}$ is \ensuremath{1.99}\,\% (cat) and \ensuremath{42.06}\,\% (SB).
  Bulk: Bloch quadrature, $n_q=40000$ (even grid without $q=0$), six-cell segment, 151 values of $g$ plus 41 near
  $g_c$. Markers in (a): $N=4$ ring OPT$_{\mathrm{own}}$, the optimum over own-bit channels (SDP brackets of width
  $\le\ensuremath{8.5\times10^{-8}}\,h$, narrower than the symbols; filled $T$, open SB), and $N=64$ ring $E_H$ (open circles).
  (d)~Gaps $\Gamma_{\mathrm{nbr}}=\mathrm{RST}_{\mathrm{nbr}}-\mathrm{CI}_{\mathrm{opt}}$ and
  $\Gamma_{\mathrm{own}}=\mathrm{RST}_{\mathrm{own}}-\mathrm{CI}_{\mathrm{opt}}$ ($k=h$); solid: unique state and
  cat, short-dashed: SB. Unique/SB-branch maxima at $g_c$ (filled: \ensuremath{47.80}\,\% and
  \ensuremath{41.61}\,\%); cat-branch maxima inside the ordered phase (open: \ensuremath{56.87}\,\% at
  $g/g_c=\ensuremath{1.218}$, \ensuremath{50.52}\,\% at $g/g_c=\ensuremath{1.203}$). The
  unique/SB-branch maximum at $g_c$ holds for $k=h$ and $k=2h$, not for $k=h/2$.
  (e)~$dE_H/dg$ versus $\ln|g-g_c|$ ($k=h$): bulk for $|g-g_c|=10^{-2}$ to $10^{-7}$ (solid $g<g_c$, dashed
  $g>g_c$), analytic slope $b=\ensuremath{0.0887}$ (dotted, offset), and the middle cell of open paths with $N=50$ to 400
  (grey; finite differences).
  All values are exact outcome averages; the only error bars are the SDP brackets in (a).}
  \label{fig:3}\label{fig:bulk}
\end{figure}

For $0\le g\le g_c$ the fully charged state is unique. Toward the Ising critical point at $h=k=1$, coherent own-bit feedback falls from \ensuremath{82.98}\,\% of $E_B^{\max}$ at $g_c/2$ to \ensuremath{29.95}\,\% at $g_c$, while dissipative feedback with the neighbor bits retains \ensuremath{94.06}\,\% and \ensuremath{77.75}\,\% (Figure~\ref{fig:3}a, Table~\ref{tab:1}). Here $E_H$ equals CI$_{\mathrm{opt}}$ to \ifmmode\mbox{machine precision (\ensuremath{<10^{-13}})}\else machine precision (\ensuremath{<10^{-13}})\fi, so the fall applies to all own-bit unitaries and not only to the Hotta angle rule. At the same couplings NET$_u$ gives \ensuremath{88.17}\,\% and \ensuremath{47.92}\,\%, and RST$_{\mathrm{own}}$ gives \ensuremath{91.78}\,\% and \ensuremath{71.56}\,\%. In absolute units at $g_c$, $E_H=\ensuremath{0.0343688}\,h$, NET$_u=\ensuremath{0.0549830}\,h$, RST$_{\mathrm{own}}=\ensuremath{0.0821190}\,h$ and RST$_{\mathrm{nbr}}=\ensuremath{0.0892187}\,h$. The meter energy $h\langle Z_A\rangle$ per measurement shrinks in magnitude from \ensuremath{-0.7071}\,$h$ at $g=0$ to \ensuremath{-0.5484}\,$h$ at $g_c$ and \ensuremath{-0.3649}\,$h$ at $2g_c$.

{}

The coherent gain is singular at the transition (Figure~\ref{fig:3}e):
\begin{equation}
\frac{\mathrm{d}E_H}{\mathrm{d}g}=b\,\ln|g-g_c|+O(1),
\label{eq:transition-log}
\end{equation}
with $b\approx\ensuremath{0.0887}$ at $h=k=1$. This coefficient is analytic, not fitted. It follows from the logarithmic singularity of the bulk correlators that enter $E_H$ (Lemma~2), a singularity of the type known from the derivative of the nearest-neighbor concurrence in the Ising chain \cite{Pfeuty1970,Osterloh2002,OsborneNielsen2002}. Local slopes at $|g-g_c|=10^{-7}$ are \ensuremath{0.08868}\ below and \ensuremath{0.08869}\ above $g_c$; for open paths, $\mathrm{d}E_H/\mathrm{d}g$ at $g_c$ changes by \ensuremath{-0.0840}\ to \ensuremath{-0.0882}\ per unit of $\ln N$ over $N=50$--1600, tending to $-b$. The coefficient depends on the couplings (\ensuremath{0.0185}\ at $(h,k)=(1,0.5)$, \ensuremath{0.1596}\ at $(1,2)$). At $h=k=1$ the corresponding coefficient is \ensuremath{0.0686}\ for NET$_u$ but only \ensuremath{0.0033}\ for RST$_{\mathrm{nbr}}$ and \ensuremath{-0.0041}\ for RST$_{\mathrm{own}}$, so the dissipative gains cross $g_c$ with a much weaker singularity.

\subsection{Scope of the Contrast across Couplings}\label{sec:transition-scope}

One statement holds at all three couplings examined: at $g_c$, RST$_{\mathrm{nbr}}$ far exceeds $E_H=\mathrm{CI}_{\mathrm{opt}}$, with \ensuremath{77.75}\ versus \ensuremath{29.95}\,\% at $(h,k)=(1,1)$, \ensuremath{58.08}\ versus \ensuremath{16.19}\,\% at $(1,0.5)$ and \ensuremath{93.48}\ versus \ensuremath{37.00}\,\% at $(1,2)$ (Figure~\ref{fig:3}a--c). Other dissipative statements do not carry over. RST$_{\mathrm{own}}$ is negative, that is, worse than no feedback, at $(1,0.5)$ for $g/g_c>\ensuremath{0.573}$ and on the whole SB branch, reaching \ensuremath{-101.07}\,\% at $g_c$; at $(1,2)$ it nearly coincides with RST$_{\mathrm{nbr}}$ (\ensuremath{93.21}\,\% at $g_c$). Proposition~3 suggests the reason: own-bit protocols lack the bit that fixes the bond part of the conditional field, and the ratio of bond to intracell coupling at the transition, $g_c/(2k)=h^2/(4k^2)$, reaches unity at $k=h/2$ but is small at $k=2h$. Retention of a large dissipative fraction is therefore claimed for RST$_{\mathrm{nbr}}$, and for RST$_{\mathrm{own}}$ only at $(1,1)$ and $(1,2)$.

\subsection{Ordered Phase: Cat and Symmetry-Broken States}\label{sec:transition-ordered}

For $g>g_c$ the top level is a parity doublet with an exponentially small splitting (Figure~\ref{fig:2}b), and the outcome depends on whether the fully charged state is the exact cat eigenstate or an SB state \cite{Syljuasen2003}; both are reported (Figure~\ref{fig:S4}). The parity-even gains agree in the two states to \ifmmode\mbox{machine precision (\ensuremath{<10^{-13}})}\else machine precision (\ensuremath{<10^{-13}})\fi. At $h=k=1$, $E_H=\ensuremath{1.99}\,\%$ and RST$_{\mathrm{nbr}}=\ensuremath{44.08}\,\%$ at $g=2g_c$, the equal-coupling point $g=h=k$, and \ensuremath{0.42}\,\% and \ensuremath{25.04}\,\% at $3g_c$. The other gains differ at $2g_c$: CI$_{\mathrm{opt}}$ is \ensuremath{1.99}\,\% (cat) and \ensuremath{42.06}\,\% (SB), NET$_u$ is \ensuremath{11.16}\,\% and \ensuremath{43.67}\,\%, and RST$_{\mathrm{own}}$ is \ensuremath{34.84}\,\% and \ensuremath{38.72}\,\%. The fall of $E_H$ above $g_c$ thus belongs to the antisymmetric Hotta angle rule and to cat states, not to coherent feedback in general.

The recovery by CI$_{\mathrm{opt}}$ in the SB state has limited scope. The ratio CI$_{\mathrm{opt}}$(SB)/\allowbreak RST$_{\mathrm{nbr}}$ at $2g_c$ is \ensuremath{0.954}\ at $(1,1)$ and \ensuremath{0.978}\ at $(1,2)$, where CI$_{\mathrm{opt}}$ is \ensuremath{4.50}\,\% (cat) and \ensuremath{77.54}\,\% (SB), but only \ensuremath{0.068}\ at $(1,0.5)$, where it is \ensuremath{0.34}\,\% and \ensuremath{4.72}\,\%. At $(1,0.5)$ coherent feedback needs the neighbor bits: NET$_u$ is \ensuremath{17.64}\,\% (cat) and \ensuremath{69.06}\,\% (SB), and NET$_u$(SB)/RST$_{\mathrm{nbr}}=\ensuremath{0.991}$. At $h=k=1$, RST$_{\mathrm{own}}$ falls below CI$_{\mathrm{opt}}$ in the SB state above $g/g_c=\ensuremath{1.349}$.

The gaps $\Gamma_{\mathrm{nbr}}=\mathrm{RST}_{\mathrm{nbr}}-\mathrm{CI}_{\mathrm{opt}}$ and $\Gamma_{\mathrm{own}}=\mathrm{RST}_{\mathrm{own}}-\mathrm{CI}_{\mathrm{opt}}$ summarize these results (Figure~\ref{fig:3}d). On the unique/SB branch, $\Gamma_{\mathrm{nbr}}$ is largest exactly at $g_c$ for $(1,1)$ (\ensuremath{47.80}\,\%; $\Gamma_{\mathrm{own}}$: \ensuremath{41.61}\,\%) and for $(1,2)$ (\ensuremath{56.48}\,\%). At $h=k=1$ the SB side drops to \ensuremath{36.61}\,\% already at $g/g_c=\ensuremath{1.002}$ and to a minimum of \ensuremath{2.00}\,\% at $g/g_c=\ensuremath{1.92}$. On the cat branch the maximum lies inside the ordered phase: \ensuremath{56.87}\,\% at $g/g_c=\ensuremath{1.218}$ for $(1,1)$ ($\Gamma_{\mathrm{own}}$: \ensuremath{50.52}\,\% at \ensuremath{1.203}) and \ensuremath{76.48}\,\% at \ensuremath{1.601}\ for $(1,2)$. At $(1,0.5)$ neither branch peaks near $g_c$: $\Gamma_{\mathrm{nbr}}$ reaches \ensuremath{77.80}\,\% at $g/g_c\approx\ensuremath{3.3}$ (cat) and $\approx\ensuremath{77.33}\,\%$ near $g/g_c=\ensuremath{3.5}$ (SB, coarse scan). A gap that is largest at the critical point therefore holds only on the unique/SB branch and only at $(1,1)$ and $(1,2)$.

\subsection{Mechanism: Conditional-State Impurity}\label{sec:transition-mechanism}

\begin{figure}[!htbp]
  \centering
  \includegraphics[width=\linewidth]{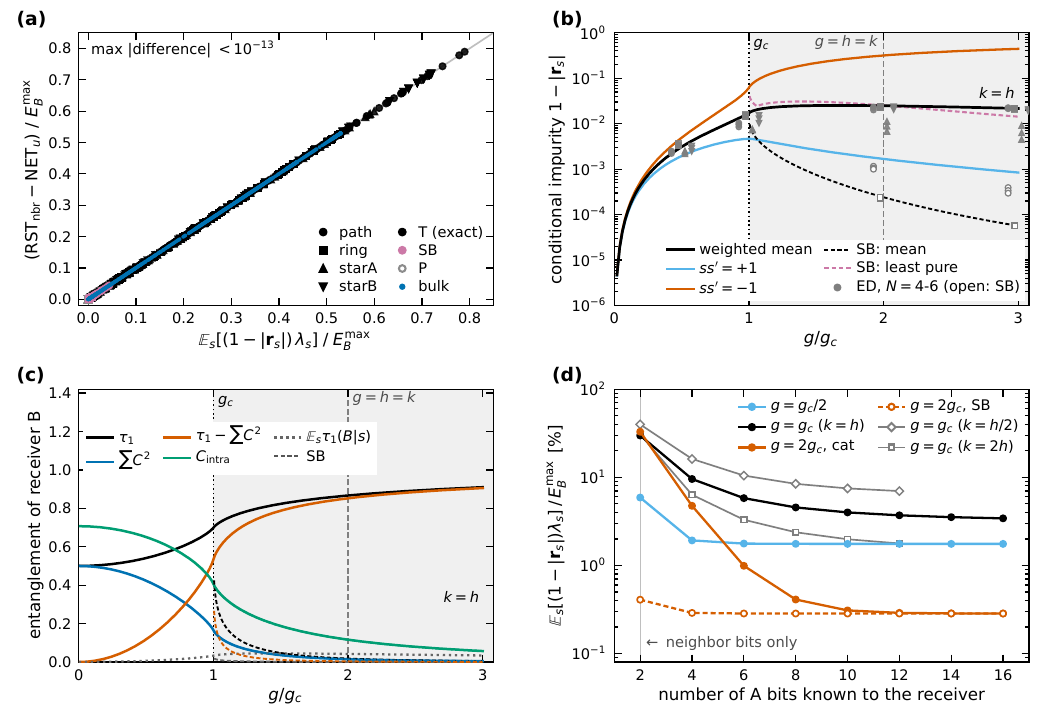}
  \caption{\textbf{Mechanism: impurity of the receiver's conditional state.}
  (a)~Conditional-purity identity (Lemma~4): $\mathrm{RST}_{\mathrm{nbr}}-\mathrm{NET}_u$ computed directly versus
  $\mathbb{E}_s[(1-|\mathbf r_s|)\lambda_s]$ ($\mathbf r_s$: Bloch vector of the receiver's conditional state given
  the neighbor bits $s$; $\lambda_s$: norm of its conditional field), in units of $E_B^{\max}(h,k)$. Symbols: all
  exact-diagonalization receiver cases ($N=3$--6; path, ring, starA, starB; $g/g_c=0.5$, 1, 2, 3; $T$ black,
  finite-$N$ SB purple, $P$ open grey), \ensuremath{648}{} at $h=k=1$ and \ensuremath{576}{} at $(h,k)=(1,0.5),(1,2)$; blue
  dots: \ensuremath{296}{} and \ensuremath{592}{} bulk points (symmetric and SB). Largest difference: \ifmmode\mbox{machine precision (\ensuremath{<10^{-13}})}\else machine precision (\ensuremath{<10^{-13}})\fi.
  (b)~Bulk ($k=h$) impurity $1-|\mathbf r_s|$: probability-weighted mean (black) and branches $ss'=+1$ (bits agree)
  and $ss'=-1$ (bits disagree); solid: unique state ($g\le g_c$) and cat ($g>g_c$); short-dashed: SB mean and SB
  least-pure branch (purple; at $2g_c$ an $ss'=+1$ pair, $|\mathbf r_s|=\ensuremath{0.9748}$). Grey markers:
  ED network means, $N=4$--6 (filled $T$, open SB; offset horizontally). At $g_c$ the mean $|\mathbf r_s|$ is
  \ensuremath{0.9828}. In $P$ every conditional state is pure (not shown).
  (c)~Bulk ($k=h$) entanglement of the receiver qubit $B$: one-tangle $\tau_1$, $\sum C^2$ over partners within
  $\pm4$ cells, residual $\tau_1-\sum C^2$, intracell concurrence $C_{\mathrm{intra}}$ and mean conditional
  one-tangle $\mathbb{E}_s\tau_1(B|s)$ (grey dotted); short-dashed: SB. The pairwise share $\sum C^2/\tau_1$ falls
  from \ensuremath{0.991}{} at $g_c/10$ to \ensuremath{0.237}{} at $g_c$. Above $g_c$ the residual of the cat is
  its parity bit ($\tau_1=\ensuremath{0.867}$, SB: \ensuremath{0.0180}{} at $2g_c$), so the entanglement reading is
  restricted to $g\le g_c$.
  (d)~Bulk Lemma-4 gap when the receiver knows $2+2m$ $A$ bits (own and neighbor bits plus $m$ further cells on
  each side); colored: $k=h$ at $g=g_c/2$, $g_c$ and $2g_c$ (cat solid, SB dashed); grey: $g=g_c$ at $k=h/2$
  (diamonds) and $k=2h$ (squares). At $g_c$ ($k=h$) it falls from \ensuremath{29.84}\,\% to \ensuremath{3.42}\,\% with \ensuremath{16}{}
  bits (\ensuremath{88.5}\,\% removed, not converged); at $2g_c$ the cat value falls to the SB value
  (\ensuremath{0.28}\,\%). With neighbor bits the conditional state is thus mixed mainly because unobserved
  farther cells are correlated with the receiver.
  All quantities are exact (ED or free fermions) and exactly outcome-averaged.}
  \label{fig:4}\label{fig:mechanism}
\end{figure}

The gap $\Gamma_{\mathrm{nbr}}$ has two parts,
\begin{equation}
\Gamma_{\mathrm{nbr}}=\left(\mathrm{NET}_u-\mathrm{CI}_{\mathrm{opt}}\right)+\mathbb{E}_s\!\left[\left(1-|\mathbf r_s|\right)\lambda_s\right],
\label{eq:transition-gap}
\end{equation}
where $\mathbf r_s$ is the Bloch vector of the receiver's conditional state given the neighbor bits $s$ and $\lambda_s$ is the norm of its conditional field. The former is the value of the additional bit for coherent feedback (at $g_c$ and $h=k=1$, NET$_u$ exceeds CI$_{\mathrm{opt}}$, \ensuremath{47.92}\ versus \ensuremath{29.95}\,\%). The latter equals RST$_{\mathrm{nbr}}-\mathrm{NET}_u$ by Lemma~4 and is the cost of conditional-state impurity (\ensuremath{29.84}\,\% at the same point), called the Lemma-4 gap below. The identity holds for any state; it is confirmed to \ifmmode\mbox{machine precision (\ensuremath{<10^{-13}})}\else machine precision (\ensuremath{<10^{-13}})\fi\ in \ensuremath{648}\ ED receiver cases and \ensuremath{296}\ bulk points at $h=k=1$, and in \ensuremath{576}\ and \ensuremath{592}\ cases at the other couplings (Figure~\ref{fig:4}a).

{}

In a single cell $|\mathbf r_s|=1$, so rotation and reset coincide \cite{HottaIkeda2025}; the same holds for the product state $P$, where $1-|\mathbf r_s|$ stays below \ifmmode\mbox{machine precision (\ensuremath{<10^{-13}})}\else machine precision (\ensuremath{<10^{-13}})\fi\ in \ensuremath{288}\ cases. In the fully charged network they do not coincide. At $g_c$ ($h=k=1$) the mean $|\mathbf r_s|$ is \ensuremath{0.9828}, with \ensuremath{0.9378}\ on the branch where the two neighbor bits disagree (probability \ensuremath{0.2174}) and \ensuremath{0.9953}\ where they agree (Figure~\ref{fig:4}b). These lengths are close to unity, but the impurity is weighted by $\lambda_s\gg E_B^{\max}$. At $g_c/2$ the mean is \ensuremath{0.9969}\ and the Lemma-4 gap \ensuremath{5.89}\,\%. At $g_c$ the mean and the Lemma-4 gap are \ensuremath{0.9773}\ and \ensuremath{39.87}\,\% at $(1,0.5)$, and \ensuremath{0.9924}\ and \ensuremath{30.60}\,\% at $(1,2)$.

Giving the receiver further $A$ bits locates the origin of the impurity (Figure~\ref{fig:4}d). These bits cannot raise RST$_{\mathrm{nbr}}$ (Proposition~3), but they raise the rotation value. At $g_c$ the Lemma-4 gap falls from \ensuremath{29.84}\,\% with the neighbor bits to \ensuremath{3.42}\,\% with \ensuremath{16}\ bits, which removes \ensuremath{88.5}\,\% of it (not converged; the last step changes it by \ensuremath{0.11}\ percentage points). It saturates at \ensuremath{1.75}\,\% at $g_c/2$ and falls to \ensuremath{6.97}\,\% at $(1,0.5)$ and \ensuremath{1.77}\,\% at $(1,2)$ (at $g_c$, \ensuremath{12}\ bits). With neighbor bits, the receiver's conditional state is thus mixed mainly because unobserved non-neighbor cells are correlated with it. Only when all $A$ bits are known are the unmeasured qubits the other receivers, so that the residual impurity is entanglement with them. In the ED eigenstates $T$ of Figure~\ref{fig:4}a at $h=k=1$, all bits give a mean $|\mathbf r_s|\ge\ensuremath{0.9942}$ and a Lemma-4 gap of at most \ensuremath{10.48}\,\%, against $\ge\ensuremath{0.9720}$ and \ensuremath{54.65}\,\% with neighbor bits.

Monogamy data characterize the entanglement of the receiver for $g\le g_c$ (Figure~\ref{fig:4}c). The pairwise share $\sum C^2/\tau_1$ of the one-tangle $\tau_1$, with concurrences $C$ of partners within $\pm4$ cells \cite{Wootters1998,CKW2000,OsborneVerstraete2006,OsborneNielsen2002}, falls from \ensuremath{0.991}\ at $g_c/10$ and \ensuremath{0.782}\ at $g_c/2$ to \ensuremath{0.237}\ at $g_c$, where $\tau_1=\ensuremath{0.6993}$, $\sum C^2=\ensuremath{0.1654}$ and the residual is \ensuremath{0.534}. At $g_c$ the only entangled pair containing $B$ is $(A,B)$ for $k=h$ and $k=2h$; at $k=h$ its concurrence is \ensuremath{0.4067}, and the bond pair has a Wootters quantity of \ensuremath{-7.04\times10^{-4}}, hence zero concurrence. The bond-pair onset is not a marker of the transition: it lies at $g/g_c\approx\ensuremath{1.004}$ for $k=h$ and at \ensuremath{0.201}\ for $k=h/2$, where the pairwise share at $g_c$ is \ensuremath{0.127}\ (\ensuremath{0.350}\ at $k=2h$). The two-cell log-negativity vanishes beyond a distance of \ensuremath{2}\ cells, apart from a negligible \ensuremath{3.5\times10^{-9}}\ at the next distance (SB, $(1,2)$). Toward $g_c$, the entanglement of the receiver therefore becomes predominantly non-pairwise, and conditioning on the neighbor bits removes most of it: the mean conditional one-tangle $\mathbb{E}_s\tau_1(B|s)$ is \ensuremath{0.0335}\ at $g_c$, and the Lemma-4 gap, the last term of Equation~(\ref{eq:transition-gap}), is \ensuremath{0.512}\ times $\mathbb{E}_s[\tau_1(B|s)\lambda_s]$.

Above $g_c$ this reading does not apply. At $2g_c$ the residual of the cat is its parity bit: $\tau_1=\ensuremath{0.867}$ and the pairwise share is \ensuremath{0.0168}\ (cat), against \ensuremath{0.0180}\ and \ensuremath{0.807}\ (SB), with identical concurrences. The least pure branch has $|\mathbf r_s|=\ensuremath{0.6833}$ (cat; bits disagree) and \ensuremath{0.9748}\ (SB; the least probable branch, with bits that agree), and the Lemma-4 gap is \ensuremath{32.92}\,\% and \ensuremath{0.41}\,\%. Further bits reveal the sign of the cat: with \ensuremath{16}\ bits its Lemma-4 gap falls to \ensuremath{0.28}\,\%, the SB value (\ensuremath{0.28}\,\%).
{}\section{Finite Networks and Topology}\label{sec:topology}

Exact diagonalization extends these results to path, ring, starA (hub sends) and starB (hub receives) networks with $N=\ensuremath{3}$--\ensuremath{8}\ cells at $h=k=1$ and with $N\le\ensuremath{6}$ at the other couplings. Free fermions treat open paths and rings of $N=\ensuremath{64}$ cells, and a leaf-symmetric reduction treats starB networks with up to $M=31$ leaves ($M=63$ for the top gap alone). To separate topology from bond count, each receiver is classified by its local environment $(d_A,d_B)$, the number of bonds on the $A$ and $B$ qubits of its cell. A ring contains only $(1,1)$ cells. A path adds one $(0,1)$ and one $(1,0)$ end cell, starA consists of $(0,1)$ leaves and an $(M,0)$ hub, and starB of $(1,0)$ leaves and a $(0,M)$ hub (Figure~\ref{fig:1}b).

\subsection{Local Environment}\label{sec:topology-environment}

\begin{figure}[!htbp]
\centering
\includegraphics[width=\linewidth]{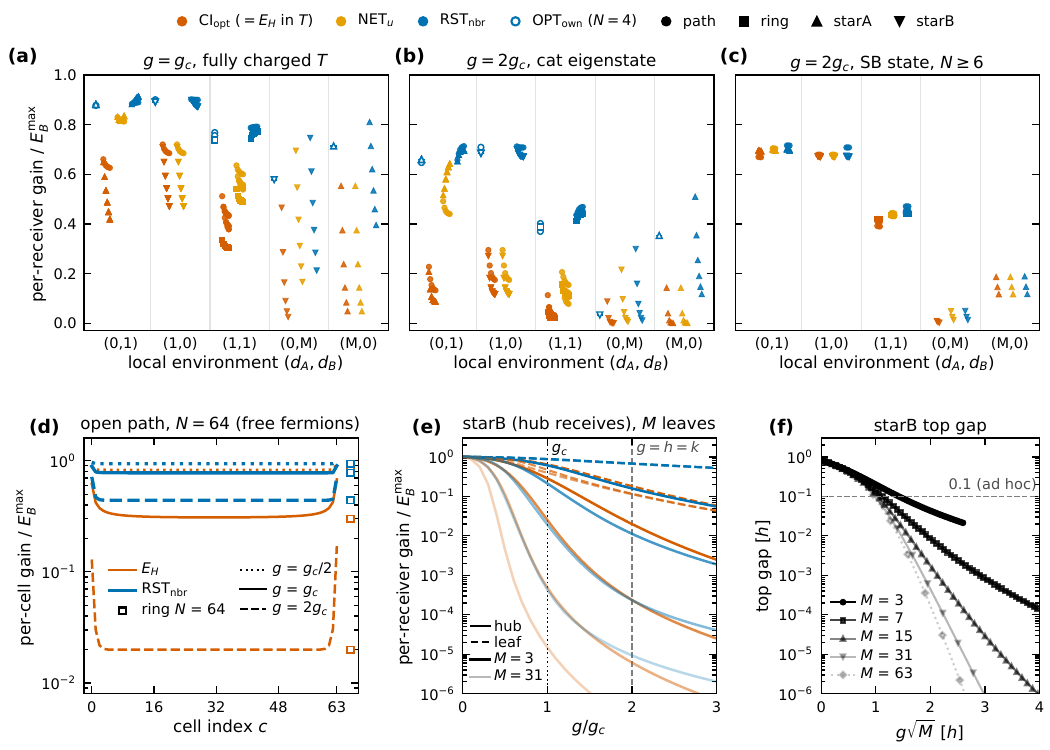}
\caption{\textbf{Finite networks: topology acts through the local environment of each receiver} ($h=k=1$).
(a)--(c) Per-receiver gain, in units of $E_B^{\max}$, of the optimal coherent own-bit feedback
CI$_{\rm opt}$ (vermillion; it equals the Hotta-rule value $E_H$ in the exact eigenstate $T$ to
\ifmmode\mbox{machine precision (\ensuremath{<10^{-13}})}\else machine precision (\ensuremath{<10^{-13}})\fi), of coherent feedback on the neighbor bits NET$_u$ (orange) and of dissipative feedback on
the neighbor bits RST$_{\rm nbr}$ (blue), for every receiver of the path, ring, starA (hub sends) and starB
(hub receives) networks with $N=\ensuremath{3}$--$\ensuremath{8}$ cells (exact diagonalization; marker shape =
topology), grouped by the local environment $(d_A,d_B)$ of the receiving cell ($M$: hub degree).
Open symbols: general own-bit optimum OPT$_{\rm own}$ for $N=4$ (semidefinite-programming [primal, dual]
brackets, all narrower than \ensuremath{8.5\times10^{-8}}\,$h$ and hidden by the symbols).
(a) $g=g_c$, where the fully charged state is unique. Within a generic local-environment class at fixed $N$
the RST$_{\rm nbr}$ values differ by at most \ensuremath{0.043}\,$E_B^{\max}$, whereas classes differ
by \ensuremath{0.122}--\ensuremath{0.145}\,$E_B^{\max}$.
(b) Equal couplings $g=h=k=2g_c$ (ordered phase), exact cat eigenstate.
(c) $g=2g_c$, symmetry-broken (SB) state, $N\geq 6$ only: the finite-$N$ SB state built from the top states
of the two parity sectors is not an eigenstate, and its energy deficit falls from \ensuremath{0.078}\,$h$
at $N=3$ to \ensuremath{0.0094}\,$h$ at $N=6$.
(d) Open path with $N=\ensuremath{64}$ cells (free fermions): per-cell $E_H$ (vermillion) and RST$_{\rm nbr}$ (blue)
versus cell index at $g=g_c/2$ (dotted), $g_c$ (solid) and $2g_c$ (dashed, exact cat eigenstate). Squares at
the right edge: ring with the same $N$, which reproduces the bulk ($E_H$ at $g_c$: \ensuremath{0.0343775}\,$h$ against
the bulk value \ensuremath{0.0343688}\,$h$). At $2g_c$ the end cell whose $B$ qubit has no bond holds \ensuremath{8.54}\
times the bulk $E_H$.
(e) starB in the leaf-symmetric reduction: hub (solid) and leaf (dashed) $E_H$ (vermillion) and
RST$_{\rm nbr}$ (blue) versus $g/g_c$ for $M=3$, 7, 15 and 31 leaves (opacity decreases with $M$). The hub
gain collapses with $M$ for dissipative as well as coherent feedback (hub RST$_{\rm nbr}$ at $g_c$:
\ensuremath{0.611}\,$E_B^{\max}$ for $M=3$, \ensuremath{4.28\times10^{-4}}\,$E_B^{\max}$ for $M=31$),
while a leaf keeps \ensuremath{0.862}--\ensuremath{0.891}\,$E_B^{\max}$ with RST$_{\rm nbr}$.
(f) starB top gap versus $g\sqrt{M}$ ($M=63$: gap only). The dashed horizontal line is an ad hoc gap
criterion, top gap $=\ensuremath{0.1}\,h$; the couplings at which the gap crosses it give
$g^*\sqrt{M}=\ensuremath{1.421}$, \ensuremath{1.124}, \ensuremath{1.032}, \ensuremath{0.994}\ and
\ensuremath{0.977}\ for $M=3$, 7, 15, 31 and 63. This is an observation, not a derived scaling law
(leaf-symmetric subspace, checked against full diagonalization for $M=3$ and 7).
Dotted vertical lines: $g_c$; dashed vertical line: equal couplings $g=h=k$.}
\label{fig:5}\label{fig:topology}
\end{figure}

The local environment organizes the dissipative optimum. At $g_c$ and fixed $N$, RST$_{\mathrm{nbr}}$ differs by at most \ensuremath{0.043}\,$E_B^{\max}$ within a generic class and by \ensuremath{0.122}--\ensuremath{0.145}\,$E_B^{\max}$ between classes (Figure~\ref{fig:5}a). This agrees with Proposition~3, in which RST$_{\mathrm{nbr}}$ depends only on the field statistics of the receiver and on its local energy. Rotations are less local, in line with Figure~\ref{fig:4}d. For NET$_u$ the within-class spread is \ensuremath{0.214}\ and the between-class difference \ensuremath{0.266}--\ensuremath{0.334}; for $E_H$ they are \ensuremath{0.214}\ and \ensuremath{0.152}--\ensuremath{0.333}\ (in units of $E_B^{\max}$), so the local environment does not dominate $E_H$ at $g_c$.

{}

In the ordered phase the classes persist (Figure~\ref{fig:5}b,c). For the SB state, RST$_{\mathrm{nbr}}$ at $2g_c$ has a spread of at most \ensuremath{0.054}\,$E_B^{\max}$ and between-class differences of \ensuremath{0.255}--\ensuremath{0.279}\,$E_B^{\max}$ over $N=\ensuremath{3}$--\ensuremath{8}; the largest values occur at $N=3$. The finite-$N$ SB state is not an eigenstate (Section~\ref{sec:model-ordered}), so Figure~\ref{fig:5}c shows $N\ge6$ only. There CI$_{\mathrm{opt}}$, NET$_u$ and RST$_{\mathrm{nbr}}$ nearly coincide within each generic class, whereas in the cat eigenstate they remain separated (Figure~\ref{fig:5}b).

\subsection{Rings, Paths and Stars}\label{sec:topology-networks}

A ring has a single class and converges to the bulk. At $g_c$ and $N=\ensuremath{64}$, $E_H=\ensuremath{0.0343775}\,h$ against the bulk value \ensuremath{0.0343688}\,$h$ (finite-size difference \ensuremath{8.75\times10^{-6}}\,$h$), and RST$_{\mathrm{nbr}}=\ensuremath{0.0892101}\,h$ against \ensuremath{0.0892187}\,$h$. The contrast already appears at $N=8$, with $E_H=\ensuremath{30.44}\,\%$ and RST$_{\mathrm{nbr}}=\ensuremath{77.28}\,\%$. Per-cell RST$_{\mathrm{nbr}}$ at $2g_c$ rises in the ring from \ensuremath{0.41}\,$E_B^{\max}$ at $N=3$ to \ensuremath{0.44}\,$E_B^{\max}$ at $N=8$, whereas in the path it falls from \ensuremath{0.60}\,$E_B^{\max}$ to \ensuremath{0.51}\,$E_B^{\max}$ as the weight of the end cells decreases.

Open paths show how a missing bond acts (Figure~\ref{fig:5}d). Interior cells approach the bulk values, slowly at $g_c$, and the end cells exceed them. The Bob-unbonded end cell ($d_B=0$) holds \ensuremath{2.264}\ times the bulk $E_H$ at $g_c$ and \ensuremath{8.54}\ times at $2g_c$; the Alice-unbonded end cell holds \ensuremath{2.069}\ and \ensuremath{6.48}\ times. RST$_{\mathrm{nbr}}$ is enhanced far less, by factors of \ensuremath{1.157}\ and \ensuremath{1.146}\ at $g_c$. A Bob-unbonded receiver has no bond term in $H_r^{\mathrm{can}}$, and its own bit is its only neighbor bit, so that NET$_u=\mathrm{CI}_{\mathrm{opt}}$ and RST$_{\mathrm{nbr}}=\mathrm{RST}_{\mathrm{own}}$. The starB leaves belong to this class and keep coherent capacity: at $g_c$, $E_H$ is \ensuremath{0.650}\,$E_B^{\max}$ for $M=3$ and \ensuremath{0.390}\,$E_B^{\max}$ for $M=31$, above the bulk \ensuremath{29.95}\,\%. A free $B$ qubit alone is not sufficient, however, because the gains of the starA hub, an $(M,0)$ cell, fall with $N$ (Figure~\ref{fig:5}a).

The starB hub loses its gain with $M$ for coherent and for dissipative feedback (Figure~\ref{fig:5}e). At $g=\ensuremath{0.3}\,h$ its $E_H$ is \ensuremath{0.0736}, \ensuremath{0.0333}, \ensuremath{0.00384}\ and \ensuremath{8.91\times10^{-5}}\,$h$ for $M=3$, 7, 15 and 31. At $g_c$ its RST$_{\mathrm{nbr}}$ falls from \ensuremath{0.611}\,$E_B^{\max}$ ($M=3$) to \ensuremath{4.28\times10^{-4}}\,$E_B^{\max}$ ($M=31$), while a leaf keeps \ensuremath{0.862}--\ensuremath{0.891}\,$E_B^{\max}$. The top gap closes at a coupling that shrinks with $M$: with an ad hoc criterion, top gap $<\ensuremath{0.1}\,h$, the crossing gives $g^*\sqrt{M}=\ensuremath{1.421}$, \ensuremath{1.124}, \ensuremath{1.032}, \ensuremath{0.994}\ and \ensuremath{0.977}\ for $M=3$, 7, 15, 31 and 63 (Figure~\ref{fig:5}f). This is an observation, not a derived scaling law; the gap is that of the leaf-symmetric subspace, checked against full ED for $M=3$ and 7 only. Hub orientation matters mainly for rotations from eigenstates. For $g\le g_c$ the starA/starB ratio of total gains is \ensuremath{0.897}--\ensuremath{0.999}\ for $E_H$, \ensuremath{1.003}--\ensuremath{1.702}\ for NET$_u$ and \ensuremath{1.001}--\ensuremath{1.074}\ for RST$_{\mathrm{nbr}}$. For $g>g_c$ the NET$_u$ ratio is \ensuremath{1.21}--\ensuremath{9.25}\ in the cat but \ensuremath{0.847}--\ensuremath{1.110}\ in the SB state, where the RST$_{\mathrm{nbr}}$ ratio is \ensuremath{0.847}--\ensuremath{1.112}\ ($N=\ensuremath{3}$--\ensuremath{8}, including the small $N$ with the energy deficit noted above).

\subsection{General Own-Bit Channels and Remote Bits}\label{sec:topology-channels}

An SDP brackets the optimum over all own-bit channels, OPT$_{\mathrm{own}}$, for $N=4$ with widths below \ensuremath{8.5\times10^{-8}}\,$h$ (Figure~\ref{fig:S7}). Per cell at $g_c$, OPT$_{\mathrm{own}}$ is \ensuremath{0.0947335}\,$h$ (path), \ensuremath{0.0846501}\,$h$ (ring), \ensuremath{0.0963225}\,$h$ (starA) and \ensuremath{0.0932714}\,$h$ (starB). It exceeds the better of CI$_{\mathrm{opt}}$ and RST$_{\mathrm{own}}$ by \ensuremath{1.35}--\ensuremath{1.62}\,\% of $E_B^{\max}$ at $g_c/2$ and by \ensuremath{3.93}--\ensuremath{5.37}\,\% at $g_c$; for the SB state above $g_c$ the excess is at most \ensuremath{3.10}\,\% (energy deficit at $N=4$ up to \ensuremath{0.038}\,$h$). At $2g_c$, OPT$_{\mathrm{own}}$ per cell in the ring is \ensuremath{0.0444306}\,$h$ in the cat and \ensuremath{0.0487190}\,$h$ in the SB state. In the product state $P$, OPT$_{\mathrm{own}}=E_B^{\max}$ for every topology and $g$, and the excess vanishes. Proposition~3 bounds OPT$_{\mathrm{own}}$ by RST$_{\mathrm{nbr}}$. Remote bits raise rotation gains but cannot raise the exact optimum. In $T$ ($N=\ensuremath{3}$--\ensuremath{8}, $h=k=1$), the optimal unitary given every $A$ bit, ALL$_u$, exceeds NET$_u$ for \ensuremath{630/630}\ receivers with remote bits, by \ensuremath{2.32\times10^{-4}}\ to \ensuremath{0.0633}\,$h$ per receiver (at least \ensuremath{0.00279}\,$h$ per cell). The difference vanishes in $P$ to \ifmmode\mbox{machine precision (\ensuremath{<10^{-13}})}\else machine precision (\ensuremath{<10^{-13}})\fi, and dissipative feedback with all bits equals RST$_{\mathrm{nbr}}$ to \ifmmode\mbox{machine precision (\ensuremath{<10^{-13}})}\else machine precision (\ensuremath{<10^{-13}})\fi. In the ring with $N=8$ at $g_c$, ALL$_u$ reaches \ensuremath{73.69}\,\% against RST$_{\mathrm{nbr}}=\ensuremath{77.28}\,\%$.

\subsection{No Universal Ranking}\label{sec:topology-ranking}

These results do not yield a universal ranking of topologies. At $h=k=1$ and $N=\ensuremath{3}$--\ensuremath{8}, the ring is last for RST$_{\mathrm{nbr}}$ in \ensuremath{30/30}\ cases per cell and in \ensuremath{30/30}\ per bond ($N$ bonds for the ring, $N-1$ otherwise); at $N=8$ and $g_c$ the order is \ifmmode\mbox{starA \ensuremath{>} path \ensuremath{>} starB \ensuremath{>} ring}\else starA \ensuremath{>} path \ensuremath{>} starB \ensuremath{>} ring\fi\ with both normalizations. With the loss per bond relative to isolated cells, the ring is last in only \ensuremath{10/30}\ cases (\ensuremath{4/12}\ for $g\le g_c$). Orders also change with size: $E_H$ per cell at $2g_c$ orders the topologies as \ifmmode\mbox{starB \ensuremath{>} path \ensuremath{>} starA \ensuremath{>} ring}\else starB \ensuremath{>} path \ensuremath{>} starA \ensuremath{>} ring\fi\ at $N=5$ and as \ifmmode\mbox{starB \ensuremath{>} starA \ensuremath{>} path \ensuremath{>} ring}\else starB \ensuremath{>} starA \ensuremath{>} path \ensuremath{>} ring\fi\ at $N=6$. They change with the couplings as well ($N\le\ensuremath{6}$; Figure~\ref{fig:S10}): \ensuremath{437/736}\ order comparisons differ from those at $(1,1)$. The best topology for per-cell RST$_{\mathrm{nbr}}$ differs from $(1,1)$ in \ensuremath{16/16}\ cases with $g\le g_c$ and \ensuremath{20/20}\ with $g>g_c$ at $(1,0.5)$, and in \ensuremath{4/16}\ and \ensuremath{6/20}\ at $(1,2)$. The ring is last per cell in \ensuremath{36/36}, \ensuremath{12/36}\ and \ensuremath{36/36}\ cases at $(1,1)$, $(1,0.5)$ and $(1,2)$.

What survives these changes is the coherent--dissipative contrast at $g_c$: at $N=6$, $E_H<\mathrm{RST}_{\mathrm{nbr}}$ for every topology and all three couplings (\ensuremath{12/12}), for example, \ensuremath{0.170}\ against \ensuremath{0.559}\,$E_B^{\max}$ in the ring at $(1,0.5)$. Topology statements are therefore made per receiver, in its local environment, in this protocol class and for $N\le\ensuremath{8}$. Studies of battery topology under unitary or dissipative dynamics \cite{Liu2026PRA,Wang2026PRA,Sarkis2026} address a different class of operations, and their rankings do not transfer. A decrease of per-receiver energy with the number of receivers is known for one-to-many QET in ground states \cite{Ikeda2024hyperbolic}; the hub results above show that, in coupled fully charged cells, a comparable decrease also affects the exact neighbor-bit optimum of a receiving hub.
{}\section{What the Product-State Model Gets Wrong}\label{sec:product}

\begin{figure}[!htbp]
\centering
\includegraphics[width=0.86\linewidth]{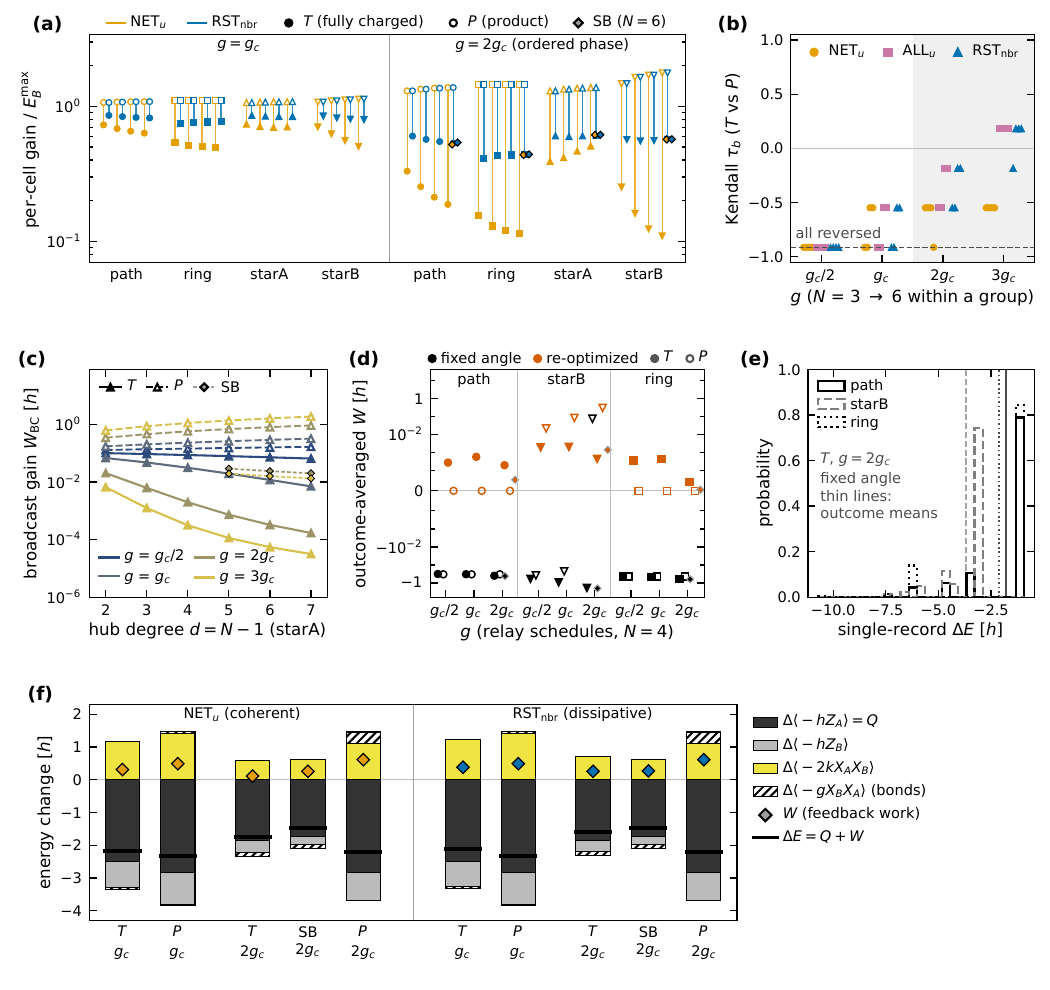}
\caption{\textbf{What the product-state model gets wrong} ($h=k=1$). The fully charged eigenstate $T$ is
compared with the product $P$ of single-cell top states.
(a) Per-cell NET$_u$ (orange) and RST$_{\rm nbr}$ (blue) in units of $E_B^{\max}$ from $T$ (filled) and $P$
(open), $N=3$--6 from left to right within each topology, at $g_c$ and at $2g_c$ (exact cat eigenstate);
diamonds: SB state, $N=6$ only. Over $N=3$--6, the four topologies and the computed couplings $g\le g_c$,
$P$ overestimates NET$_u$ by a factor \ensuremath{1.10}--\ensuremath{2.25}; in the ordered phase by
\ensuremath{2.71}--\ensuremath{101}\ (cat) and \ensuremath{2.24}--\ensuremath{9.00}\ (SB, $N=6$).
(b) Kendall $\tau_b$ between the per-cell orders of the four topologies obtained from $T$ and from $P$ at each
$(N,g)$, computed tie-aware because $P$ contains ties; $N=3\rightarrow6$ from left to right within each group.
Dashed line: the most negative value allowed by the single tie of $P$ (\ensuremath{-0.913}), i.e., every pair
that $P$ orders strictly is reversed in $T$. For $g\le g_c$ the order from $T$ is tie-compatible with the order
from $P$ in \ensuremath{0/8}\ cases for NET$_u$, \ensuremath{0/8}\ for ALL$_u$ and
\ensuremath{0/8}\ for RST$_{\rm nbr}$, with $\tau_b$ between \ensuremath{-0.91}\ and
\ensuremath{-0.55}. Own-bit protocols are topology independent in $P$ and are not shown. These are raw
per-cell orders of two initial states, not topology rankings.
(c) starA broadcast: the hub Alice $A_0$ measures once and sends her bit to her own $B_0$ and to the $d=N-1$
neighboring receivers; total gain with optimal SU(2) feedback versus $d$ at $g=g_c/2$, $g_c$, $2g_c$ and $3g_c$: from $P$ (open; dashed: closed form linear in $d$, agreement
to \ifmmode\mbox{machine precision (\ensuremath{<10^{-13}})}\else machine precision (\ensuremath{<10^{-13}})\fi) and from $T$ (filled), where the gain falls with $d$ at every $g$, from \ensuremath{0.1005}\,$h$
($d=\ensuremath{2}$) down to \ensuremath{3.13\times10^{-5}}\,$h$ ($d=\ensuremath{7}$, $3g_c$); diamonds: SB state, $d\ge5$ only.
(d) Relay schedules (path $0\to1\to2\to3$; starB with hub revisits $1\to0$, $0\to2$, $2\to0$, $0\to3$,
$3\to0$; ring $0\to1\to2\to3\to0$), $N=4$, at $g_c/2$, $g_c$ and $2g_c$: outcome-averaged $W$ with the fixed
Hotta--Ikeda angle (black) and with re-optimized angles (vermillion), from $T$ (filled, left) and $P$ (open, right); small
grey diamonds: SB state at $2g_c$ ($N=4$, energy deficit up to \ensuremath{0.038}\,$h$). Symmetric
logarithmic axis. With the fixed angle every plotted schedule from $T$ gives $W<0$ (\ensuremath{9/9}; over all
computed cases \ensuremath{64/64}), and so does $P$ for $g\le g_c$ (\ensuremath{32/32}): the failure is caused by the
fixed angle and the cross-cell direction, not by the state. With re-optimized angles $W>0$ from $T$ in
\ensuremath{64/64}\ cases, but $W\le\ensuremath{0.00330}\,h$.
(e) Probability-weighted distribution of the single-record energy change $\Delta E$ of the network ($T$,
$g=2g_c$, fixed angle, $N=4$) for the three relay schedules; vertical lines: outcome means. One randomly drawn
record per topology reproduces the outcome-averaged order of the three topologies with probability
\ensuremath{0.6716}.
(f) Term-resolved first-law ledger, path $N=4$, for NET$_u$ (left) and RST$_{\rm nbr}$ (right) at $g_c$ and
$2g_c$ from $T$, SB ($2g_c$; $N=4$ deficit as in (d)) and $P$: changes of the field terms of the $A$ qubits (meter energy $Q$, not heat)
and of the $B$ qubits, of the intracell couplings and of the intercell bonds (hatched); diamonds: feedback
work $W$; black bars: $\Delta E=Q+W$, which holds to \ifmmode\mbox{machine precision (\ensuremath{<10^{-13}})}\else machine precision (\ensuremath{<10^{-13}})\fi\ in all \ensuremath{56}\ ledger rows. The bond term
decreases from $T$ (\ensuremath{12/12}) and increases from $P$ (\ensuremath{12/12}; NET$_u$, four
topologies, $N=4$).}
\label{fig:6}\label{fig:productstate}
\end{figure}

Charging each cell independently and then switching on the bonds produces the product $P$ of cell top states, not the fully charged state $T$ of the coupled network (Section~\ref{sec:model}). $P$ is easy to analyze, which makes it a tempting stand-in for $T$. Figure~\ref{fig:6} compares $P$ and $T$ for the same Hamiltonian and protocols at $h=k=1$, always with exact outcome averages; single records appear only as distributions.

{}

\subsection{Magnitudes, Scaling and Order}\label{sec:product-magnitudes}

$P$ overestimates the gains of both feedback classes. Over $N=3$--6, the four topologies and the computed couplings $g\le g_c$, the ratio of the value from $P$ to that from $T$ is \ensuremath{1.10}--\ensuremath{2.25}\ for NET$_u$ and \ensuremath{1.06}--\ensuremath{1.48}\ for RST$_{\mathrm{nbr}}$ (Figure~\ref{fig:6}a). In the ordered phase the ratios from the exact cat eigenstate are \ensuremath{2.71}--\ensuremath{101}\ (NET$_u$) and \ensuremath{2.15}--\ensuremath{9.76}\ (RST$_{\mathrm{nbr}}$); for NET$_u$ the SB state at $N=6$, where its energy deficit is small (Experimental Section), gives \ensuremath{2.24}--\ensuremath{9.00}.

Hub broadcast scaling flips. When the starA hub Alice measures once and sends her bit to her own Bob and to the $d=N-1$ neighboring receivers, the total gain with optimal SU(2) feedback from $P$ grows linearly with $d$ (closed form, agreement to \ifmmode\mbox{machine precision (\ensuremath{<10^{-13}})}\else machine precision (\ensuremath{<10^{-13}})\fi). From $T$ it falls with $d$ at every $g$ (Figure~\ref{fig:6}c), from \ensuremath{0.1005}\,$h$ at $d=\ensuremath{2}$ to \ensuremath{0.00703}\,$h$ at $d=7$ and $g_c$, the smallest value for $g\le g_c$, and to \ensuremath{3.13\times10^{-5}}\,$h$ at $d=\ensuremath{7}$ and $3g_c$ (cat state). The SB state at $d=7$ gives \ensuremath{0.0200}\,$h$ at $2g_c$ and \ensuremath{0.0133}\,$h$ at $3g_c$.

$P$ also misorders the per-cell values. Because it contains exact ties (path and starA coincide to \ifmmode\mbox{machine precision (\ensuremath{<10^{-13}})}\else machine precision (\ensuremath{<10^{-13}})\fi, and own-bit protocols do not depend on topology), the comparison must be tie-aware, and it is vacuous for own-bit protocols. For NET$_u$, ALL$_u$ and RST$_{\mathrm{nbr}}$ at $g\le g_c$, the order from $T$ is tie-compatible with that from $P$ in \ensuremath{0/8}\ cases each, \ensuremath{38/40}\ of the pairs that $P$ orders strictly are reversed in $T$, and the Kendall coefficient $\tau_b$ lies between \ensuremath{-0.91}\ and \ensuremath{-0.55}, with \ensuremath{-0.913}\ the lowest value the tie allows (Figure~\ref{fig:6}b). These are raw per-cell orders that contrast two initial states, not bond-normalized topology rankings (Section~\ref{sec:topology}).

\subsection{Relay Schedules and Single Records}\label{sec:product-schedules}

Cross-cell steps (Alice $i\rightarrow$ Bob $j$) can be chained into relay schedules, including hub revisits on the star, which by Lemma~1 reduce to one feed-forward layer. With the fixed Hotta--Ikeda angle, the outcome-averaged $W$ from $T$ is negative in all \ensuremath{64/64}\ computed cases ($N=3$--6, four topologies, $g/g_c=1/2$, 1, 2 and 3), between \ensuremath{-8.99}\ and \ensuremath{-0.208}\,$h$ (Figure~\ref{fig:6}d), and likewise from the SB state (\ensuremath{32/32}, extremes at $N=3$). $P$ with the same angle also gives $W<0$, in \ensuremath{32/32}\ cases with $g\le g_c$ and \ensuremath{53/64}\ overall. The failure is therefore caused by the fixed angle, which is tuned to intracell correlations and applied in a cross-cell direction where they are weak or absent; it is not specific to $T$. Re-optimized angles give $W>0$ from $T$ in \ensuremath{64/64}\ cases, but only \ensuremath{2.06\times10^{-7}}--\ensuremath{0.00330}\,$h$ (SB, $N=6$: \ensuremath{6.88\times10^{-7}}--\ensuremath{0.00679}\,$h$), against $E_B^{\max}=\ensuremath{0.114748}\,h$ for an isolated cell.

A single record is a poor guide to these averages. One randomly drawn record per topology (path, starB, ring; $N=4$, fixed angle) reproduces the outcome-averaged order with probability \ensuremath{0.3027}, \ensuremath{0.3959}\ and \ensuremath{0.6716}\ from $T$ at $g_c/2$, $g_c$ and $2g_c$ (SB at $2g_c$: \ensuremath{0.7036}), and with \ensuremath{0.2656}, \ensuremath{0.2344}\ and \ensuremath{0.1836}\ from $P$ (Figure~\ref{fig:6}e).

\subsection{Term-Resolved Ledger}\label{sec:product-ledger}

The first-law ledger of Section~\ref{sec:locc} shows where the states differ; $\Delta E=Q+W$ holds to \ifmmode\mbox{machine precision (\ensuremath{<10^{-13}})}\else machine precision (\ensuremath{<10^{-13}})\fi\ in all \ensuremath{56}\ rows. In $P$ every measurement transfers the same meter energy, $Q=\ensuremath{-h/\sqrt{2}}$, whereas in the ledger rows of $T$ it ranges from \ensuremath{-0.6857}\ to \ensuremath{-0.3764}\,$h$. Feedback moves the bond energy in opposite directions (Figure~\ref{fig:6}f). For NET$_u$ on the path with $N=4$, the bond term changes by \ensuremath{-0.05713}\,$h$ ($T$) and \ensuremath{+0.07232}\,$h$ ($P$) at $g_c$, and by \ensuremath{-0.1021}\,$h$ ($T$), \ensuremath{-0.1327}\,$h$ (SB) and \ensuremath{+0.3624}\,$h$ ($P$) at $2g_c$. Over the four topologies it falls in \ensuremath{12/12}\ rows from $T$ and rises in \ensuremath{12/12}\ from $P$. The bonds of $T$ already hold energy, and feedback draws it down; those of $P$ start at zero mean, and feedback charges them. A term-resolved account is also informative for coherent charging: when an interacting many-body charger drives a qubit battery, the battery--charger interaction energy acts as a sink or a source depending on the regime, so the battery ergotropy alone does not identify where the energy comes from \cite{Murphy2026}.

Per-cell energies can also be defined by assigning half of each bond to the adjacent cells. In this half-bond partition, a positive canonical gain with a negative half-bond share occurs in \ensuremath{140/144}\ rows from $T$ at $N=4$, but also from $P$ (\ensuremath{48/48}\ for CI$_{\mathrm{opt}}$, \ensuremath{47/48}\ for NET$_u$, \ensuremath{47/48}\ for RST$_{\mathrm{nbr}}$) and from the SB state (\ensuremath{4/16}\ each). The sign flip is thus a property of the partition, not of $T$ (Figure~\ref{fig:S15}).
{}\section{Certification and Dynamic-Circuit Feasibility}\label{sec:hardware}

Every result in this section is a simulation: closed-form noise analysis, an exact density-matrix noise model, or Qiskit Aer \cite{Qiskit2024} with fake-backend noise models (Experimental Section). IBM backend names serve only as identifiers of stored calibration data. No quantum processor was used, and no hardware certification is claimed.

\subsection{Witness and Soundness Assumptions}\label{sec:hardware-witness}

Theorem~1 allows the communication advantage to be tested without assuming the prepared state. With $H_{\mathrm{rest}}=H-H_B^{\mathrm{can}}$, which acts only on the Alice register, Equation~(\ref{eq:locc-witness}) gives the witness
\begin{equation}
W=\langle H_B^{\mathrm{can}}\rangle_{\mathrm{f}}+\langle H_{\mathrm{rest}}\rangle_{\mathrm{i}}-\lambda_{\max},
\label{eq:hardware-witness}
\end{equation}
with final (f) and initial (i) expectation values. For every initial state $\rho_0$ and every Bob channel that does not depend on the record $\mu$, $W\le0$: the $X$ measurements leave the relevant expectation values unchanged, and a Stinespring isometry $V$ of the channel gives $H_{\mathrm{rest}}+V^{\dagger}H_B^{\mathrm{can}}V=V^{\dagger}HV\le\lambda_{\max}$. Thus $W>0$ certifies use of the record, provided that (i) the same $\rho_0$ is prepared in the $Z$, $X$ and reference circuits, without drift; (ii) Alice's measurement axis is exactly $X$; (iii) the measurement has no $\mu$-dependent physical back-action on Bob, such as measurement-induced Stark shifts or $ZZ$ crosstalk; (iv) Alice-side errors after the measurement are negligible beyond first order; (v) the readout mitigation is unbiased; and (vi) record errors only degrade the correlation between record and outcome. The witness is related to strong local passivity \cite{Alhambra2019} and complementary to the negative-energy signatures of QET experiments \cite{RodriguezBriones2023,Ikeda2023PRApplied} and to QET-based verification \cite{IkedaLowe2024QIP}. It tests the use of communication, not entanglement \cite{Haque2024aspects}.

\begin{figure}[!htbp]
\centering
\includegraphics[width=0.94\linewidth]{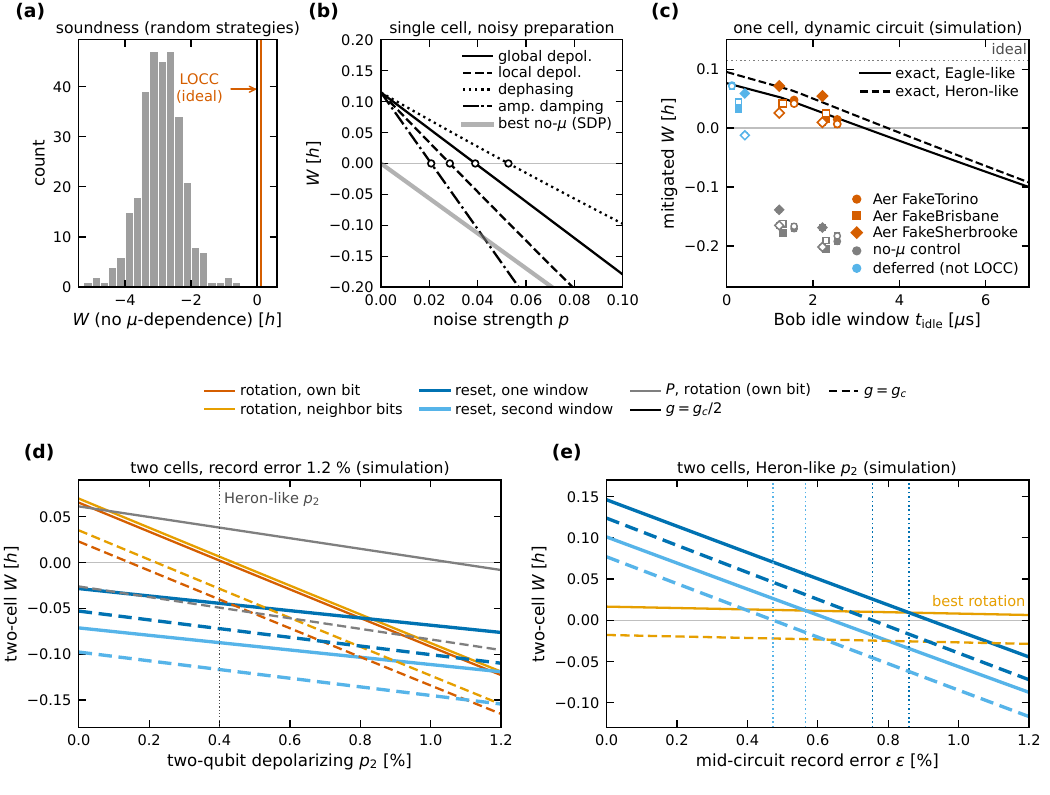}
\caption{\textbf{Certification and dynamic-circuit feasibility} ($h=k=1$). Panels (c)--(e) are simulations
(exact noise models and Qiskit Aer fake-backend noise models), not hardware data.
(a) Soundness of the witness $W$: histogram of $W$ for \ensuremath{300}\ random strategies in which Bob's operation
does not depend on the record $\mu$ (random initial states; random Bob channels from random isometries obtained
by QR decomposition of Gaussian matrices). None is positive (\ensuremath{0/300}; maximum \ensuremath{-0.726}\,$h$), whereas the ideal LOCC protocol gives
$W=E_B^{\max}=\ensuremath{0.114748}\,h$ (vertical line).
(b) Single cell with a noisy prepared state: LOCC witness (fixed angle) versus noise strength $p$ for global
depolarizing (zero at $p^*=\ensuremath{0.03899}$, closed form), local depolarizing (\ensuremath{0.02848}), dephasing
(\ensuremath{0.05271}) and amplitude damping (\ensuremath{0.02077}); open circles mark the zero crossings. Grey:
semidefinite-programming upper bound on $W$ over all $\mu$-independent strategies under global depolarizing
noise, which stays at or below zero.
(c) Simulation. Readout-mitigated $W$ of the one-cell dynamic circuit versus Bob's idle window $t_{\rm idle}$:
exact noise models (lines; Eagle-like and Heron-like parameter sets, zero crossings at \ensuremath{3.19}\ and
\ensuremath{3.73}\,$\mu$s) and Aer fake backends (FakeTorino, FakeBrisbane, FakeSherbrooke; best qubit pair
filled, median pair open; feed-forward latency $t_{\rm ff}=0$ and 1\,$\mu$s; $2\times10^{5}$ shots per circuit,
one job per circuit; error bars: one standard error, mostly smaller than the symbols). At
$t_{\rm ff}=1\,\mu$s the best pairs give $W=\ensuremath{0.0147}\pm\ensuremath{0.0037}$,
$\ensuremath{0.0152}\pm\ensuremath{0.0037}$ and $\ensuremath{0.0543}\pm\ensuremath{0.0036}$\,$h$; at
this latency the raw (unmitigated) $W$ is negative for best and median pairs alike (\ensuremath{6/6}), so
the certification rests on readout mitigation; it also assumes that the same $\rho_0$ is prepared in the $Z$, $X$ and reference
circuits. Grey: $\mu$-independent controls (\ensuremath{-0.206}\ to
\ensuremath{-0.139}\,$h$, \ensuremath{12}\ configurations). Light blue at the left edge:
deferred-measurement circuit, an emulation that is not LOCC. Dotted: ideal value.
(d) Simulation. Two cells prepared with the five-CX ansatz for the true top state, Heron-like noise with
\ensuremath{1.2}\,\% mid-circuit record error: $W$ versus the two-qubit depolarizing probability $p_2$ for the
rotation on the own bit (vermillion) and on the neighbor bits (orange), the conditional reset in one
mid-circuit window (blue) or with a second window (light blue), and for $P$ (grey), at $g=g_c/2$ (solid) and
$g_c$ (dashed). Dotted: Heron-like $p_2=\ensuremath{0.004}$.
(e) Simulation. The same two cells at the Heron-like $p_2$ versus the mid-circuit record error $\varepsilon$;
dotted vertical lines: record error below which the reset is positive and above the best rotation. These
thresholds depend on which five-CX angle solution is compiled (same ideal state): over the solutions they span
\ensuremath{0.80}--\ensuremath{0.86}\,\% ($g_c/2$) and \ensuremath{0.75}--\ensuremath{0.77}\,\%
($g_c$) for one window, and \ensuremath{0.51}--\ensuremath{0.57}\,\% and
\ensuremath{0.47}--\ensuremath{0.49}\,\% with a second window; the curves in (d) and (e) show one solution
and are indicative. At the Heron-like record error the reset is never simultaneously positive and above the best
rotation (\ensuremath{0/52}\ cases).}
\label{fig:7}\label{fig:certification}
\end{figure}

None of \ensuremath{300}\ random $\mu$-independent strategies gives a positive $W$ (\ensuremath{0/300}; maximum \ensuremath{-0.726}\,$h$), whereas the ideal protocol gives $W=E_B^{\max}=\ensuremath{0.114748}\,h$ (Figure~\ref{fig:7}a). The $\mu$-independent $W$ also stays nonpositive for Alice-axis tilts up to \ensuremath{0.5}\,rad on the scanned grid. Under Alice-side damping before the final re-read it stays negative below a damping parameter of \ensuremath{2/3}\ for one cell, and of \ensuremath{0.557}\ ($g_c/2$) and \ensuremath{0.462}\ ($g_c$) for a two-cell path.

{}

\subsection{Single-Cell Thresholds and Error Budget}\label{sec:hardware-cell}

For a noisy prepared cell, $W$ vanishes at $p^*=(w-\kappa)/(w+h^2/\xi)=\ensuremath{0.03899}$ for global depolarizing noise, and at \ensuremath{0.02848}, \ensuremath{0.05271}\ and \ensuremath{0.02077}\ for local depolarizing, dephasing and amplitude damping (Figure~\ref{fig:7}b). A record error $\varepsilon$ replaces $\eta$ by $(1-2\varepsilon)\eta$: the fixed-angle $W$ vanishes at $\varepsilon^*=\ensuremath{0.2566}$, whereas a re-optimized angle keeps $W>0$ for every $\varepsilon<1/2$ (Figure~\ref{fig:S11}). At $\varepsilon=0.02$ the re-optimized rotation gives \ensuremath{0.106}\,$h$ and the re-optimized conditional reset \ensuremath{0.0435}\,$h$.

The mid-circuit idle window dominates the error budget. Exact noise models with Eagle-like and Heron-like parameters give $W=\ensuremath{0.0239}$ and \ensuremath{0.0337}\,$h$ at feed-forward latency $t_{\mathrm{ff}}=1\,\mu$s, slopes of \ensuremath{-0.0255}\ and \ensuremath{-0.0269}\,$h$ per microsecond of idle window, and zero crossings at \ensuremath{3.19}\ and \ensuremath{3.73}\,$\mu$s (Figure~\ref{fig:7}c). In the Heron-like model the idle window, gates and record error individually cost \ensuremath{0.540}, \ensuremath{0.124}\ and \ensuremath{0.047}\ of $E_B^{\max}$, and all sources together \ensuremath{0.706}; the Eagle-like values are \ensuremath{0.462}, \ensuremath{0.277}, \ensuremath{0.058}\ and \ensuremath{0.791}.

\subsection{Fake-Backend Simulations of One Cell}\label{sec:hardware-aer}

Aer runs with FakeTorino, FakeBrisbane and FakeSherbrooke at $t_{\mathrm{ff}}=1\,\mu$s give readout-mitigated values on the best qubit pairs of $W=\ensuremath{0.0147}\pm\ensuremath{0.0037}$, $\ensuremath{0.0152}\pm\ensuremath{0.0037}$ and $\ensuremath{0.0543}\pm\ensuremath{0.0036}$\,$h$. At this latency the raw (unmitigated) $W$ is negative in \ensuremath{6/6}\ configurations, including the best pairs (\ensuremath{-0.072}, \ensuremath{-0.062}\ and \ensuremath{-0.0030}\,$h$), so a positive value rests on readout mitigation and on assumption (v). At $t_{\mathrm{ff}}=0$ the raw $W$ is positive in \ensuremath{1/6}\ configurations (\ensuremath{+0.014}\,$h$, FakeSherbrooke best pair). Controls with the same timing but no use of $\mu$ remain negative (\ensuremath{-0.206}\ to \ensuremath{-0.139}\,$h$, \ensuremath{12}\ configurations).

The Pauli estimator needs three settings for any graph. The smallest significance at $t_{\mathrm{ff}}=1\,\mu$s is \ensuremath{1.5}\ standard errors, and a $5\sigma$ result needs of the order of \ensuremath{10^{4}}--\ensuremath{10^{6}}\ shots per circuit, against \ensuremath{3987}\ without noise and \ensuremath{1.33\times10^{5}}\ and \ensuremath{6.24\times10^{4}}\ in the exact Eagle-like and Heron-like models (Figure~\ref{fig:S12}). An adapted estimator lowers the noiseless cost by a factor of \ensuremath{12.46}\ but is biased under noise, so it serves only as a diagnostic.

The deferred-measurement circuit avoids the idle window and reaches \ensuremath{0.0730}\,$\pm$\,\ensuremath{0.0036}, \ensuremath{0.0329}\,$\pm$\,\ensuremath{0.0037}\ and \ensuremath{0.0589}\,$\pm$\,\ensuremath{0.0036}\,$h$ on the same pairs. It is an emulation that is not LOCC: no classical record is produced, so it cannot test the communication step.

\subsection{Two Cells and Conditional Reset}\label{sec:hardware-twocell}

The true top state of two cells compiles to five CX gates with fidelity \ensuremath{0.9999966}\ ($g_c/2$), \ensuremath{0.9999878}\ ($g_c$) and \ensuremath{0.9999642}\ ($2g_c$, cat state). For $N=4$, 21 CX gates give only lower bounds, \ensuremath{\geq 0.9998}\ ($g_c/2$) and \ensuremath{\geq 0.999}\ ($g_c$) (Figure~\ref{fig:S14}). Noise nevertheless leaves little signal. In the Heron-like model the best two-cell $W$ at $g_c/2$ spans \ensuremath{0.0051}--\ensuremath{0.0159}\,$h$ over compiled five-CX angle solutions with the same ideal state, an indicative range. For $g\ge\ensuremath{0.4}\,h$ no sampled solution gives $W>0$ in either noise model, and the Eagle-like model is negative at every computed $g$ (\ensuremath{7/7}). On one FakeTorino line, \ifmmode\mbox{(81,80,92,99)}\else (81,80,92,99)\fi, at $g_c/2$ and $t_{\mathrm{ff}}=1\,\mu$s, all mitigated values are negative: \ensuremath{-0.135}\,$\pm$\,\ensuremath{0.0036}\,$h$ (rotation) and \ensuremath{-0.0635}\,$\pm$\,\ensuremath{0.0035}\,$h$ (reset) for the five-CX state, and \ensuremath{-0.0793}\,$\pm$\,\ensuremath{0.0035}\ and \ensuremath{-0.0648}\,$\pm$\,\ensuremath{0.0035}\,$h$ for $P$; this verdict applies to this line only. Even with perfect preparation of $T$, an optimistic bound, the Heron-like path with $N=4$ at $g_c/2$ gives \ensuremath{+0.128}, \ensuremath{+0.142}\ and \ensuremath{-0.0624}\,$h$ for own-bit rotation (CI), neighbor-bit rotation (NET) and RST$_{\mathrm{nbr}}$, so that RST$_{\mathrm{nbr}}$ drops from the top of the ideal order (\ensuremath{0.4018}, \ensuremath{0.4192}\ and \ensuremath{0.4386}\,$h$) to the bottom.

The coherent--dissipative gap is therefore hard to resolve in these models. Ideally it amounts to \ensuremath{0.00606}\,$h$ at $g_c/2$ and \ensuremath{0.0196}\,$h$ at $g_c$ for two cells. At the Heron-like $p_2=\ensuremath{0.004}$ and a record error of \ensuremath{1.2}\,\%, the conditional reset is never simultaneously positive and above the best rotation (\ensuremath{0/52}\ cases), although it can exceed the rotation where both values of $W$ are negative (Figure~\ref{fig:7}d). The record error must fall below \ensuremath{0.80}--\ensuremath{0.86}\,\% ($g_c/2$) or \ensuremath{0.75}--\ensuremath{0.77}\,\% ($g_c$) if Bob is reset in one mid-circuit window, and below \ensuremath{0.51}--\ensuremath{0.57}\,\% or \ensuremath{0.47}--\ensuremath{0.49}\,\% with a second window (Figure~\ref{fig:7}e). These ranges depend on the compiled angle solution and are indicative. The cross-cell steps of Section~\ref{sec:product} lie further out of reach: their re-optimized gain at $g_c$ (path, $N=4$) requires \ensuremath{8.9\times10^{9}}\ shots per circuit for $5\sigma$ even without noise, or \ensuremath{1.0\times10^{9}}\ for the full relay.

In summary, these simulations indicate that the witness could certify the communication advantage of one cell, under assumptions (i)--(vi) and after readout mitigation. They give no support for certifying the true multi-cell fully charged state at the assumed error rates, and a test on a physical processor remains open.
{}\section{Discussion}\label{sec:discussion}

Within the protocol class studied here, the results give operating rules with definite scope. The window $g\le g_c$ is favored because the fully charged state is unique there: the top gap scales as $N^{-\ensuremath{0.995}}$ at $g_c$ (open path, $N=\ensuremath{40}$--$\ensuremath{320}$), whereas at $2g_c$ the parity doublet closes exponentially with $N$ (Figure~\ref{fig:2}). In this window, own-bit unitaries lose most of the single-cell gain toward $g_c$, whereas RST$_{\mathrm{nbr}}$, the exact optimum given the neighbor bits, retains most of it at all three $(h,k)$ points (Figure~\ref{fig:3}). The contrast does not extend to every dissipative map: RST$_{\mathrm{own}}$ retains \ensuremath{71.56}\,\% at $g_c$ for $h=k=1$, but for $(h,k)=(1,0.5)$ it is worse than no feedback above $g/g_c=\ensuremath{0.573}$. Nor does RST$_{\mathrm{nbr}}$ protect every receiver: at $g=g_c$, the gain of a starB hub falls from \ensuremath{0.611}\,$E_B^{\max}$ for $M=3$ leaves to \ensuremath{4.28\times10^{-4}}\,$E_B^{\max}$ for $M=31$, while a leaf keeps \ensuremath{0.862}--\ensuremath{0.891}\,$E_B^{\max}$ (Figure~\ref{fig:5}). Cells whose Bob qubit has no bond keep more coherent capacity: at $2g_c$ such a path end cell holds \ensuremath{8.54}\ times the bulk $E_H$. A product-state benchmark overestimates NET$_u$ by a factor \ensuremath{1.10}--\ensuremath{2.25}\ for $g\le g_c$ and $N=3$--6 (Figure~\ref{fig:6}), so it is not a safe proxy for the fully charged network.

In the ordered phase, the outcome depends on the state. At $g=2g_c$ ($h=k=1$), $E_H=\ensuremath{1.99}\,\%$ and RST$_{\mathrm{nbr}}=\ensuremath{44.08}\,\%$ in both the cat and the SB state, whereas CI$_{\mathrm{opt}}$ is \ensuremath{1.99}\,\% (cat) and \ensuremath{42.06}\,\% (SB). The fall of $E_H$ above $g_c$ therefore belongs to the antisymmetric Hotta angle rule and to cat states, not to coherent feedback in general. In the SB state, CI$_{\mathrm{opt}}$ recovers most of the dissipative value at $(1,1)$ and $(1,2)$; at $(1,0.5)$ it does not, and coherent feedback needs the neighbor bits (Section~\ref{sec:transition-ordered}).

Measurement-feedback studies of battery capacity include a two-qubit model and a chain network built by entanglement swapping, whose terminal-node capacity decreases with network size \cite{Long2026PLA}. The present setting differs in its Hamiltonian bonds, its initial state (the top eigenstate of the coupled network), its comparison of path, star and ring, and its offset-free figure of merit. Capacity and this gain are different quantities, so no comparison of values or size dependence is made. For LOCC state transformations, tree networks and networks with a cycle differ \cite{SpeeKraft2024}. Path and star are trees and the ring has a cycle, but the RST$_{\mathrm{nbr}}$ gains found here are organized by local environment (Figure~\ref{fig:5}), and no tree-versus-cycle criterion is tested. LOCC charge teleportation has been compared on star and chain Ising models \cite{YonaOz2026}, for charge in ground states rather than energy in coupled fully charged cells. The Ising transition itself is standard, and criticality is known from unitary charging of dimerized chains \cite{Grazi2024PRL,Grazi2025Symmetry} and from QET signals in other models \cite{Ikeda2023AVS,Ikeda2023PRD,Haque2026}; what is added here is the consequence for feedback classes under LOCC. Schedule independence holds because receiver energies are additive in this class, in contrast with interacting subsystems under local unitaries \cite{Castellano2025}. The neighbor-bit optimum is related to daemonic ergotropy \cite{Francica2017}, and the feedback bound of Ref.~\cite{Itoh2026}, which concerns unitary feedback and a fixed local Hamiltonian, lies a factor \ensuremath{2.57}--\ensuremath{5.11}\ above $W_r^*$ ($h=k=1$, $g\in\{g_c/5,g_c/2,g_c\}$, $N\le4$).

These conclusions have clear limits. The protocols are one-way, with projective $X$ measurements and no free evolution. Finite-network results rest on ED with $N\le\ensuremath{8}$ ($N\le\ensuremath{6}$ for the $(h,k)$ scan) and three $(h,k)$ points, and topology rankings are not robust: \ensuremath{437/736}\ differ from those at $(1,1)$, so no general ranking is claimed. Finite-$N$ SB states are not eigenstates (energy deficit up to \ensuremath{0.0094}\,$h$ at $N=6$). All hardware statements are simulations with noise models and fake backends. At $t_{\mathrm{ff}}=1\,\mu$s the raw $W$ is negative in all configurations (\ensuremath{6/6}), so the single-cell certification rests on readout mitigation and on the listed witness assumptions; for the true two-cell top state (five-CX preparation), no positive $W$ occurs at $g\ge\ensuremath{0.4}\,h$ in either noise model.

These limits define the next steps: two-way and multi-round protocols, other measurement axes, feedback with free evolution, and larger networks. Experimentally, a single-cell test with the $\mu$-independent control is the natural starting point. In the two-cell simulations, the reset is positive and above the best rotation only for record errors below \ensuremath{0.75}--\ensuremath{0.77}\,\% at $g_c$ (one mid-circuit window, Heron-like two-qubit error; indicative range); at the Heron-like record error of \ensuremath{1.2}\,\% this condition is never met (\ensuremath{0/52}\ cases).
{}\section{Conclusion}\label{sec:conclusion}

Networks of two-qubit QET cells coupled by Hamiltonian bonds have been analyzed in their fully charged state, the top eigenstate of the coupled Hamiltonian, under one-way LOCC. Path and ring networks map exactly onto a dimerized transverse-field Ising chain with a transition at $g_c=h^2/(2k)$, so that the equal-coupling point $g=h=k$ lies inside the ordered phase. In this protocol class, sequential schedules reduce to information patterns, receiver operations that ignore the outcomes never raise a local energy, and the optimal feedback given the neighboring outcomes is a closed-form measure-and-prepare map.

For $0\le g\le g_c$, where the fully charged state is unique, coherent own-bit feedback falls to \ensuremath{29.95}\,\% of the single-cell optimum at $g_c$ ($h=k=1$), whereas dissipative feedback on the neighboring outcomes retains \ensuremath{77.75}\,\%; dissipative neighbor-bit feedback exceeds coherent own-bit feedback at $g_c$ for all three $(h,k)$ points examined. An exact identity assigns the difference between coherent and dissipative feedback on the same bits to conditional-state impurity, which at $g_c$ arises mainly from correlations with unobserved cells. In the ordered phase, the optimal coherent gains depend on whether the state is the cat eigenstate or a symmetry-broken state. In finite networks up to $N=\ensuremath{8}$, dissipative neighbor-bit gains are organized by the local environment of each receiver, and the product-state model misjudges magnitudes and order.

Simulations with noise models and fake backends indicate that a preparation-independent witness could certify the communication advantage of a single cell, under explicit assumptions and after readout mitigation, whereas the true top state of a network near the critical coupling remains out of reach at the error rates considered. These exact benchmarks and error thresholds provide reference points for future dynamic-circuit tests of feedback in coupled quantum batteries.
{}\section*{Experimental Section}

Energies are in units of $h$. Unless stated otherwise $h=k=1$, with $(h,k)=(1,0.5)$ and $(1,2)$ as checks, and $g_c=h^2/(2k)$.

\subsection*{Exact Diagonalization}

Exact diagonalization treats networks of $N=\ensuremath{3}$--\ensuremath{8}\ cells ($2N$ qubits). $H$ conserves the global parity $\prod_iZ_{A_i}Z_{B_i}$, so each parity sector is diagonalized separately: densely up to sector dimension 1024 and with sparse Lanczos iterations above it. An exact parity eigenstate keeps parity-odd expectation values well defined when the top doublet is quasi-degenerate in the ordered phase. The fully charged state $T$ is the top eigenstate of $H$; above $g_c$ this exact parity eigenstate is the cat state. The protocol engine computes exact outcome averages by enumerating all measurement records. Selective records enter only as distributions, and angles are re-optimized within the Hotta family or SU(2).

\subsection*{Free Fermions and Bulk Quadrature}

After a Jordan--Wigner transformation on the line \cite{LSM1961,Pfeuty1970,Perk1975}, the top state of open paths and rings is a Gaussian state obtained from the Majorana matrix, with rings resolved by parity sector. Correlators follow from Wick's theorem as Pfaffians \cite{Wimmer2012}. Bulk correlators follow from the polar factor of the Bloch matrix $M(q)$ of Section~\ref{sec:model} by midpoint quadrature in $q$. The grid is even and symmetric ($n_q=\ensuremath{40000}$ points), so it excludes $q=0$, where $\sigma_{\min}[M(0)]=0$ at $g=g_c$ makes the polar factor arbitrary. Convergence is checked with $n_q=\ensuremath{160000}$; the bulk $\lambda_{\max}$ per cell changes by at most \ensuremath{1.2\times10^{-10}}\,$h$. The starB networks with up to $M=31$ leaves use the exact leaf-symmetric subspace, which contains the top state ($M=63$: gap only), checked against full ED for $M=3$ and 7.

\subsection*{Symmetry-Broken States}

Above $g_c$ every state in the top doublet is fully charged in the limit of vanishing splitting, so parity-odd-sensitive quantities are reported for the cat state and for an SB state \cite{Syljuasen2003}. At finite $N$ the SB state is the equal-weight superposition of the top states of the two parity sectors, with the relative sign that makes the staggered order positive. It is not an eigenstate. Its energy deficit $\lambda_{\max}-\langle H\rangle$ equals half the splitting and reaches, over topologies and $g$, \ensuremath{0.078}\,$h$ at $N=3$, \ensuremath{0.038}\,$h$ at $N=4$ and \ensuremath{0.0094}\,$h$ at $N=6$. It also has a small no-communication gain, up to \ensuremath{2.6\times10^{-5}}\,$h$. Finite-$N$ SB values are therefore quoted from $N\ge6$ or with this caveat, because the extremes of several SB ranges sit at $N=3$.

Bulk SB values use cluster decomposition, $\langle O\rangle_{\mathrm{SB}}=\langle O\,X_{\mathrm{far}}\rangle/m$, with the far Alice sites $D$ cells away. The default $D=24$ has an error of \ensuremath{0.0011}, \ensuremath{5.2\times10^{-5}}\ and \ensuremath{5.3\times10^{-7}}\,$h$ at $g/g_c=1.05$, 1.1 and 1.2; the adaptive rule $D=\max(24,\lceil 6/\ln(g/g_c)\rceil)$ keeps it at or below \ensuremath{1.1\times10^{-8}}\,$h$. An independent boundary-pinned construction agrees to \ensuremath{2.7\times10^{-11}}\,$h$ at $g/g_c=1.5$, 2 and 3. At $2g_c$, ring ED SB states approach the bulk SB values, with largest deviations of \ensuremath{0.0091}\ at $N=4$, \ensuremath{1.4\times10^{-4}}\ at $N=6$ and \ensuremath{3.5\times10^{-6}}\ at $N=10$.

\subsection*{Semidefinite Programs}

The optimum over all completely positive trace-preserving maps on one receiver, for one pattern of its bits, is the semidefinite program $\max\mathrm{Tr}[J\mathcal{M}]$ over Choi matrices $J\ge0$ with $\mathrm{Tr}_{\mathrm{out}}J=\mathbb{I}$, where $\mathcal{M}$ collects the conditional correlators of the receiver with its local energy terms. Any $\boldsymbol{y}$ gives a rigorous upper bound through the dual, $2\lambda_{\max}(\mathcal{M}-\boldsymbol{y}\cdot\boldsymbol{\sigma}\otimes\mathbb{I})$, which is minimized numerically. Explicit four-Kraus channels, seeded with the identity, the best SU(2) unitary and the measure-and-prepare map and improved by L-BFGS-B, give rigorous lower bounds. Results are reported as [primal, dual] brackets, of width at most \ensuremath{8.5\times10^{-8}}\,$h$. For $\mu$-independent maps on $T$ the dual bound is \ensuremath{0}\ in \ensuremath{64}\ cases.

\subsection*{Noise Models and Circuits}

All noisy results are simulations. Circuits prepare the state, apply a Hadamard gate and a mid-circuit $Z$ measurement to every Alice, idle, apply the feedback and read out the $Z$ or $X$ setting; a reference circuit reads the prepared state. Variants are the dynamic circuit (LOCC), a control with the same timing in which Bob ignores $\mu$, and a deferred-measurement emulation, which is not LOCC. The exact density-matrix model applies depolarizing errors after one-qubit gates ($p_1$) and CX gates ($p_2$), flips the record with probabilities $m_0$ and $m_1$, applies thermal relaxation ($T_1$, $T_2$) while Bobs idle for $t_{\mathrm{meas}}+t_{\mathrm{ff}}$ and Alices for $t_{\mathrm{ff}}$, and applies final assignment errors $e_0$ and $e_1$. The conditional reset is modeled as a measure-and-prepare map in the Alice window or in a second window. The assumed parameters, which are not device calibrations, are as follows: Eagle-like, $p_1=3\times10^{-4}$, $p_2=0.010$, $e_0=0.010$, $e_1=0.020$, $m_0=m_1=0.015$, $T_1=220\,\mu$s, $T_2=150\,\mu$s, $t_{\mathrm{meas}}=1.3\,\mu$s; Heron-like, $p_1=3\times10^{-4}$, $p_2=0.004$, $e_0=0.008$, $e_1=0.015$, $m_0=m_1=0.012$, $T_1=200\,\mu$s, $T_2=150\,\mu$s, $t_{\mathrm{meas}}=1.56\,\mu$s. The default latency is $t_{\mathrm{ff}}=1\,\mu$s.

Aer simulations use Qiskit \cite{Qiskit2024} with the noise models of the fake backends FakeTorino, FakeBrisbane and FakeSherbrooke, which do not access any device. Best and median qubit pairs, and the best four-qubit line, are ranked by two-qubit and readout error only; the best pairs are \ifmmode\mbox{(92,99)}\else (92,99)\fi, \ifmmode\mbox{(112,126)}\else (112,126)\fi\ and \ifmmode\mbox{(104,103)}\else (104,103)\fi. Every circuit runs as its own job, because qiskit-aer 0.17.2 corrupts static circuits that follow a dynamic circuit in one batch (Figure~\ref{fig:S13}), and each circuit is compared with a noiseless run through its total-variation distance. Multi-qubit preparations are compiled by multi-start optimization of CX ans\"atze; the $N=4$ fidelities are unconverged and are printed as lower bounds.

\subsection*{Statistical Analysis}

ED, free-fermion and exact-noise values carry no shot noise. Aer runs use \ensuremath{2\times10^{5}}\ shots per circuit for one cell and \ensuremath{5\times10^{5}}\ for two cells, with fixed seeds. The standard error of $W$ combines the shot variances $\sigma_\alpha^2$ of the independent $Z$, $X$ and reference settings in quadrature. Readout mitigation is a per-qubit affine inversion \cite{Cai2023} of the final readout, calibrated with all-zero and all-one circuits; the calibration uncertainty is not propagated, and the mid-circuit record error is a physical feedback error that is not mitigated. Shot counts for $5\sigma$ are $(5/W)^2\sum_\alpha\sigma_\alpha^2$ per circuit. Because some Aer values lie within a few standard errors of zero, these counts are quoted as orders of magnitude only. Best-pair Aer values agree with the exact model on the same calibration data for FakeTorino and FakeSherbrooke and differ beyond statistical error for FakeBrisbane, so they are indicative.

The logarithmic coefficient of $\mathrm{d}E_H/\mathrm{d}g$ is an analytic directional derivative evaluated by a central difference, with a Richardson pair as error estimate (\ensuremath{3\times10^{-11}}). Round-off agreements are printed as ``machine precision'' only below $10^{-13}$, and results are called zero when $|x|\le10^{-12}$. Ties in rankings use a tolerance of $10^{-9}$. Ranges over compiled angle solutions are stated as indicative.

Analytic identities were checked across the data: order independence (\ifmmode\mbox{machine precision (\ensuremath{<10^{-13}})}\else machine precision (\ensuremath{<10^{-13}})\fi, \ensuremath{24}\ cases) and receiver additivity (\ifmmode\mbox{machine precision (\ensuremath{<10^{-13}})}\else machine precision (\ensuremath{<10^{-13}})\fi, \ensuremath{24}\ cases), the zero no-communication baseline from $T$ (\ensuremath{0}\ in \ensuremath{660}\ cases), optimality of the Hotta family within SU(2) (\ifmmode\mbox{machine precision (\ensuremath{<10^{-13}})}\else machine precision (\ensuremath{<10^{-13}})\fi, \ensuremath{660}\ cases), the conditional-purity identity (\ifmmode\mbox{machine precision (\ensuremath{<10^{-13}})}\else machine precision (\ensuremath{<10^{-13}})\fi, \ensuremath{648}\ ED and \ensuremath{296}\ bulk cases) and the ledger (\ifmmode\mbox{machine precision (\ensuremath{<10^{-13}})}\else machine precision (\ensuremath{<10^{-13}})\fi, \ensuremath{56}\ rows). The key results were also recomputed by separate re-implementations that do not import the main package, with their own ED, free-fermion, SB and protocol routines as needed; discrepancies found in this way were resolved before the numbers entered this article. Every printed result number is read from the data files, and each file records the script hash, parameters, seeds, runtime and software versions. The software comprises Python 3.14, NumPy 2.5, SciPy 1.17, Qiskit 2.4.2, qiskit-aer 0.17.2 and qiskit-ibm-runtime 0.47.

\section*{Acknowledgements}
This work was motivated by an undergraduate capstone project at North South University. FakeTorino, FakeBrisbane and FakeSherbrooke are simulated backends of the qiskit-ibm-runtime software; no IBM quantum device was used in this work. IBM is a trademark of International Business Machines Corp.

\section*{Data Availability}
The code and data that support the findings of this study are available from the corresponding author upon reasonable request.

\section*{Use of Generative AI}
Generative AI assistance (Claude, Anthropic) was used in developing the simulation code, in numerical cross-checks, in literature verification and in drafting the text. The authors reviewed the results and take full responsibility for the content of this article.

\clearpage
\setcounter{section}{0}\setcounter{figure}{0}\setcounter{table}{0}\setcounter{equation}{0}
\renewcommand{\thesection}{S\arabic{section}}\renewcommand{\theHsection}{S\arabic{section}}
\renewcommand{\thefigure}{S\arabic{figure}}\renewcommand{\theHfigure}{S\arabic{figure}}
\renewcommand{\thetable}{S\arabic{table}}\renewcommand{\theHtable}{S\arabic{table}}
\renewcommand{\theequation}{S\arabic{equation}}\renewcommand{\theHequation}{S\arabic{equation}}
\begin{center}{\LARGE\bfseries Supporting Information\par}\end{center}
\vspace{0.6em}

\noindent Throughout, $T$ denotes the fully charged state (top eigenstate of the full coupled Hamiltonian), $P$ the product of cell top states, SB the symmetry-broken state of the ordered phase, ED exact diagonalization, and LOCC local operations and classical communication. Energies are in units of $h$ unless stated otherwise. Every averaged quantity is the exact outcome average of the selective protocol. All noisy circuit results are simulations.

{}\section{Single-cell closed forms and the mirror of Hotta--Ikeda}
\label{sec:S1}

This section collects the analytic results for one isolated cell ($g=0$), which set the energy unit
$E_B^{\max}$ of the main text. The cell is the battery of Hotta and Ikeda \cite{HottaIkeda2025}, itself the exact
negative of the minimal model of quantum energy teleportation (QET) \cite{Hotta2009JPSJ,Hotta2011review}.

\subsection{Spectrum, top state and frustration}

The cell Hamiltonian is
\begin{equation}
H_{\rm cell}=-h(Z_A+Z_B)-2kX_AX_B-2\xi ,\qquad h,k>0 ,
\label{eq:si-cell}
\end{equation}
with the shorthands
\begin{equation}
\xi=\sqrt{h^2+k^2},\qquad w=\sqrt{h^2+4k^2},\qquad \kappa=\frac{h^2+2k^2}{\xi},\qquad \xi'=2\kappa .
\label{eq:si-shorthands}
\end{equation}
With $a=\sqrt{(1-h/\xi)/2}$ and $b=\sqrt{(1+h/\xi)/2}$ (so that $a^2+b^2=1$ and $ab=k/2\xi$), the eigenpairs are those
of Table~\ref{tab:S1}. The ordering of the eigenvalues follows from $\xi-k=h^2/(\xi+k)>0$, so that the state $\ket{T}$ is the
nondegenerate top eigenvector, i.e., the cell is fully charged in $\ket{T}$. The global ergotropy is $4\xi$.

\begin{table}[h]
\centering
\caption{Eigenvectors and eigenvalues of the cell Hamiltonian, Equation~\eqref{eq:si-cell}.}
\label{tab:S1}
\begin{tabular}{ll}
\toprule
Eigenvector & Eigenvalue\\
\midrule
$\ket{T}=a\ket{00}-b\ket{11}$ & $0$\\
$\ket{\psi^-}=(\ket{01}-\ket{10})/\sqrt2$ & $-2\xi+2k$\\
$\ket{\psi^+}=(\ket{01}+\ket{10})/\sqrt2$ & $-2\xi-2k$\\
$\ket{G}=b\ket{00}+a\ket{11}$ & $-4\xi$\\
\bottomrule
\end{tabular}
\end{table}

In $\ket{T}$ one has $\braket{Z_A}=\braket{Z_B}=-h/\xi$, $\braket{X_AX_B}=-k/\xi$ and $\braket{X_A}=\braket{X_B}=0$, and
the concurrence equals $k/\xi$. The receiver's canonical energy operator (all terms that act on $B$, at full
weight; Section~\ref{sec:S2}) is $H_B^{\rm can}=-hZ_B-2kX_AX_B$, with
\begin{equation}
\braket{H_B^{\rm can}}_T=\kappa,\qquad
\operatorname{spec}H_B^{\rm can}=\{\pm w\}\ \text{(each doubly degenerate)} .
\label{eq:si-cell-spec}
\end{equation}
The top state of $H_{\rm cell}$ therefore does not maximize $H_B^{\rm can}$, because
\begin{equation}
\xi^2w^2-(h^2+2k^2)^2=h^2k^2>0 ,
\label{eq:si-frustration}
\end{equation}
and this frustration is what the protocol exploits. Since $[X_A,H_B^{\rm can}]=0$, the receiver's operator is block diagonal in the
sender's $X$ basis,
\begin{equation}
H_B^{\rm can}=\sum_{s=\pm1}\Pi_s\otimes h_s,\qquad \Pi_s=\tfrac12(1+sX_A),\qquad
h_s=-w\,\hat{\mathbf n}_s\cdot\boldsymbol\sigma,\qquad \hat{\mathbf n}_s=\frac{(2ks,0,h)}{w} .
\label{eq:si-cell-block}
\end{equation}

\subsection{The measurement step}

Alice measures $X_A$ with projectors $P_\mu=\tfrac12(1+s_\mu X_A)$, $s_\mu=(-1)^\mu$. Then
\begin{equation}
P_\mu\ket{T}=\frac{1}{\sqrt2}\ket{s_\mu}_A\otimes\big(a\ket0-s_\mu b\ket1\big)_B,\qquad p_\mu=\tfrac12 .
\label{eq:si-cell-branch}
\end{equation}
Each branch is a pure product state, and the receiver's conditional Bloch vector is the unit vector
$\mathbf r_s=(-sk/\xi,0,-h/\xi)$. Only $-hZ_A$ fails to commute with $X_A$, so the outcome-averaged state has
\begin{equation}
\Delta\braket{H_{\rm cell}}=-\frac{h^2}{\xi},\qquad \Delta\braket{H_B^{\rm can}}=0 :
\label{eq:si-cell-meter}
\end{equation}
Alice's measurement discharges $h^2/\xi$ into the meter. In the ground-state QET of Ref.~\cite{Hotta2011review} the same step
injects this amount. The conditional energy of the receiver is unchanged in each branch,
$\braket{h_s}_{\mathbf r_s}=w\cos\theta_0=\kappa$, with $\theta_0$ the angle between $\mathbf r_s$ and $-\hat{\mathbf n}_s$,
\begin{equation}
\cos\theta_0=\frac{\kappa}{w},\qquad \sin\theta_0=\frac{hk}{\xi w} .
\label{eq:si-theta0}
\end{equation}

\subsection{The conditional rotation and the optimum}

The feedback $U_\mu=e^{-is_\mu\varphi Y_B}$ gives
\begin{equation}
\Delta E_B(\varphi)=\frac1\xi\Big[hk\sin2\varphi-(h^2+2k^2)(1-\cos2\varphi)\Big]
=w\cos(2\varphi-2\varphi_\uparrow)-\kappa ,
\label{eq:si-DeltaEB}
\end{equation}
maximal at the angle
\begin{equation}
\tan2\varphi_\uparrow=\frac{hk}{h^2+2k^2},\qquad \cos2\varphi_\uparrow=\frac{h^2+2k^2}{\xi w},\qquad
\sin2\varphi_\uparrow=\frac{hk}{\xi w},
\label{eq:si-phiup}
\end{equation}
where $(h^2+2k^2)^2+h^2k^2=\xi^2w^2$ makes the $\arctan$ and $\arcsin$ forms of the angle consistent. The optimal value is
\begin{equation}
E_B^{\max}=\max_\varphi\Delta E_B=w-\kappa=\lambda_{\max}\big(H_B^{\rm can}\big)-\braket{H_B^{\rm can}}_T ,
\label{eq:si-EBmax}
\end{equation}
which equals \ensuremath{0.114748}\,$h$ at $h=k=1$, \ensuremath{0.0725728}\,$h$ at $(h,k)=(1,0.5)$ and \ensuremath{0.0981833}\,$h$ at $(1,2)$.
The lowering optimum is $\varphi_\downarrow=\varphi_\uparrow-\pi/2$, with
$\min_\varphi\Delta E_B=-w-\kappa$.

\textit{Why one round is optimal.} In branch $s$ the receiver's energy is $\braket{h_s}$, Equation~\eqref{eq:si-cell-block}. The Bloch
vector $\mathbf r_s$ and the top-eigenvector direction $-\hat{\mathbf n}_s$ of $h_s$ lie in the $xz$ plane at the angle
$\theta_0$. The rotation $e^{-is\varphi Y_B}$ turns the Bloch vector by $2s\varphi$ about $y$, and the mirror $x\to-x$ maps
branch $+$ onto branch $-$, so the sign $s$ makes the rotation approach $-\hat{\mathbf n}_s$ in both branches. Hence
$\braket{h_s}=w\cos(\theta_0-2\varphi)$, which is Equation~\eqref{eq:si-DeltaEB} with $2\varphi_\uparrow=\theta_0$. At
$2\varphi=\theta_0$ both branch states coincide with the top eigenvector of $h_s$. Because
$\braket{H_B^{\rm can}}\le w$ in every state, one round of feedback is optimal among all operations of the receiver, for any measurement
of the sender and any number of rounds. This is the single-cell case of Proposition~3 and Lemma~4
(Section~\ref{sec:S2}): the conditional states are pure, so rotation and reset coincide.

\textit{Where the gain is stored.} At $\varphi_\uparrow$ the field term falls and the coupling term rises:
$\Delta\braket{-hZ_B}=h^2/w-h^2/\xi<0$ and $\Delta\braket{-2kX_AX_B}=4k^2/w-2k^2/\xi>0$. The total energy after the
protocol is $\braket{H_{\rm cell}}=w-2\xi<0$, since $4\xi^2-w^2=3h^2$: the rise of the receiver's local energy is local, and it is
paid for by the meter step.

\subsection{Bounds and the optimal coupling}

For all $h,k>0$ the gain obeys $E_B^{\max}\le hk/\xi$, because
$(h^2+2k^2+hk)^2-\xi^2w^2=2hk(h^2+2k^2)>0$. With $u=(k/h)^2$,
\begin{equation}
\frac{E_B^{\max}}{|\Delta E_A|}=\sqrt{(1+u)(1+4u)}-(1+2u)<\frac14 ,
\label{eq:si-ratio}
\end{equation}
since $(2u+\tfrac54)^2-(1+u)(1+4u)=\tfrac9{16}$. The ratio rises monotonically in $k/h$ and tends to $\tfrac14$ for $k/h\to\infty$; it equals
$\sqrt{10}-3$ at $k=h$. For small $k/h$, $E_B^{\max}\simeq k^2/(2h)$.

At fixed $h$ the gain is maximal at an analytic coupling. Setting $\partial_u[\sqrt{1+4u}-(1+2u)/\sqrt{1+u}]=0$ gives
$4(1+u)^{3/2}=(3+2u)\sqrt{1+4u}$, which reduces to $4u^2=7$. Therefore
\begin{equation}
k_{\rm opt}=\ensuremath{(7/4)^{1/4}}\,h=\ensuremath{1.1501633}\,h,\qquad E_B^{\max}(k_{\rm opt})=\ensuremath{0.1162158}\,h ,
\label{eq:si-kopt}
\end{equation}
and at the point $g=k=k_{\rm opt}$ the coupling ratio is exactly $g/g_c=2k^2/h^2=\ensuremath{\sqrt{7}}$.

\subsection{Capacities with and without the classical record}

Table~\ref{tab:S2} compares the windows reachable by the receiver for $\braket{H_B^{\rm can}}$ measured from its fully charged value, once
Alice has measured. Without the record every channel output has $\operatorname{Tr}_B\sigma=\rho_A$ (Theorem~1, Section~\ref{sec:S2}). The lower
limit is certified by the SDP dual variable $Y_A=-(2\xi+\kappa)\mathbb{I}-hZ_A$: the operator
$H_B^{\rm can}-\kappa-Y_A\otimes\mathbb{I}=hZ_A-hZ_B-2kX_AX_B+2\xi$ is positive semidefinite, with spectrum $\{0,4\xi,2\xi\pm2k\}$, and
$\operatorname{Tr}[Y_A\rho_A]=-2\kappa$. The bound is attained at $\varphi=\pi/2$. With the record the window is the full spectral range.
The raising and lowering communication advantages are equal, $(w+\kappa)-2\kappa=(w-\kappa)-0=E_B^{\max}$.

\begin{table}[h]
\centering
\caption{Reachable change of $\braket{H_B^{\rm can}}$ after Alice's measurement of a fully charged cell.}
\label{tab:S2}
\begin{tabular}{lll}
\toprule
Receiver's resources & Window of $\Delta\braket{H_B^{\rm can}}$ & Largest drop\\
\midrule
No record (any CPTP map on $B$) & $[-2\kappa,\ 0]$ & $2\kappa$\\
With record (one-way LOCC) & $[-w-\kappa,\ w-\kappa]$ & $w+\kappa$\\
Difference (communication advantage) & & $w-\kappa=E_B^{\max}$\\
\bottomrule
\end{tabular}
\end{table}

\textit{Caveat on discharge.} This advantage exists only within the scenario ``the receiver acts alone after Alice's $X$
measurement''. For a fully charged cell every nontrivial operation lowers $\braket{H}$, and neither communication nor measurement is needed
for that: the local unitaries $(iY_A)\otimes X_B$ map $\ket{T}$ to $-\ket{G}$ and discharge the whole ergotropy $4\xi$. The
complete measure-and-feedback protocol removes at most $h^2/\xi+w+\kappa=w+2\xi<4\xi$. There is therefore no discharge advantage of this
one-way LOCC protocol at the level of the cell, and we never use the protocol as a discharge method.

\subsection{General formula and the mirror $H\to-H$}
\label{sec:S1-mirror}

Lemma~2 (Section~\ref{sec:S2}) gives, for any $H$, any state $\rho$, any measured observable $X_A$ and any involution $G$ on the receiver,
\begin{equation}
\Delta E_B(\varphi)=\frac\eta2\sin2\varphi-\xi'\sin^2\varphi,\qquad
E_B^{\rm opt}=\frac12\Big[\sqrt{\xi'^2+\eta^2}-\xi'\Big],
\label{eq:si-general-short}
\end{equation}
with $\eta=\tfrac12\braket{\{X_A,i[G,H]\}}_\rho$ and $\xi'=\braket{H-GHG}_{\rho'}$. For the single cell ($G=Y_B$), $\eta=2hk/\xi$ and
$\xi'=2\kappa$, so that $\xi'^2+\eta^2=4w^2$ and $E_B^{\rm opt}=w-\kappa$. The bond part and the correlation part of $\eta$ have opposite signs
here: $\eta=2h\braket{X_AX_B}-4k\braket{Z_B}=-2hk/\xi+4hk/\xi$. Thus the cell is not a pure-correlation example of QET.

\textit{Hypothesis.} The forms based on $\rho$ rather than $\rho'$ (no symmetrization of $\eta$, $\xi'=\braket{H-GHG}_\rho$) require the QET
condition for $B=\operatorname{supp}G$: every term of $H$ that acts on any qubit touched by $G$ commutes with $X_A$. For a multi-qubit $G$
this is stronger than the condition for one receiver qubit. Without it Equation~\eqref{eq:si-general-short} remains exact with $\rho'$ and the
symmetrized $\eta$, whereas the $\rho$-based forms miss the optimum by a finite amount on random three-qubit examples with a two-qubit $G$.
All network protocols of this work use a single-qubit $G$ and satisfy the condition.

\textit{Mirror.} In the ground-state formulas of Hotta \cite{Hotta2011review},
$E_B=\tfrac12[\sqrt{\xi_{\rm H}^2+\eta_{\rm H}^2}-\xi_{\rm H}]$ with $\xi_{\rm H}=\braket{GHG}-E_0\ge0$ and
$\eta_{\rm H}=\braket{X_A\,i[H,G]}$. Under the above condition and for the same $(X_A,G)$,
\begin{equation}
\xi_{\rm H}[-H]=\xi'[H],\qquad \eta_{\rm H}[-H]=\eta[H],\qquad\text{hence}\qquad
E_B^{\rm opt}[H,\text{top state}]=E_B^{\rm H}[-H,\text{ground state}] .
\label{eq:si-mirror}
\end{equation}
The optimum of the battery is thus the ground-state QET formula of the mirrored Hamiltonian, with all signs fixed. Theorem~1 is likewise the mirror of strong local passivity
\cite{FreyFunoHotta2014,Alhambra2019}. For a top eigenstate it is elementary; the nontrivial statement is that one-way LOCC breaks it.

\textit{Corrected general formula in the symbols of Ref.~\cite{HottaIkeda2025}.} With their definitions $\xi_{\rm HI}=\braket{GHG}$ (for the
normalization $\lambda_{\max}=0$) and $\eta_{\rm HI}=\braket{X_A\,i[H,G]}$, one has $\xi_{\rm HI}=-\xi'$ and $\eta_{\rm HI}=-\eta$, and therefore
\begin{equation}
E_B^{\max}=\frac12\Big[\sqrt{\xi_{\rm HI}^2+\eta_{\rm HI}^2}+\xi_{\rm HI}\Big],\qquad
\cos2\varphi_\uparrow=-\frac{\xi_{\rm HI}}{\sqrt{\xi_{\rm HI}^2+\eta_{\rm HI}^2}},\qquad
\sin2\varphi_\uparrow=-\frac{\eta_{\rm HI}}{\sqrt{\xi_{\rm HI}^2+\eta_{\rm HI}^2}} .
\label{eq:si-HI-corrected}
\end{equation}
This differs by the sign of $\xi_{\rm HI}$ from the general expression printed in Ref.~\cite{HottaIkeda2025} (Equation~(7) of its arXiv version, the ground-state form);
inserted literally with the battery Hamiltonian, that expression gives $w+\kappa=-\lambda_{\min}(H_B^{\rm can}-\kappa)$ instead of a gain. The closed
forms given there for the minimal model (Equations~(12)--(13) there) agree with Equation~\eqref{eq:si-EBmax}, so that the results of Ref.~\cite{HottaIkeda2025} for
the cell are unaffected.

\textit{Normalization.} ``Exceeding the fully charged local energy'' must not be read off a term split with constants: moving a constant between
the terms of a cell shifts $\braket{H_B}$ without changing $\Delta\braket{H_B^{\rm can}}$, as Section~\ref{sec:S9-partition} shows with numbers. We therefore define
supercharging by the offset-free $\Delta_B=\Delta\braket{H_B^{\rm can}}>0$ relative to the fully charged state.
{}\section{Proofs of the structural results}
\label{sec:S2}

The results below are elementary (they use only disjoint supports, trace preservation and operator inequalities); their use lies in what they
rule out. All of them were also checked numerically; the checks are quoted at the end of each proof.

\subsection{Setting}

The network Hamiltonian is $H=\sum_iH_i-g\sum_{(B_i,A_j)\in E}X_{B_i}X_{A_j}$, with $H_i$ of the form of Equation~\eqref{eq:si-cell}. Every term contains at most one
$B$ qubit, and every term that contains an $A$ qubit, other than $-hZ_A$, contains that qubit only through $X_A$. For the receiver $B_r$ we write
$\mathcal N(r)$ for its $A$ neighbors (its own $A_r$ with coupling $J_{A_r}=2k$, and $A_j$ with coupling $J_{A_j}=g$ for every bond, couplings of parallel bonds being added)
and define the canonical local energy
\begin{equation}
H_r^{\rm can}=H-\tfrac12\operatorname{Tr}_{B_r}(H)\otimes\mathbb{I}_{B_r}
=-hZ_{B_r}-\sum_{a\in\mathcal N(r)}J_aX_aX_{B_r} .
\label{eq:si-Hcan}
\end{equation}
In the class $\mathcal C$, a set $S$ of $A$ qubits is measured in $X$, with $P_{\mathbf s}=\prod_{a\in S}\tfrac12(1+s_aX_a)$, and each receiver applies a completely
positive trace-preserving (CPTP) map $\Lambda_r^{\mathbf s|_{K_r}}$ conditioned on the bits $K_r\subseteq S$. We write
$\mathcal D_S(\rho)=\sum_{\mathbf s}P_{\mathbf s}\rho P_{\mathbf s}$ for the non-selective measurement and $\rho'=\mathcal D_S(\rho)$. Two facts are used throughout:
\begin{itemize}
\item[(F1)] Every term of $H_r^{\rm can}$ commutes with $X_a$ for all $a$, so $\mathcal D_S(H_r^{\rm can})=H_r^{\rm can}$; and $\mathcal D_S$ is self-dual.
\item[(F2)] A CPTP map on $B_r$ leaves the reduced state of the complement unchanged, and $\mathcal D_a(Z_a)=0$.
\end{itemize}

\subsection{Lemma 1 (pattern reduction)}

\textbf{Statement.} For any state $\rho$, the outcome-averaged final state, every term energy, the meter energy and the receiver gains of a protocol in $\mathcal C$ depend
only on the pattern $(S,\{K_r\})$ and the maps, not on the time order. The feedback work is additive,
$W=\sum_rG_r(K_r)$, where the gain of receiver $r$ depends on $(K_r,\Lambda_r)$ only. The optimal gain is monotone in $K_r$.

\textit{Proof.} Operations on different qubits commute, and every operation on $B_r$ is conditioned on bits already measured, so all time orders that
respect causality yield
\begin{equation}
\rho_f=\sum_{\mathbf s}\Big[\bigotimes_r\Lambda_r^{\mathbf s|_{K_r}}\Big]\big(P_{\mathbf s}\rho P_{\mathbf s}\big) .
\label{eq:si-rhof}
\end{equation}
Several operations on one receiver, conditioned on growing sets of bits, compose into one conditional CPTP map on the union of those bits. The terms of $H$ without any $B$ qubit keep their value
under the receiver channels, by (F2). A term acting on $B_r$ acts on no other receiver, so it sees only $\Lambda_r$. With $W=\operatorname{Tr}[H\rho_f]-\operatorname{Tr}[H\rho']$ this gives
\begin{equation}
W=\sum_rG_r(K_r),\qquad
G_r(K_r)=\sum_{\boldsymbol\kappa}\operatorname{Tr}\Big[H_r^{\rm can}\Lambda_r^{\boldsymbol\kappa}\big(P_{\boldsymbol\kappa}\rho P_{\boldsymbol\kappa}\big)\Big]
-\operatorname{Tr}\big[H_r^{\rm can}\rho\big],
\label{eq:si-additive}
\end{equation}
where $\boldsymbol\kappa$ runs over the outcomes of $K_r$. The bits in $S\setminus K_r$ drop out because the Heisenberg-picture operator $\Lambda_r^{\boldsymbol\kappa,\dagger}(H_r^{\rm can})$ is block diagonal in the
$X$ bases of $A$ qubits, by (F1). Monotonicity holds because a plan with bits $K_r'\supseteq K_r$ can ignore the extra bits. \hfill$\square$

\textbf{Corollaries.} (i) Sequential schedules, hub revisits and relays are equivalent to one feed-forward layer. (ii) Revisits never beat one shot with the same bits
(Section~\ref{sec:S7}). (iii) \textit{First-law ledger.} By (F1) and (F2) the non-selective measurement changes only the terms $-hZ_a$, so
\begin{equation}
Q=\operatorname{Tr}[H\rho']-\operatorname{Tr}[H\rho]=\sum_{a\in S}h\braket{Z_a}_\rho,\qquad
\Delta E=\operatorname{Tr}[H\rho_f]-\operatorname{Tr}[H\rho]=Q+W ,
\label{eq:si-ledger}
\end{equation}
with $Q$ the meter energy. This is a bookkeeping identity; it closes to \ifmmode\mbox{machine precision (\ensuremath{<10^{-13}})}\else machine precision (\ensuremath{<10^{-13}})\fi\ in \ensuremath{56}\ cases, and branch propagation agrees with the pattern engine to \ifmmode\mbox{machine precision (\ensuremath{<10^{-13}})}\else machine precision (\ensuremath{<10^{-13}})\fi.

\textit{Numerical checks.} Two time orders of the same pattern agree to \ifmmode\mbox{machine precision (\ensuremath{<10^{-13}})}\else machine precision (\ensuremath{<10^{-13}})\fi\ over \ensuremath{24}\ cases, and joint and receiver-by-receiver optimization agree to \ifmmode\mbox{machine precision (\ensuremath{<10^{-13}})}\else machine precision (\ensuremath{<10^{-13}})\fi\ over \ensuremath{24}\ cases
(ED, $h=k=1$, four topologies).

\subsection{Theorem 1 (no supercharging without the record)}

\textbf{Statement.} Let $\rho$ be supported in the top eigenspace of $H$, let $S$ be any set of $A$ qubits and $\Lambda_R$ any CPTP map on the whole receiver register $R$ (ancillas allowed) that does not depend on $\mathbf s$. Then
\begin{equation}
\operatorname{Tr}[H\Lambda_R(\rho')]-\operatorname{Tr}[H\rho']
=\operatorname{Tr}[H_R^{\rm can}\Lambda_R(\rho)]-\operatorname{Tr}[H_R^{\rm can}\rho]
=\operatorname{Tr}[H\Lambda_R(\rho)]-\lambda_{\max}\le0 ,
\label{eq:si-theorem1}
\end{equation}
where $H_R^{\rm can}=H-d_R^{-1}\operatorname{Tr}_R(H)\otimes\mathbb{I}_R=\sum_rH_r^{\rm can}$, since no term of $H$ contains two receivers.

\textit{Proof.} (i) $\Lambda_R$ is trace preserving on $R$, so $\operatorname{Tr}[H(\Lambda_R(\sigma)-\sigma)]=\operatorname{Tr}[H_R^{\rm can}(\Lambda_R(\sigma)-\sigma)]$ for every $\sigma$. (ii) $\mathcal D_S$ commutes with
$\Lambda_R$ (different tensor factors), it is self-dual, and $\mathcal D_S(H_R^{\rm can})=H_R^{\rm can}$ by (F1). Hence $\rho'$ can be replaced by $\rho$ in the $H_R^{\rm can}$ traces. (iii) Apply (i) with $\sigma=\rho$ and use
$\operatorname{Tr}[H\Lambda_R(\rho)]\le\lambda_{\max}=\operatorname{Tr}[H\rho]$. \hfill$\square$

Nondegeneracy is not used, so the theorem covers every state in the top eigenspace. Consequently any positive $W$ from the fully charged state is an exact communication advantage,
\begin{equation}
\mathcal A\equiv\sup_{\rm one\text{-}way\ LOCC}\Delta\braket{H_R^{\rm can}}-\sup_{\Lambda_R,\ {\rm no\ record}}\Delta\braket{H_R^{\rm can}}
=\sup_{\rm one\text{-}way\ LOCC}\Delta\braket{H_R^{\rm can}} ,
\label{eq:si-commadv}
\end{equation}
with a zero baseline. A communication advantage is not an entanglement witness: it can occur for product top eigenstates \cite{Haque2024aspects}. The finite-$N$ symmetry-broken (SB) state is not an eigenstate, so the theorem does not apply to it, and a small
no-communication gain is then possible (\ensuremath{2.6\times10^{-5}}\,$h$, see below).

\textit{Numerical checks.} The best outcome-independent receiver unitary gives \ensuremath{0}\ in \ensuremath{660}\ cases on the fully charged eigenstate, and the dual bound of the semidefinite program (SDP) over all
outcome-independent CPTP maps gives \ensuremath{0}\ in \ensuremath{64}\ cases ($N=4$; Section~\ref{sec:S6}).

\subsection{Lemma 2 (general formula for rotation feedback)}

\textbf{Statement.} For any $H$, any $\rho$, $X_A^2=\mathbb{I}$ and an involution $G$ on the receiver, with $U_\mu=e^{-is_\mu\varphi G}$,
\begin{equation}
\begin{gathered}
\Delta E_B(\varphi)=\frac\eta2\sin2\varphi-\frac{\xi'}2(1-\cos2\varphi),\\
\eta=\tfrac12\braket{\{X_A,i[G,H]\}}_\rho,\qquad \xi'=\braket{H-GHG}_{\rho'}=\tfrac12\braket{[G,[G,H]]}_{\rho'},
\end{gathered}
\label{eq:si-lemma2}
\end{equation}
so that the optimum over $\varphi$ is
\begin{equation}
E_B^{\rm opt}=\tfrac12\Big[\sqrt{\xi'^2+\eta^2}-\xi'\Big],\qquad
\cos2\varphi_\uparrow=\frac{\xi'}{\sqrt{\xi'^2+\eta^2}},\qquad\sin2\varphi_\uparrow=\frac{\eta}{\sqrt{\xi'^2+\eta^2}} .
\label{eq:si-lemma2-opt}
\end{equation}
Under the QET condition for $B=\operatorname{supp}G$, $\eta=\braket{X_A\,i[G,H]}_\rho$ and $\xi'=\braket{H-GHG}_\rho$. If in addition $\rho$ is a top eigenstate, $\xi'\ge0$.

\textit{Proof.} Expanding the conjugation,
\begin{equation}
U_\mu^\dagger HU_\mu=\cos^2\varphi\,H+\sin^2\varphi\,GHG+s_\mu\sin\varphi\cos\varphi\;i[G,H] .
\label{eq:si-conj}
\end{equation}
Averaging over $P_\mu\rho P_\mu$ and using $\sum_\mu s_\mu P_\mu OP_\mu=\tfrac12\{X_A,O\}$ gives Equation~\eqref{eq:si-lemma2}. The identity $[G,[G,H]]=2(H-GHG)$ gives the second form of $\xi'$. Writing
$\Delta E_B=\tfrac12[\eta\sin2\varphi+\xi'\cos2\varphi-\xi']$ gives Equation~\eqref{eq:si-lemma2-opt}. Under the QET condition $i[G,H]$ and $H-GHG$ contain only terms that commute with $X_A$. \hfill$\square$

\textbf{Eigenstate identity.} Let $\ket E$ be any eigenstate of an $XX$ graph with local fields, so that $-h_pZ_p$ is the only term that fails to commute with $X_p$. Then for $q\ne p$,
\begin{equation}
\eta_{pq}\equiv\braket{E|X_p\,i[Y_q,H]|E}=2h_p\braket{E|Y_pY_q|E} .
\label{eq:si-eta-identity}
\end{equation}
\textit{Proof.} $\braket{E|[X_pY_q,H]|E}=0$ gives $\braket{X_p[Y_q,H]}=-\braket{[X_p,H]Y_q}$, and $[X_p,H]=2ih_pY_p$. \hfill$\square$

This identity holds to \ifmmode\mbox{machine precision (\ensuremath{<10^{-13}})}\else machine precision (\ensuremath{<10^{-13}})\fi\ on all \ensuremath{264}\ eigenstates of \ensuremath{33}\ random $XX$ graphs (\ensuremath{9120}\ pairs; Figure~\ref{fig:S3}b). In the network, conjugation with $G=Y_{B_r}$ flips every term of Equation~\eqref{eq:si-Hcan}, so $H-GHG=2H_r^{\rm can}$ and $\xi'=2\braket{H_r^{\rm can}}$. Therefore,
for the sender $A_r$ of the receiver's own cell,
\begin{equation}
E_H=\sqrt{\braket{H_r^{\rm can}}^2+h^2\braket{Y_{A_r}Y_{B_r}}^2}-\braket{H_r^{\rm can}} ,
\label{eq:si-EH}
\end{equation}
which reduces to $w-\kappa$ in the single cell. Both inputs are parity even, so that $E_H$ takes the same value on the exact (cat) eigenstate and on the SB state of the ordered phase, up to the finite-size corrections noted in Section~\ref{sec:S4}.

\textbf{Remark (parity and the own-bit optimum).} Because $H$ and the eigenstates are real, conditional receiver states have no $Y$ component and an optimal unitary is a rotation about $y$; the Hotta $Y$ family equals the SU(2) optimum to \ifmmode\mbox{machine precision (\ensuremath{<10^{-13}})}\else machine precision (\ensuremath{<10^{-13}})\fi\ over \ensuremath{660}\ cases (and to \ifmmode\mbox{machine precision (\ensuremath{<10^{-13}})}\else machine precision (\ensuremath{<10^{-13}})\fi\ for the finite-$N$ SB state). In a parity eigenstate, the global parity $\prod_iZ_{A_i}Z_{B_i}$ maps $s\to-s$ and $x\to-x$, so the optimal own-bit angles obey $\varphi_{-}=-\varphi_{+}$ and hence the antisymmetric Hotta rule is the optimal own-bit rotation: $E_H={\rm CI_{opt}}$ for $g\le g_c$ and on the cat eigenstate. An SB state has no such symmetry, so two independent angles can do better: there ${\rm CI_{opt}}>E_H$ (Table~1 of the main text).

\subsection{Proposition 3 (exact optimum)}

\textbf{Statement.} Let $\mathbf s\in\{\pm1\}^{\mathcal N(r)}$ be the outcomes of the $A$ neighbors of $B_r$, with $p(\mathbf s)=\operatorname{Tr}[\Pi_{\mathbf s}\rho]$. Then
\begin{equation}
H_r^{\rm can}=\sum_{\mathbf s}\Pi_{\mathbf s}\otimes h_r(\mathbf s),\qquad h_r(\mathbf s)=-hZ+f_r(\mathbf s)X,\qquad f_r(\mathbf s)=-\sum_{a\in\mathcal N(r)}J_as_a ,
\label{eq:si-Hcan-block}
\end{equation}
with top eigenvalue $\lambda_{\mathbf s}=\sqrt{h^2+f_r(\mathbf s)^2}$. For every protocol in $\mathcal C$, including maps conditioned on any further bits and joint maps on all receivers,
\begin{equation}
\Delta\braket{H_r^{\rm can}}\le W_r^*\equiv\sum_{\mathbf s}p(\mathbf s)\lambda_{\mathbf s}-\braket{H_r^{\rm can}}_\rho .
\label{eq:si-prop3}
\end{equation}
The bound is attained by measure-and-prepare with the neighbor bits. Hence $W^*=\sum_rW_r^*$ is the optimum over $\mathcal C$ with $S$ containing all $A$ qubits, and
${\rm RST_{nbr}}=W_r^*$ per receiver.

\textit{Proof.} Let $\tau$ be the final state after any protocol in $\mathcal C$. By (F2) the reduced state of the $A$ qubits after their measurement is unchanged by the receivers' maps, so $\operatorname{Tr}[\Pi_{\mathbf s}\tau]=p(\mathbf s)$. Then
$\operatorname{Tr}[H_r^{\rm can}\tau]=\sum_{\mathbf s}\operatorname{Tr}[(\Pi_{\mathbf s}\otimes h_r(\mathbf s))\tau]\le\sum_{\mathbf s}\lambda_{\mathbf s}\operatorname{Tr}[\Pi_{\mathbf s}\tau]=\sum_{\mathbf s}p(\mathbf s)\lambda_{\mathbf s}$, using $h_r(\mathbf s)\le\lambda_{\mathbf s}\mathbb{I}$. Equality holds if, in branch $\mathbf s$, $B_r$ is prepared in the top eigenvector of $h_r(\mathbf s)$; this needs exactly the bits $\mathcal N(r)$. Summation over $r$ uses $H_R^{\rm can}=\sum_rH_r^{\rm can}$; the optima are simultaneously attained because they act on different receivers. \hfill$\square$

\textbf{Consequences.} (i) Further bits raise rotation gains but cannot raise the exact optimum: ${\rm RST_{all}}={\rm RST_{nbr}}$ (agreement \ifmmode\mbox{machine precision (\ensuremath{<10^{-13}})}\else machine precision (\ensuremath{<10^{-13}})\fi). (ii) On the product state $P=\bigotimes_i\ket{T}_i$, the neighbor bits are independent and uniform and $\braket{H_r^{\rm can}}_P=\kappa$, which gives the degree formula
\begin{equation}
W_r^*(P)=2^{-(d_r+1)}\sum_{\mathbf s}\sqrt{h^2+\Big(2ks_0+g\sum_{j=1}^{d_r}s_j\Big)^2}-\kappa ,
\label{eq:si-degree}
\end{equation}
with $d_r$ the number of bonds of $B_r$. (iii) A measure-and-prepare map with fewer bits $K\subset\mathcal N(r)$ sees only the conditional mean field $\bar f_r(\boldsymbol\kappa)=\mathbb E[f_r|\boldsymbol\kappa]$. The best preparation is its top eigenvector, so that
\begin{equation}
{\rm RST}_K=\sum_{\boldsymbol\kappa}p(\boldsymbol\kappa)\sqrt{h^2+\bar f_r(\boldsymbol\kappa)^2}-\braket{H_r^{\rm can}}_\rho .
\label{eq:si-RST-K}
\end{equation}
Unlike $W_r^*$, this can be negative, because a reset also erases correlations with the unobserved neighbors, which contribute to $\braket{H_r^{\rm can}}_\rho$. This is the origin of the negative ${\rm RST_{own}}$ at $(h,k)=(1,0.5)$ (\ensuremath{-101.07}\,\% of $E_B^{\max}$ at $g_c$ and negative above $g/g_c=\ensuremath{0.573}$; Section~\ref{sec:S8}). Any statement that dissipative feedback retains a large fraction must therefore name ${\rm RST_{nbr}}$ or be scoped to $(1,1)$ and $(1,2)$.

\textit{Numerical checks.} ${\rm RST_{nbr}}$ equals the SDP optimum given the neighbor bits to \ifmmode\mbox{machine precision (\ensuremath{<10^{-13}})}\else machine precision (\ensuremath{<10^{-13}})\fi\ for \ensuremath{160}\ receivers ($N=4$; $T$, $P$ and SB; Section~\ref{sec:S6}).

\subsection{Lemma 4 (conditional purity)}

\textbf{Statement.} Let $\mathbf r_{\mathbf s}$ be the Bloch vector of $B_r$ conditional on the neighbor bits $\mathbf s$. For any state $\rho$, the best outcome-dependent rotation with the neighbor bits gives
\begin{equation}
{\rm NET}_u=\sum_{\mathbf s}p(\mathbf s)|\mathbf r_{\mathbf s}|\lambda_{\mathbf s}-\braket{H_r^{\rm can}}_\rho,\qquad
{\rm RST_{nbr}}-{\rm NET}_u=\sum_{\mathbf s}p(\mathbf s)\big(1-|\mathbf r_{\mathbf s}|\big)\lambda_{\mathbf s}\ge0 .
\label{eq:si-lemma4}
\end{equation}
Rotation and reset coincide if and only if all conditional states with $p(\mathbf s)>0$ are pure. With further bits $\mathbf t$, ${\rm ALL}_u-{\rm NET}_u=\sum_{\mathbf s}p(\mathbf s)\lambda_{\mathbf s}\big(\mathbb E[|\mathbf r_{\mathbf s,\mathbf t}|\,|\,\mathbf s]-|\mathbf r_{\mathbf s}|\big)\ge0$.

\textit{Proof.} Writing $h_r(\mathbf s)=\lambda_{\mathbf s}\hat{\mathbf n}_{\mathbf s}\cdot\boldsymbol\sigma$, the conditional energy is $\lambda_{\mathbf s}\hat{\mathbf n}_{\mathbf s}\cdot\mathbf r$. A rotation preserves $|\mathbf r|$, and the optimum aligns $\mathbf r_{\mathbf s}$ with $\hat{\mathbf n}_{\mathbf s}$, which gives $\lambda_{\mathbf s}|\mathbf r_{\mathbf s}|$. Subtraction from Equation~\eqref{eq:si-prop3} gives the difference. The conditional mean $\mathbf r_{\mathbf s}=\mathbb E[\mathbf r_{\mathbf s,\mathbf t}|\mathbf s]$ and the triangle inequality give the last claim, since $h_r(\mathbf s)$ does not depend on $\mathbf t$. \hfill$\square$

\textbf{Scope of the mechanism.} Lemma~4 holds exactly for any state: to \ifmmode\mbox{machine precision (\ensuremath{<10^{-13}})}\else machine precision (\ensuremath{<10^{-13}})\fi\ over \ensuremath{648}\ ED receiver cases ($T$, $P$, SB), to \ifmmode\mbox{machine precision (\ensuremath{<10^{-13}})}\else machine precision (\ensuremath{<10^{-13}})\fi\ over \ensuremath{296}\ bulk points, to \ifmmode\mbox{machine precision (\ensuremath{<10^{-13}})}\else machine precision (\ensuremath{<10^{-13}})\fi\ (\ensuremath{576}\ cases) and \ifmmode\mbox{machine precision (\ensuremath{<10^{-13}})}\else machine precision (\ensuremath{<10^{-13}})\fi\ (\ensuremath{592}\ points) at $(h,k)=(1,0.5)$ and $(1,2)$, and to \ifmmode\mbox{machine precision (\ensuremath{<10^{-13}})}\else machine precision (\ensuremath{<10^{-13}})\fi\ on random states. The physical reading must be stated narrowly. With neighbor bits, the receiver's conditional state is mixed mainly because unobserved non-neighbor cells are correlated with it, so that more $A$ bits narrow the gap: at $g_c$, $h=k=1$, going from two bits to \ensuremath{16}\ bits removes \ensuremath{88.5}\,\% of the neighbor-bit gap (not converged). ``Entangled with the other receivers'' is accurate only when all $A$ bits are known. The monogamy reading of the main text is asserted for $g\le g_c$; above $g_c$ both cat and SB values are reported and the explanation is scoped accordingly.
{}\section{Perturbation theory of the network top state}
\label{sec:S3}

\subsection{Selection rule}

At $g=0$ the fully charged state is the product $P=\bigotimes_i\ket{T}_i$ with $\braket{H}=0$. The perturbation is $V=-g\sum_{e\in E}X_{B_i}X_{A_j}$. Each cell parity $Z_{A_i}Z_{B_i}$ commutes with $H_i$, and each bond flips the parities of the two cells it joins. A term of order $n$ in Rayleigh--Schr\"odinger perturbation theory therefore contributes only if the $n$ bonds used, taken as a multigraph on the cells, have even degree at every cell. Such a multigraph is a union of doubled edges and cycles. This gives three statements:
\begin{itemize}
\item[(i)] The first order vanishes, $\braket{P|X_{B_i}X_{A_j}|P}=\braket{X_B}\braket{X_A}=0$.
\item[(ii)] On a simple cell graph the second order involves only doubled bonds, so that bonds add independently: $E_2=|E|C_2$.
\item[(iii)] Odd orders vanish identically on bipartite simple cell graphs (paths, stars and even rings), where the remainder is $O(g^4)$. On a cell graph with an odd cycle the first odd order equals the length of its shortest odd cycle.
\end{itemize}
Thus
\begin{equation}
\lambda_{\max}=|E|C_2g^2+O(g^3),\qquad\text{with remainder }O(g^4)\text{ on bipartite simple cell graphs.}
\label{eq:si-lambda-pert}
\end{equation}

\subsection{Second order: the coefficient $C_2$}

From $X_B\ket{T}=[(a-b)\ket{\psi^+}+(a+b)\ket{\psi^-}]/\sqrt2$ and $X_A\ket{T}=[(a-b)\ket{\psi^+}-(a+b)\ket{\psi^-}]/\sqrt2$, with $(a\mp b)^2=(\xi\mp k)/\xi$, and the eigenvalues of Table~\ref{tab:S1},
\begin{equation}
C_2=\frac{1}{16\xi^2}\Big[\frac{(\xi-k)^2}{\xi+k}+\frac{(\xi+k)^2}{\xi-k}+\frac{2h^2}{\xi}\Big]
=\frac{2h^4+5h^2k^2+4k^4}{8h^2\xi^3},
\label{eq:si-C2}
\end{equation}
with $C_2=\ensuremath{0.4861359}$ at $h=k=1$. Exact Rayleigh--Schr\"odinger perturbation theory confirms $E_2=|E|C_2$ to \ifmmode\mbox{machine precision (\ensuremath{<10^{-13}})}\else machine precision (\ensuremath{<10^{-13}})\fi\ on simple cell graphs. The first-order state of one bond, with $H_0\ket{T_1}=X_BX_A\ket{TT}$ and $\braket{TT|T_1}=0$, is
\begin{equation}
\ket{T_1}=\frac{1}{8\xi}\Big[-\frac{\xi-k}{\xi+k}\ket{\psi^+\psi^+}-\frac h\xi\ket{\psi^+\psi^-}+\frac h\xi\ket{\psi^-\psi^+}+\frac{\xi+k}{\xi-k}\ket{\psi^-\psi^-}\Big] ,
\label{eq:si-T1}
\end{equation}
so that the fully charged network state is entangled across cells at $O(g)$. The Hellmann--Feynman relation gives $\braket{X_BX_A}=-2gC_2+O(g^3)$ on a bond, i.e., a bond energy $+2g^2C_2$. The normalized second-order components in the cell eigenbasis and the local expectation values are, for two cells with the bond between $B_0$ and $A_1$,
\begin{gather}
c_{TT}=1-g^2\frac{2h^6+9h^4k^2+16h^2k^4+8k^6}{64h^4\xi^4},\quad
c_{TG}=c_{GT}=g^2\frac{k(h^2+2k^2)}{32h\xi^4},\quad
c_{GG}=g^2\frac{k^2}{64\xi^4},\label{eq:si-comps}\\
\braket{Z_{B_0}}=\braket{Z_{A_1}}=-\frac h\xi+g^2\frac{4h^6+17h^4k^2+24h^2k^4+8k^6}{32h^3\xi^5},\label{eq:si-Zpert}\\
\braket{Z_{A_0}}=\braket{Z_{B_1}}=-\frac h\xi+g^2\frac{k^2(5h^4+16h^2k^2+8k^4)}{32h^3\xi^5},\label{eq:si-Zpert2}\\
\braket{X_{A_0}X_{B_0}}=\braket{X_{A_1}X_{B_1}}=-\frac k\xi-g^2\frac{k(4h^4+11h^2k^2+4k^4)}{32h^2\xi^5}.\label{eq:si-XXpert}
\end{gather}
All these closed forms agree with exact perturbation theory to \ensuremath{2.4\times10^{-12}}\ (relative error; Figure~\ref{fig:S1}a).

\subsection{Odd orders and the multi-edge exception}

For the three-cell ring the odd part of $\lambda_{\max}(g)$ is nonzero: the coefficient of $g^3$ is $E_3=\ensuremath{1.209816}$ at $h=k=1$, \ensuremath{15.26455}\ at $(h,k)=(0.7,1.6)$ and \ensuremath{0.01595912}\ at $(1.9,0.6)$ (Figure~\ref{fig:S1}b); hence $\lambda_{\max}$ is not even in $g$ there. On the five-cell ring the first odd order is the fifth, with coefficient \ensuremath{3.552}\ ($h=k=1$). On bipartite simple cell graphs $|E_3|$ vanishes to \ifmmode\mbox{machine precision (\ensuremath{<10^{-13}})}\else machine precision (\ensuremath{<10^{-13}})\fi\ (Figure~\ref{fig:S1}d).

The two-cell ring is excluded from Equation~\eqref{eq:si-lambda-pert}: it has two bonds between the same two cells, so a cross term between different bonds survives the selection rule at second order. There the second-order coefficient is \ensuremath{1.7678}, against $2C_2=\ensuremath{0.97227}$ ($h=k=1$). All rings of the main text have $N\ge3$ and are simple cell graphs.

\subsection{Range of validity}

The expansion parameter is $g/\Delta$ with the two-cell top gap $\Delta=2(\xi-k)=2h^2/(\xi+k)$. The leading-order formulas need $g\ll\Delta$, which becomes restrictive for $k\gg h$. The relative error of $\lambda_{\max}$ reaches the 1\,\% level at $g/\Delta=\ensuremath{0.20}$--\ensuremath{0.26}, and that of the coherent gain on a bond at $g/\Delta=\ensuremath{0.079}$--\ensuremath{0.10}\ (Figure~\ref{fig:S1}c). The critical point lies outside this perturbative regime.

\subsection{Coherent gain across one bond}

Consider Alice of cell 1 measuring $X_{A_1}$ and Bob of cell 0 rotating $B_0$ with $G=Y_{B_0}$. From $i[Y_{B_0},H]=2hX_{B_0}-4kX_{A_0}Z_{B_0}-2gZ_{B_0}X_{A_1}$ one obtains, exactly and for every state,
\begin{equation}
\eta=\braket{X_{A_1}(2hX_{B_0}-4kX_{A_0}Z_{B_0})}-2g\braket{Z_{B_0}} .
\label{eq:si-eta-split}
\end{equation}
For a parity-symmetric state ($\braket{X_{A_1}}=0$) the first term is a connected correlator $\eta_{\rm corr}$, and the second term $\eta_{\rm bond}=-2g\braket{Z_{B_0}}$ is a one-body expectation value that survives in product states. In general, splitting the terms that act on $B$ as $H_B^{\rm can}=H_B^{(0)}+X_A\otimes B_1$ gives $\eta=\braket{X_A\,i[G,H_B^{(0)}]}+\braket{i[G,B_1]}$. The term $\braket{i[G,B_1]}$ is classical feedback of a field: the measured bit tells the receiver the sign of a local field. It is not energy transported through the network.

To leading order in the top state,
\begin{equation}
\eta_{\rm corr}=-g\frac{h(2h^2+3k^2)}{2\xi^3},\qquad
\eta_{\rm bond}=g\frac{2h}{\xi},\qquad
\eta=g\eta_1,\qquad\eta_1=\frac{h(2h^2+k^2)}{2\xi^3},
\label{eq:si-eta-pert}
\end{equation}
with corrections $O(g^3)$, and $\eta_1=\ensuremath{0.530330}$ at $h=k=1$. The correlation part has the opposite sign and cancels the fraction $(2h^2+3k^2)/(4\xi^2)\in(\tfrac12,\tfrac34)$ of the bond part. This is consistent with the variational principle: the top state has already raised the bond energy by $2g^2C_2$. With $\kappa_0=(h^2+2k^2)/\xi$,
\begin{equation}
E_B^{\rm opt}({\rm top})=\frac{g^2\eta_1^2}{8\kappa_0}+O(g^4)=\frac{g^2h^2(2h^2+k^2)^2}{32\xi^5(h^2+2k^2)}+O(g^4),
\label{eq:si-EB-top}
\end{equation}
that is, $E_B^{\rm opt}({\rm top})=\ensuremath{0.0165728}\,g^2/h$ at $h=k=1$. In the product state $P$ one has, exactly for all $g$, $\eta_{\rm corr}=0$ and
\begin{equation}
E_B^{\rm opt}(P)=\frac{\sqrt{g^2h^2+(h^2+2k^2)^2}-(h^2+2k^2)}{\xi}\simeq\frac{g^2h^2}{2\xi(h^2+2k^2)},
\label{eq:si-EB-prod}
\end{equation}
which at $g=k$ equals the single-cell value $E_B^{\max}$ exactly: this gain is purely bond mediated. As $g\to0$,
$E_B^{\rm opt}({\rm top})/E_B^{\rm opt}(P)\to[(2h^2+k^2)/(4\xi^2)]^2\in(\tfrac1{16},\tfrac14)$, which equals $(3/8)^2$ at $h=k$.

\begin{figure}[!htbp]
\centering
\includegraphics[width=\textwidth]{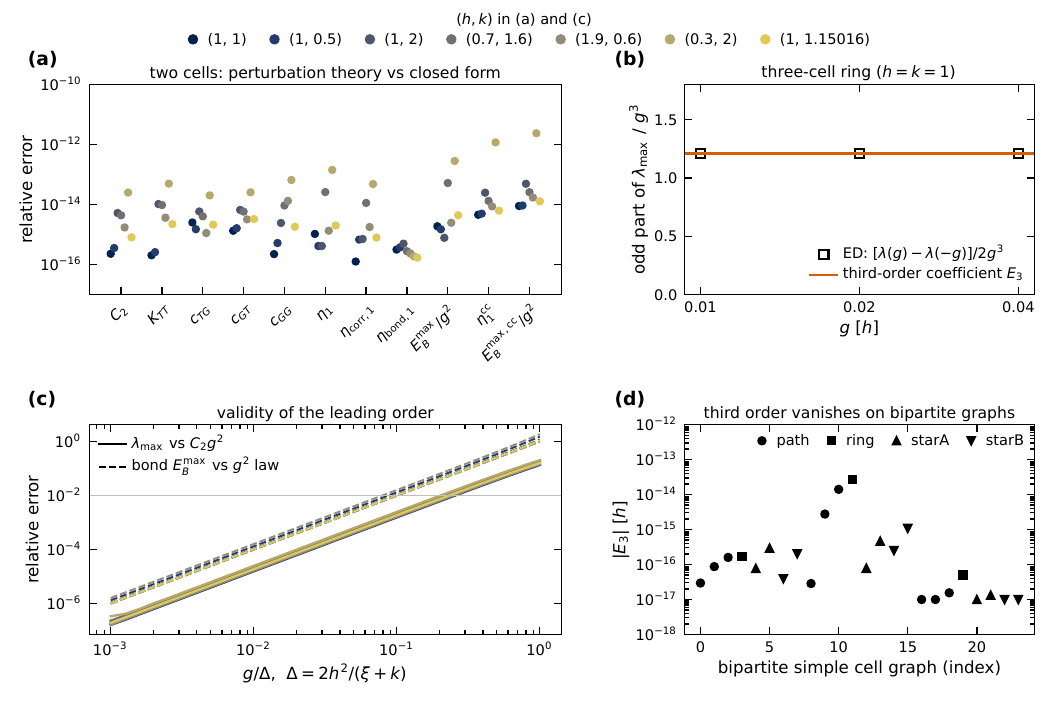}
\caption{\textbf{Perturbation theory in the inter-cell coupling $g$ against exact results.}
(a) Two cells: relative error of every perturbative coefficient (second-order coefficients $C_2$, $K_{TT}$,
$c_{TG}$, $c_{GT}$, $c_{GG}$; first-order coherent-gain coefficients $\eta_1$, $\eta_{{\rm corr},1}$,
$\eta_{{\rm bond},1}$; $E_B^{\max}/g^2$; superscript cc: cross-cell direction without a bond containing $X_A$) against its closed form,
for seven $(h,k)$ sets (colors); largest relative error \ensuremath{2.4\times10^{-12}}. At $h=k=1$: $C_2=\ensuremath{0.4861359}$,
$\eta_1=\ensuremath{0.530330}$ and $E_B^{\max}/g^2=\ensuremath{0.0165728}$ (bond direction) or \ensuremath{0.00184142}\ (cross-cell
direction), in units of $h$.
(b) Three-cell ring ($h=k=1$): odd part of the top eigenvalue, $[\lambda_{\max}(g)-\lambda_{\max}(-g)]/2g^3$,
from exact diagonalization (squares) against the third-order coefficient $E_3=\ensuremath{1.209816}$ (line).
(c) Validity of the leading order: relative error of $\lambda_{\max}$ against $|E|C_2g^2$ (solid) and of the
bond $E_B^{\max}$ against its $g^2$ law (dashed) versus $g/\Delta$, $\Delta=2h^2/(\xi+k)$,
$\xi=(h^2+k^2)^{1/2}$; the 1\,\% level (grey line) is reached at $g/\Delta=\ensuremath{0.20}$--\ensuremath{0.26}\
for $\lambda_{\max}$ and \ensuremath{0.079}--\ensuremath{0.10}\ for $E_B^{\max}$.
(d) Third-order coefficient $|E_3|$ on bipartite simple cell graphs (path, rings with an even number of cells,
starA, starB): zero to \ifmmode\mbox{machine precision (\ensuremath{<10^{-13}})}\else machine precision (\ensuremath{<10^{-13}})\fi, so that $\lambda_{\max}=|E|C_2g^2+O(g^4)$ there.}
\label{fig:S1_pert}\label{fig:S1}
\end{figure}

The cross-cell direction without a bond containing $X_{A_0}$ (Alice of cell 0, Bob of cell 1) has $\eta_{\rm bond}\equiv0$. Its gain is purely correlation mediated, vanishes in $P$, and has the leading form $\ensuremath{0.00184142}\,g^2/h$ at $h=k=1$, about one order of magnitude below the bond direction (Figure~\ref{fig:S1}a).

{}

\subsection{Global ergotropy}

\begin{figure}[!htbp]
\centering
\includegraphics[width=\textwidth]{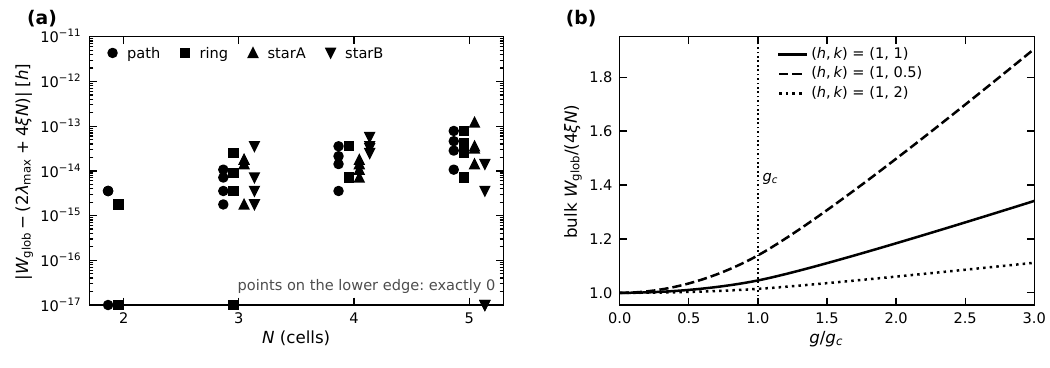}
\caption{\textbf{Global ergotropy of the fully charged network.}
(a) Deviation of the global ergotropy $W_{\rm glob}=\lambda_{\max}-\lambda_{\min}$ from the identity
$W_{\rm glob}=2\lambda_{\max}+4\xi N$, $\xi=(h^2+k^2)^{1/2}$, by exact diagonalization for the four
topologies (\ensuremath{56}\ cases; relative error \ifmmode\mbox{machine precision (relative error \ensuremath{<10^{-13}})}\else machine precision (relative error \ensuremath{<10^{-13}})\fi; the underlying operator identity
$UH'U^\dagger=-H'$ holds exactly, deviation \ensuremath{0}). Points on the lower edge are exactly zero.
(b) Bulk $W_{\rm glob}$ per cell divided by its $g=0$ value $4\xi$ versus $g/g_c$ for $(h,k)=(1,1)$, $(1,0.5)$
and $(1,2)$. At $h=k=1$ the per-cell values are \ensuremath{5.6569}\,$h$ ($g=0$), \ensuremath{5.7183}\,$h$ ($g_c/2$),
\ensuremath{5.9165}\,$h$ ($g_c$) and \ensuremath{6.6965}\,$h$ ($2g_c$). The rise reflects the growing bandwidth of a
different Hamiltonian for each $g$; it is not a trade-off between storage and activation.}
\label{fig:S2_ergotropy}\label{fig:S2}
\end{figure}

Every coupling of the network joins an $A$ qubit and a $B$ qubit, so the qubit graph is bipartite for all topologies, including odd rings. With $H'=H+2\xi N$ and $U=\prod_jX_j\prod_{a}Z_a$ ($j$ over all qubits, $a$ over the $A$ qubits), the identity $UH'U^\dagger=-H'$ holds exactly, so that $\lambda_{\min}=-\lambda_{\max}-4\xi N$ and
\begin{equation}
W_{\rm glob}=\lambda_{\max}-\lambda_{\min}=2\lambda_{\max}+4\xi N .
\label{eq:si-Wglob}
\end{equation}
The operator identity holds with deviation \ensuremath{0}, and the relation between eigenvalues holds to \ifmmode\mbox{machine precision (relative error \ensuremath{<10^{-13}})}\else machine precision (relative error \ensuremath{<10^{-13}})\fi\ in \ensuremath{56}\ cases (Figure~\ref{fig:S2}a). In the bulk at $h=k=1$, $W_{\rm glob}$ per cell equals \ensuremath{5.6569}\,$h$ at $g=0$, \ensuremath{5.7183}\,$h$ at $g_c/2$, \ensuremath{5.9165}\,$h$ at $g_c$ and \ensuremath{6.6965}\,$h$ at $2g_c$, a rise of \ensuremath{18.38}\,\% at $2g_c$ (Figure~\ref{fig:S2}b). This rise reflects the larger bandwidth of a different Hamiltonian at each $g$; we do not read it as a trade-off between storage and activation.

{}
{}\section{Free-fermion solution, critical point and symmetry breaking}
\label{sec:S4}

\begin{figure}[!htbp]
\centering
\includegraphics[width=\textwidth]{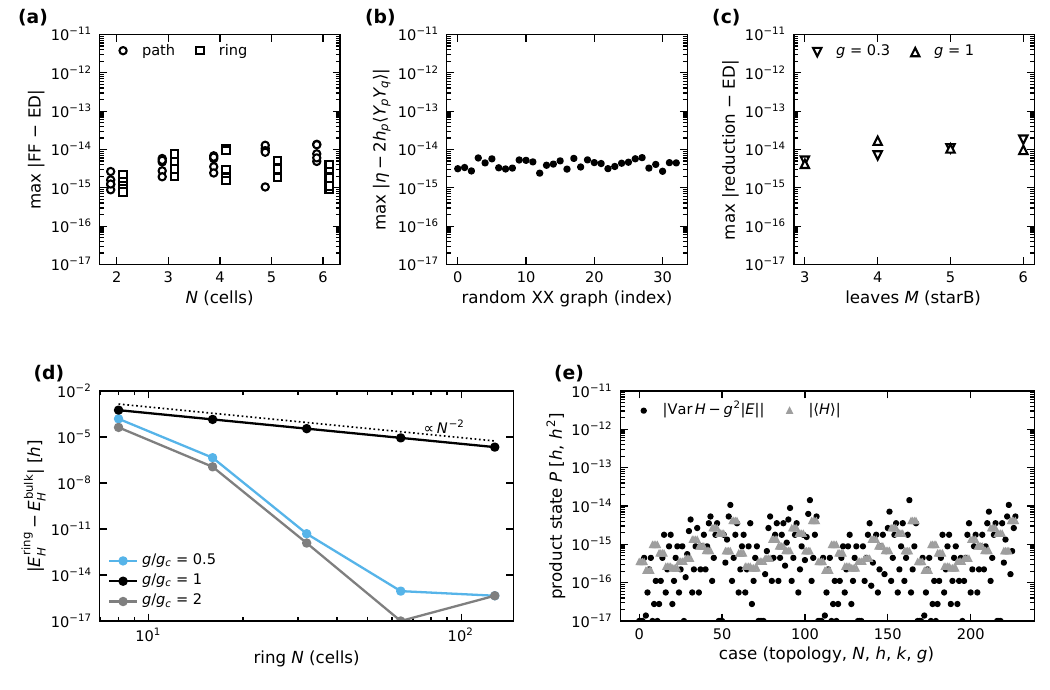}
\caption{\textbf{Validation of the free-fermion and reduced solvers.}
(a) Free fermions (FF) against exact diagonalization (ED): largest error over $\lambda_{\max}$, the second
eigenvalue, $\langle Z\rangle$, $\langle XX\rangle$, $\langle YY\rangle$, random Pauli strings and the parity, for
path and ring networks with $N=2$--6 and five $(h,k,g)$ sets: \ifmmode\mbox{machine precision (\ensuremath{<10^{-13}})}\else machine precision (\ensuremath{<10^{-13}})\fi\ (\ensuremath{50}\ cases,
\ensuremath{500}\ Pauli strings).
(b) Coherent-gain identity $\eta=2h_p\langle Y_pY_q\rangle$ on all eigenstates of \ensuremath{33}\ random
$XX$ graphs (\ensuremath{264}\ eigenstates, \ensuremath{9120}\ pairs): \ifmmode\mbox{machine precision (\ensuremath{<10^{-13}})}\else machine precision (\ensuremath{<10^{-13}})\fi.
(c) Leaf-symmetric reduction of starB against full ED: \ifmmode\mbox{machine precision (\ensuremath{<10^{-13}})}\else machine precision (\ensuremath{<10^{-13}})\fi.
(d) Convergence of the ring to the bulk: per-cell $E_H$ of rings with $N$ cells against the bulk value (Bloch
quadrature on an even grid that excludes $q=0$) at $g/g_c=0.5$, 1 and 2; dotted: $N^{-2}$ guide at $g_c$, where the
difference is \ensuremath{8.75\times10^{-6}}\,$h$ at $N=\ensuremath{64}$.
(e) Product state $P$: $|\langle H\rangle|$ and $|{\rm Var}\,H-g^2|E||$ over \ensuremath{228}\ cases (topologies, $N$,
$h$, $k$, $g$): \ifmmode\mbox{machine precision (\ensuremath{<10^{-13}})}\else machine precision (\ensuremath{<10^{-13}})\fi\ and \ifmmode\mbox{machine precision (\ensuremath{<10^{-13}})}\else machine precision (\ensuremath{<10^{-13}})\fi, respectively.}
\label{fig:S3_validation}\label{fig:S3}
\end{figure}

The validation of the solvers described here (Figure~\ref{fig:S3}) is discussed in Section~\ref{sec:S5}.

{}

\subsection{Jordan--Wigner mapping and Bloch matrix}

Paths and rings map to a dimerized transverse-field chain. Label the qubits along the line $A_0,B_0,A_1,B_1,\dots$ by $j=1,\dots,2N$; then $H=-h\sum_jZ_j-\sum_jJ_jX_jX_{j+1}-2\xi N$, with $J_j=2k$ inside a cell and $J_j=g$ on a bond \cite{LSM1961,Pfeuty1970}. With the Majorana operators $a_j=(\prod_{l<j}Z_l)X_j$ and $b_j=(\prod_{l<j}Z_l)Y_j$ one has $Z_j=-ia_jb_j$ and $X_jX_{j+1}=-ib_ja_{j+1}$, and therefore
\begin{equation}
H=i\sum_{jl}a_j\mathsf A_{jl}b_l-2\xi N,\qquad \mathsf A_{jj}=h,\quad \mathsf A_{j+1,j}=-J_j .
\label{eq:si-majorana}
\end{equation}
With the singular value decomposition $\mathsf A=\mathsf U\,{\rm diag}(\sigma_n/2)\,\mathsf V^{\rm T}$ the Hamiltonian decouples into modes with $ia'_nb'_n=\pm1$. The fully charged state has all modes at $+1$, so that
\begin{equation}
\lambda_{\max}=\frac12\sum_n\sigma_n-2\xi N,\qquad \braket{ia_jb_l}=(\mathsf U\mathsf V^{\rm T})_{jl},\qquad \braket{a_ja_l}=\braket{b_jb_l}=\delta_{jl} .
\label{eq:si-top-gaussian}
\end{equation}
Any Pauli string then follows from a Pfaffian of this covariance. For a real top state, the covariance has only $a$--$b$ blocks, which reduces the Pfaffian to a determinant.

In the translation-invariant limit, the two-site unit cell gives the Bloch matrix
\begin{equation}
M(q)=\begin{pmatrix}2h&-2ge^{-iq}\\-4k&2h\end{pmatrix},
\label{eq:si-bloch}
\end{equation}
with singular values
\begin{equation}
\sigma_\pm(q)^2=4h^2+2g^2+8k^2\pm2\sqrt{(g^2-4k^2)^2+4h^2\big(g^2+4k^2+4gk\cos q\big)} .
\label{eq:si-sigma}
\end{equation}
The bulk top energy per cell is $\lambda_{\max}/N=\tfrac12\int\frac{{\rm d}q}{2\pi}[\sigma_+(q)+\sigma_-(q)]-2\xi$, with the values \ensuremath{0.0307446}\,$h$ at $g_c/2$, \ensuremath{0.129847}\,$h$ at $g_c$ and \ensuremath{0.519847}\,$h$ at $2g_c$ for $h=k=1$. The last value is parity even, so cat and SB agree. Bulk correlators follow from the polar factor of $M(q)$ with Bloch quadrature on an even grid (Section~\ref{sec:S5}).

\subsection{Critical point and gaps}

From $\det M(q)=4h^2-8gke^{-iq}$, a singular value vanishes if and only if $q=0$ and
\begin{equation}
g=g_c=\frac{h^2}{2k} .
\label{eq:si-gc}
\end{equation}
Equation~\eqref{eq:si-sigma} is minimal at $q=0$, where it factorizes. The bulk single-particle gap at the top of the spectrum is thus, in closed form,
\begin{equation}
\Delta_{\rm bulk}(g)=\sigma_-(0)=\Big|\,g+2k-\sqrt{(g-2k)^2+4h^2}\,\Big| ,
\label{eq:si-gap-bulk}
\end{equation}
which gives $\Delta_{\rm bulk}(0)=2(\xi-k)$ and, for $h=k=1$, \ensuremath{0.407536}\,$h$ at $g_c/2$ and \ensuremath{0.161250}\,$h$ at $0.8g_c$; the open path with $N=320$ deviates from these by \ensuremath{9.6\times10^{-5}}\ and \ensuremath{9.4\times10^{-4}}\ (relative). At $g_c$ the bulk gap vanishes to \ifmmode\mbox{machine precision (\ensuremath{<10^{-13}})}\else machine precision (\ensuremath{<10^{-13}})\fi, and a golden-section search for its minimum reproduces $h^2/(2k)$ with relative deviation \ensuremath{<10^{-12}}\ over \ensuremath{8}\ $(h,k)$ sets. The equal-coupling point $g=k=h$ lies at $g/g_c=\ensuremath{2}$; more generally, $g=k$ means $g/g_c=2k^2/h^2$.

\textit{Finite size at $g_c$} (Figure~\ref{fig:S6}). The top gap of the open path closes as $1/N$: power-law fits over $N=\ensuremath{40}$--\ensuremath{320}\ give $z=\ensuremath{0.995}$ ($k=h$), \ensuremath{0.997}\ ($k=h/2$) and \ensuremath{0.995}\ ($k=2h$), the local exponent at the largest sizes is \ensuremath{0.998}\ ($k=h$), and $N$ times the gap equals \ensuremath{1.25}\,$h$ at $N=\ensuremath{320}$. Free-fermion gaps agree with exact diagonalization (ED) to \ifmmode\mbox{machine precision (\ensuremath{<10^{-13}})}\else machine precision (\ensuremath{<10^{-13}})\fi\ (path and ring, $N=3$--7). For $g\le g_c$ the fully charged state is unique and gapped at finite $N$, with a gap $\propto1/N$ at $g_c$. This is the physical reason for centering the operating window of the main text on $g\le g_c$.

\textit{Ordered phase.} For $g>g_c$ the top doublet of the open path splits exponentially: at $g=2g_c$, $h=k=1$, the splitting $\delta_N$ equals \ensuremath{0.00117}\,$h$, \ensuremath{1.14\times10^{-6}}\,$h$ and \ensuremath{1.09\times10^{-12}}\,$h$ at $N=10$, 20 and 40, down to \ensuremath{5.6\times10^{-97}}\,$h$ at the largest $N$ computed. It decays as $(g_c/g)^N$: $\delta_N(g/g_c)^N$ tends to a constant (\ensuremath{1.2}\,$h$ at $2g_c$), and the fitted decay rate per cell equals $\ln(g/g_c)$ to \ifmmode\mbox{machine precision (\ensuremath{<10^{-13}})}\else machine precision (\ensuremath{<10^{-13}})\fi. On the ring, the splitting of the top states of the two parity sectors falls from \ensuremath{0.02632}\,$h$ at $N=4$ to \ensuremath{3.094\times10^{-11}}\,$h$ at $N=32$ ($2g_c$).

\textit{Rings.} The bond closing the ring acquires the global parity $\mathcal P=\prod_jZ_j$ under the Jordan--Wigner mapping: $X_{2N}X_1=-i(-\mathcal P)b_{2N}a_1$. Each parity sector is therefore free, with antiperiodic ($\mathcal P=+1$) or periodic ($\mathcal P=-1$) fermions, and a sector's Gaussian state is physical only if its parity agrees with the sector. For $g\le g_c$ the top state lies in the sector $\mathcal P=+1$, which contains the product state $P$.

{}\begin{figure}[!htbp]
\centering
\includegraphics[width=\textwidth]{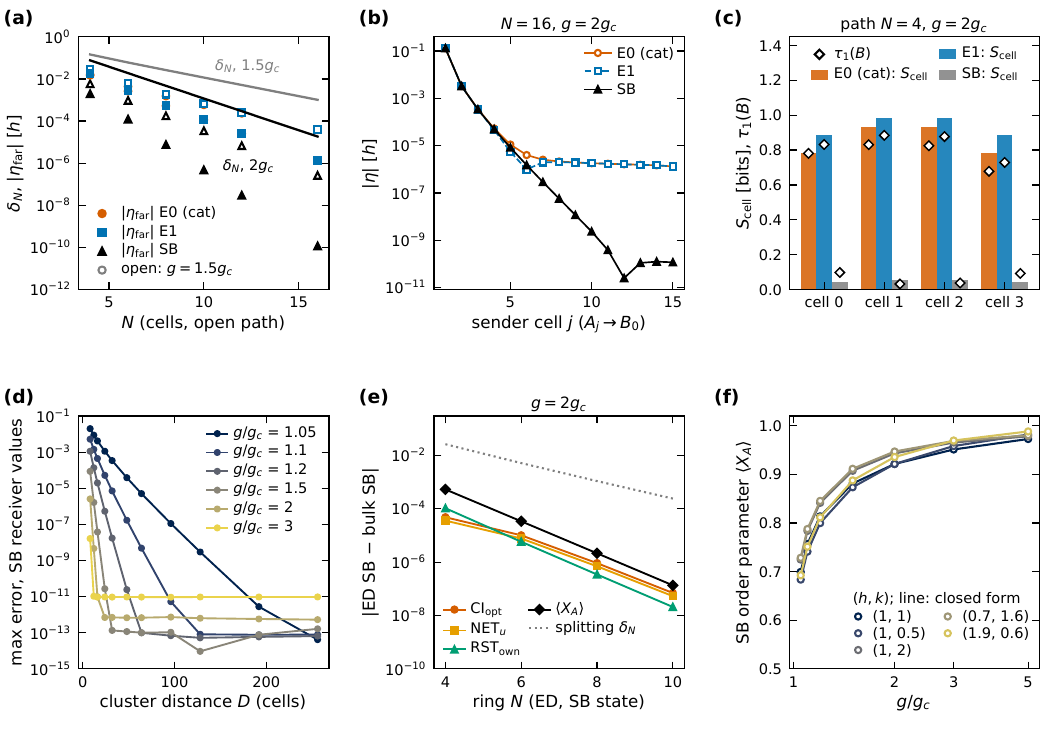}
\caption{\textbf{Ordered phase: exact cat eigenstate versus symmetry-broken (SB) state} ($h=k=1$ unless stated).
(a) Open path: splitting $\delta_N$ of the top doublet (lines; decay rate per cell \ensuremath{0.405636}\
at $1.5g_c$ and \ensuremath{0.693149}\ at $2g_c$; ED agrees with free fermions to \ifmmode\mbox{machine precision (\ensuremath{<10^{-13}})}\else machine precision (\ensuremath{<10^{-13}})\fi) and
coherent gain $|\eta_{\rm far}|$ from the far sender $A_{N-1}$ to $B_0$ for the doublet eigenstates E0 (cat),
E1 and the SB state (filled: $2g_c$; open: $1.5g_c$).
(b) $|\eta|$ for sender $A_j\to B_0$ versus $j$ ($N=16$, $2g_c$): beyond a few cells the cat and E1 values level
off, the SB value keeps decaying (far end: \ensuremath{1.3\times10^{-6}}\,$h$ for the cat, \ensuremath{1.2\times10^{-10}}\,$h$ for SB).
(c) Path, $N=4$, $2g_c$: entanglement entropy $S_{\rm cell}$ of each cell (bars) and one-tangle $\tau_1(B)$
(diamonds) for E0, E1 and SB (at $N=4$ the SB state is not an eigenstate; see (e)). Over the four topologies $S_{\rm cell}$ lies in
\ensuremath{0.78}--\ensuremath{0.96}\ bits for the cat and \ensuremath{0.011}--\ensuremath{0.055}\ bits for SB.
(d) Bulk SB construction: largest error of the SB receiver values versus the cluster distance $D$ for
$g/g_c=1.05$--3. The default truncation $D=24$ has errors \ensuremath{0.0011}, \ensuremath{5.2\times10^{-5}},
\ensuremath{5.3\times10^{-7}}\ and \ensuremath{2.7\times10^{-11}}\,$h$ at $g/g_c=1.05$, 1.1, 1.2 and 1.5; the adaptive rule
$D=\max(24,\lceil 6/\ln(g/g_c)\rceil)$ keeps it below \ensuremath{1.1\times10^{-8}}\,$h$.
(e) ED SB state of rings with $N$ cells against the bulk SB values at $2g_c$ (CI$_{\rm opt}$, NET$_u$,
RST$_{\rm own}$, $\langle X_A\rangle$); dotted: doublet splitting. The largest deviation falls from
\ensuremath{0.0091}\ ($N=4$) to \ensuremath{3.5\times10^{-6}}\ ($N=10$).
(f) SB order parameter $\langle X_A\rangle$ versus $g/g_c$ for five $(h,k)$ sets: numerics (circles) and an
empirical closed form (lines), which agree to \ensuremath{<10^{-12}}\ in \ensuremath{35}\ cases; at $h=k=1$,
$\langle X_A\rangle=\ensuremath{0.8811}$, \ensuremath{0.9213}\ and \ensuremath{0.9512}\ at $g/g_c=1.5$, 2 and 3.}
\label{fig:S4_catsb}\label{fig:S4}
\end{figure}

\subsection{Central charge}

\begin{figure}[!htbp]
\centering
\includegraphics[width=\textwidth]{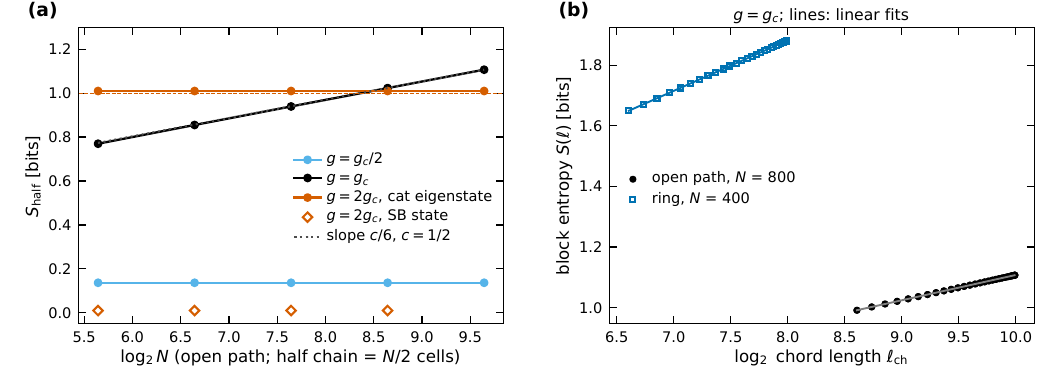}
\caption{\textbf{Entanglement of the fully charged network} ($h=k=1$, free fermions).
(a) Half-chain entropy $S_{\rm half}$ of the open path versus $\log_2N$: area law at $g=g_c/2$
(\ensuremath{0.1364}\ bits); logarithmic growth at $g_c$, with a fitted central charge $c=\ensuremath{0.5035}$ for
$N=\ensuremath{100}$--\ensuremath{800}\ (extrapolated in $1/N$: \ensuremath{0.5000}; dotted: slope $c/6$ with the Ising value
$c=1/2$); at $2g_c$ the exact cat eigenstate carries \ensuremath{1.0098}\ bits, one bit more than the SB state
(\ensuremath{0.0098}\ bits, diamonds).
(b) Block entropy $S(\ell)$ at $g_c$ versus $\log_2$ of the chord length for the open path ($N=800$) and the ring
($N=400$), with linear fits of the Calabrese--Cardy form \cite{CalabreseCardy2004}, which give $c=\ensuremath{0.5013}$
(open path) and $c=\ensuremath{0.5000}$ (ring).}
\label{fig:S5_centralcharge}\label{fig:S5}
\end{figure}

\begin{figure}[!htbp]
\centering
\includegraphics[width=\textwidth]{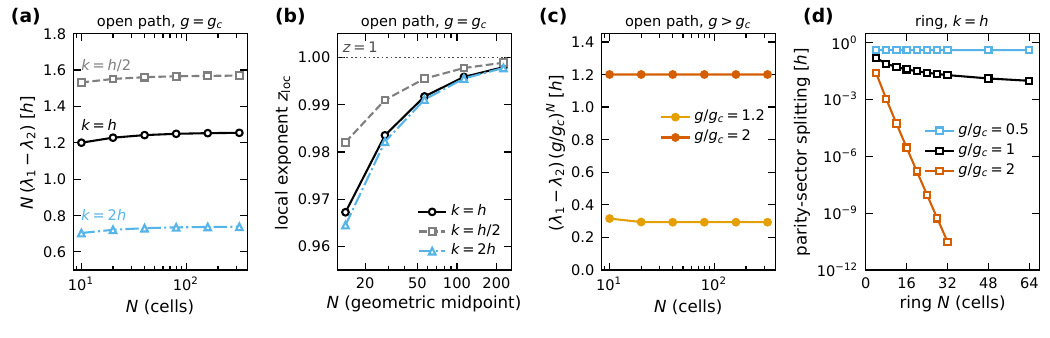}
\caption{\textbf{Finite-size structure of the top of the spectrum} (free fermions; complements Figure~2b).
(a) $N$ times the top gap $\lambda_1-\lambda_2$ of the open path at $g=g_c$ for $k=h$, $h/2$ and $2h$: it
approaches a constant (\ensuremath{1.25}\,$h$ at $N=\ensuremath{320}$ for $k=h$), i.e., the gap closes as $1/N$.
(b) Local exponent $z_{\rm loc}=-{\rm d}\ln(\lambda_1-\lambda_2)/{\rm d}\ln N$ between consecutive sizes. Power-law
fits over $N=\ensuremath{40}$--\ensuremath{320}\ give $z=\ensuremath{0.995}$ ($k=h$), \ensuremath{0.997}\ ($k=h/2$) and
\ensuremath{0.995}\ ($k=2h$); the largest-$N$ local exponent is \ensuremath{0.998}\ ($k=h$).
(c) Ordered phase ($h=k$): splitting times $(g/g_c)^N$ at $g/g_c=1.2$ and 2 tends to a constant
(\ensuremath{1.2}\,$h$ at $2g_c$), so the splitting decays as $(g_c/g)^N$; the fitted decay rate per cell equals
$\ln(g/g_c)$ to \ifmmode\mbox{machine precision (\ensuremath{<10^{-13}})}\else machine precision (\ensuremath{<10^{-13}})\fi.
(d) Ring ($h=k$): splitting between the top states of the two parity sectors versus $N$ at $g/g_c=0.5$ (gapped),
1 ($\propto1/N$) and 2 (exponential); splittings below the numerical resolution are not drawn.}
\label{fig:S6_finitesize}\label{fig:S6}
\end{figure}

At $g_c$ the half-chain entropy of the open path grows logarithmically, with slope $c/6$ in $\log_2N$. A fit over $N=\ensuremath{100}$--\ensuremath{800}\ gives $c=\ensuremath{0.5035}$; the local estimate falls from \ensuremath{0.5121}\ at the smallest sizes to \ensuremath{0.5015}\ at the largest ones, and a $1/N$ extrapolation gives \ensuremath{0.5000}, in agreement with the Ising value $c=1/2$. The Calabrese--Cardy forms \cite{CalabreseCardy2004} for a block of $\ell$ sites in a chain of length $L$,
\begin{equation}
S_{\rm ring}(\ell)=\frac c3\log_2\Big[\frac L\pi\sin\frac{\pi\ell}{L}\Big]+{\rm const},\qquad
S_{\rm open}(\ell)=\frac c6\log_2\Big[\frac{2L}\pi\sin\frac{\pi\ell}{L}\Big]+{\rm const},
\label{eq:si-cc}
\end{equation}
give $c=\ensuremath{0.5000}$ on the ring and $c=\ensuremath{0.5013}$ on the open path (Figure~\ref{fig:S5}). Away from $g_c$ the entropy saturates: at $g_c/2$ it equals \ensuremath{0.1364}\ bits with a spread below \ensuremath{<10^{-11}}\ bits for $N\ge50$. At $2g_c$ the half-chain entropy of the exact cat eigenstate is \ensuremath{1.0098}\ bits and that of the SB state \ensuremath{0.0098}\ bits; the difference is the one bit of the cat, and $S_{\rm half}({\rm cat})-1$ equals the entropy of the boundary-pinned SB chain (see below) to \ensuremath{<10^{-12}}.

{}
{}

\subsection{Cat and symmetry-broken states}

\textit{Which quantities depend on the state.} The parity $\mathcal P$ commutes with $H$, so the finite-$N$ top eigenstate for $g>g_c$ is a parity cat with an exponentially small splitting (above). Theorem~1 needs only support in the top eigenspace, so in the thermodynamic limit both cat and SB states are fully charged. Parity-even quantities ($\lambda_{\max}$, $E_H$, $\xi'$, RST$_{\rm nbr}$, $W_{\rm glob}$) take the same value on both, to \ifmmode\mbox{machine precision (\ensuremath{<10^{-13}})}\else machine precision (\ensuremath{<10^{-13}})\fi. Parity-odd-sensitive quantities (one-tangle, concurrences, $S_{\rm cell}$, conditional Bloch lengths, NET$_u$, RST$_{\rm own}$, OPT$_{\rm own}$, CI$_{\rm opt}$, far-distance $\eta$) differ, and we therefore print both values.

\textit{Finite $N$.} The state $T_{\rm SB}=(\ket{E_0}+\ket{E_1})/\sqrt2$ formed from the top states of the two parity sectors has an energy deficit of half the splitting; at $g=2g_c$, $h=k=1$, this deficit is \ensuremath{0.078}\,$h$ ($N=3$), \ensuremath{0.038}\,$h$ ($N=4$), \ensuremath{0.019}\,$h$ ($N=5$) and \ensuremath{0.0094}\,$h$ ($N=6$). It is thus not an eigenstate at small $N$. SB extremes at small $N$ must not be read as physics: we quote SB values from $N\ge6$ or from the bulk, or we state this caveat. At $2g_c$ the SB state of the ring deviates from the bulk SB values by \ensuremath{0.0091}, \ensuremath{1.4\times10^{-4}}, \ensuremath{3.7\times10^{-5}}\ and \ensuremath{3.5\times10^{-6}}\ at $N=4$, 6, 8 and 10 (largest deviation over parity-odd-sensitive receiver quantities).

\textit{Bulk: cluster decomposition.} For a parity-odd string $O$ and $A$ qubits $D$ cells away, far to the left ($L$) and right ($R$) of it,
\begin{equation}
\braket{O}_{\rm SB}=\lim_{D\to\infty}\frac{\braket{OX_{\rm far}}_{\rm sym}}{m},\qquad m=\braket{X_{\rm far}}_{\rm SB}=\sqrt{\braket{X_{{\rm far},L}X_{{\rm far},R}}_{\rm sym}},
\label{eq:si-cluster}
\end{equation}
with $\braket{O}_{\rm SB}=\braket{O}_{\rm sym}$ for parity-even $O$. The sign convention is $\braket{X_A}_{\rm SB}>0$; the order is staggered, with $\braket{X_B}_{\rm SB}=-\braket{X_A}_{\rm SB}$ (to \ifmmode\mbox{machine precision (\ensuremath{<10^{-13}})}\else machine precision (\ensuremath{<10^{-13}})\fi). The error decays with $D$ on the scale of the ordered-phase correlation length, which diverges at $g_c$ as $1/\ln(g/g_c)$ cells. The default truncation $D=24$ has errors \ensuremath{0.0011}\,$h$, \ensuremath{5.2\times10^{-5}}\,$h$, \ensuremath{5.3\times10^{-7}}\,$h$ and \ensuremath{2.7\times10^{-11}}\,$h$ at $g/g_c=1.05$, 1.1, 1.2 and 1.5. The adaptive rule $D=\max(24,\lceil6/\ln(g/g_c)\rceil)$ keeps the error below \ensuremath{1.1\times10^{-8}}\,$h$ (Figure~\ref{fig:S4}d).

\textit{Bulk: boundary-pinned chain.} As an independent construction without cluster decomposition and division by $m$, we place a zero-field ancilla in front of $A_0$. Its coupling is an exact boundary longitudinal field, and the chain stays free. The top state of this chain gives the same SB receiver values to \ensuremath{2.7\times10^{-11}}\,$h$ ($g/g_c\in\{1.5,2,3\}$), the same correlators to \ifmmode\mbox{machine precision (\ensuremath{<10^{-13}})}\else machine precision (\ensuremath{<10^{-13}})\fi\ and the same monogamy quantities to \ensuremath{1.9\times10^{-12}}. In ED, $\eta$ of the SB state equals the value on the mixture $(\ket{E_0}\bra{E_0}+\ket{E_1}\bra{E_1})/2$ to \ifmmode\mbox{machine precision (\ensuremath{<10^{-13}})}\else machine precision (\ensuremath{<10^{-13}})\fi. ED and free fermions agree on the splitting to \ifmmode\mbox{machine precision (\ensuremath{<10^{-13}})}\else machine precision (\ensuremath{<10^{-13}})\fi.

\textit{Physical contrasts.} Far from the receiver the coherent response $\eta$ differs between the states (Figure~\ref{fig:S4}a,b): beyond a few cells the values for the two exact doublet eigenstates level off, whereas the SB value keeps decaying. For $N=16$, $2g_c$, sender $A_{N-1}$ and receiver $B_0$, $|\eta|=\ensuremath{1.3\times10^{-6}}\,h$ for the cat and \ensuremath{1.2\times10^{-10}}\,$h$ for the SB state. Both are negligible on the scale of $E_B^{\max}$, although $\braket{XX}$ is long-ranged: on eigenstates, Equation~\eqref{eq:si-eta-identity} ties the rotation response to $\braket{YY}$, not to $\braket{XX}$. The order parameter is therefore of no use to a rotation. This is a statement about rotations only. For the cell entropy at $N=4$, $2g_c$, $S_{\rm cell}$ lies in \ensuremath{0.78}--\ensuremath{0.96}\ bits for the cat and in \ensuremath{0.011}--\ensuremath{0.055}\ bits for SB over the four topologies.

\subsection{Empirical closed form of the order parameter}

\textit{This formula is empirical: we found it numerically and do not derive it.} With $J_1=2k$ and $J_2=g$, for $g>g_c$,
\begin{equation}
m^8\equiv\braket{X_A}_{\rm SB}^8=\Big[1-\Big(\frac{g_c}{g}\Big)^2\Big]\frac{(J_1+J_2)^2}{(J_1+J_2)^2+4h^2} .
\label{eq:si-m}
\end{equation}
For $J_1=J_2=J$ it reduces to the uniform-chain result $m^8=1-(h/J)^2$ \cite{Pfeuty1970}. It agrees with the boundary-pinned chain to \ensuremath{<10^{-12}}\ and with the cluster construction to \ensuremath{<10^{-12}}\ (absolute error) in \ensuremath{35}\ cases with five $(h,k)$ sets and seven values of $g/g_c$ between 1.05 and 5. At $h=k=1$ it gives $m=\ensuremath{0.8811}$, \ensuremath{0.9213}\ and \ensuremath{0.9512}\ at $g/g_c=1.5$, 2 and 3 (Figure~\ref{fig:S4}f). We use this expression only as a compact summary and as a cross-check of the numerics.
{}\section{Validation of the solvers}
\label{sec:S5}

\subsection{Free fermions against exact diagonalization}

We compare the Pfaffian solver of Section~\ref{sec:S4} with ED for paths and rings with $N=2$--6 and five $(h,k,g)$ sets, over $\lambda_{\max}$, the second eigenvalue, $\braket{Z}$, $\braket{XX}$, $\braket{YY}$, \ensuremath{500}\ random Pauli strings and the parity. The largest error is \ifmmode\mbox{machine precision (\ensuremath{<10^{-13}})}\else machine precision (\ensuremath{<10^{-13}})\fi\ over \ensuremath{50}\ cases (Figure~\ref{fig:S3}a). The coherent-gain identity of Equation~\eqref{eq:si-eta-identity} holds to \ifmmode\mbox{machine precision (\ensuremath{<10^{-13}})}\else machine precision (\ensuremath{<10^{-13}})\fi\ (Figure~\ref{fig:S3}b).

\subsection{Leaf-symmetric reduction of the star}

The top state of starB (hub receives; bonds $B_0$--$A_j$, $j=1,\dots,M$) is symmetric under permutations of the $M$ leaf cells. This follows from the Perron--Frobenius theorem applied to the bipartite qubit graph after the sublattice gauge $\prod_aZ_a$ of Section~\ref{sec:S3}. We diagonalize in the basis $\ket{\text{hub cell}}\otimes\ket{n_{00},n_{01},n_{10},n_{11}}$ of occupation numbers of the four leaf-cell basis states, which has dimension $4\binom{M+3}{3}$. The reduction agrees with full ED to \ifmmode\mbox{machine precision (\ensuremath{<10^{-13}})}\else machine precision (\ensuremath{<10^{-13}})\fi\ (Figure~\ref{fig:S3}c). StarA maps onto starB by the $A\leftrightarrow B$ swap (Section~2 of the main text).

\subsection{Convergence to the bulk}

The per-cell $E_H$ of rings converges to the Bloch-quadrature value as $N^{-2}$ at $g_c$ (Figure~\ref{fig:S3}d): at $N=\ensuremath{64}$ the ring value is \ensuremath{0.0343775}\,$h$ against the bulk value \ensuremath{0.0343688}\,$h$, a difference of \ensuremath{8.75\times10^{-6}}\,$h$. For RST$_{\rm nbr}$ the corresponding values are \ensuremath{0.0892101}\,$h$ and \ensuremath{0.0892187}\,$h$. The quadrature error of the bulk top energy is at most \ensuremath{1.2\times10^{-10}}\,$h$.

\subsection{Grid note: the bulk quadrature at $g_c$}

An early version of the Bloch grid was a midpoint rule that contains $q=0$ exactly for an odd number of points. At $g=g_c$ this point has $\sigma_{\min}(M(0))=0$, so that the polar factor of $M(q)$ is arbitrary there and every bulk correlator evaluated exactly at $g_c$, the headline point, carries an error of order $1/n_q$. All data in this work use an even grid that excludes $q=0$. The grid is enforced by an assertion in the code and by a regression test, and every number evaluated exactly at $g_c$ was recomputed after the fix. On the even grid the quadrature at $g_c$ converges as $O(1/n_q^2)$ and agrees with a graded Gauss--Legendre reference to \ensuremath{2.2\times10^{-11}}. The values quoted in the main text and here are the corrected ones.

\subsection{Product state and energy bookkeeping}

For the product state $P$ the deviations of $\braket{H}$ from zero and of ${\rm Var}\,H$ from $g^2|E|$ are \ifmmode\mbox{machine precision (\ensuremath{<10^{-13}})}\else machine precision (\ensuremath{<10^{-13}})\fi\ and \ifmmode\mbox{machine precision (\ensuremath{<10^{-13}})}\else machine precision (\ensuremath{<10^{-13}})\fi\ over \ensuremath{228}\ cases (topologies, $N$, $h$, $k$, $g$; Figure~\ref{fig:S3}e). The fidelity of $P$ with the exact top eigenstate at $N=4$, $g=2g_c$, $h=k=1$ is \ifmmode\mbox{\ensuremath{0.466} (path), \ensuremath{0.311} (ring), \ensuremath{0.448} (star)}\else \ensuremath{0.466} (path), \ensuremath{0.311} (ring), \ensuremath{0.448} (star)\fi. The first-law ledger closes to \ifmmode\mbox{machine precision (\ensuremath{<10^{-13}})}\else machine precision (\ensuremath{<10^{-13}})\fi\ (Equation~\eqref{eq:si-ledger}), and the two-cell partition table agrees with the analytic theory to \ensuremath{3.4\times10^{-8}}\,$h$ (Section~\ref{sec:S9-partition}).

\subsection{Test suite}

All modules are covered by a test suite (\texttt{code/tests/run\_tests.py}) that includes the checks of this section and the regression test of the grid. The checks of the structural results are quoted in Section~\ref{sec:S2}.
{}\section{Semidefinite-program brackets for the general own-bit optimum}
\label{sec:S6}

\subsection{Formulation}

Let the receiver $B_r$ know the bits $K_r$ and let $P_{\boldsymbol\kappa}$ project on outcome $\boldsymbol\kappa$. Writing $H_r^{\rm can}=\sum_\alpha O_\alpha\otimes\sigma^\alpha$ with $O_\alpha$ acting on the $A$ neighbors, and $\tau^{\boldsymbol\kappa}_\alpha=\operatorname{Tr}_{\neg B_r}[(O_\alpha\otimes\mathbb{I})P_{\boldsymbol\kappa}\rho P_{\boldsymbol\kappa}]$, the value of a CPTP map with Choi operator $J^{\boldsymbol\kappa}$ (input first, output second) is
\begin{equation}
v_{\boldsymbol\kappa}=\operatorname{Tr}\big[J^{\boldsymbol\kappa}M_{\boldsymbol\kappa}\big],\qquad
M_{\boldsymbol\kappa}=\sum_\alpha\big(\tau^{\boldsymbol\kappa}_\alpha\big)^{\rm T}\otimes\sigma^\alpha,\qquad
J^{\boldsymbol\kappa}\succeq0,\quad\operatorname{Tr}_{\rm out}J^{\boldsymbol\kappa}=\mathbb{I}_{\rm in} .
\label{eq:si-sdp-primal}
\end{equation}
The optimization splits over $\boldsymbol\kappa$ and is a semidefinite program (SDP) with four real degrees of freedom in the dual:
\begin{equation}
v^{\rm dual}_{\boldsymbol\kappa}=\min_{\mathbf y\in\mathbb R^3}2\lambda_{\max}\big(M_{\boldsymbol\kappa}-(\mathbf y\cdot\boldsymbol\sigma)\otimes\mathbb{I}\big) .
\label{eq:si-sdp-dual}
\end{equation}
Any $\mathbf y$ gives a rigorous upper bound, by weak duality; strong duality holds because the completely depolarizing channel is strictly feasible (Slater). A lower bound comes from an explicit channel with four Kraus operators (an isometry from the QR decomposition of an $8\times2$ matrix), seeded with the identity, the best SU(2) unitary and the measure-and-prepare channel, and improved with L-BFGS-B. We report the bracket $[\text{primal},\text{dual}]$ of $\sum_{\boldsymbol\kappa}v_{\boldsymbol\kappa}-\braket{H_r^{\rm can}}_\rho$. We use no general SDP package.

\subsection{Results}

\begin{figure}[!htbp]
\centering
\includegraphics[width=\textwidth]{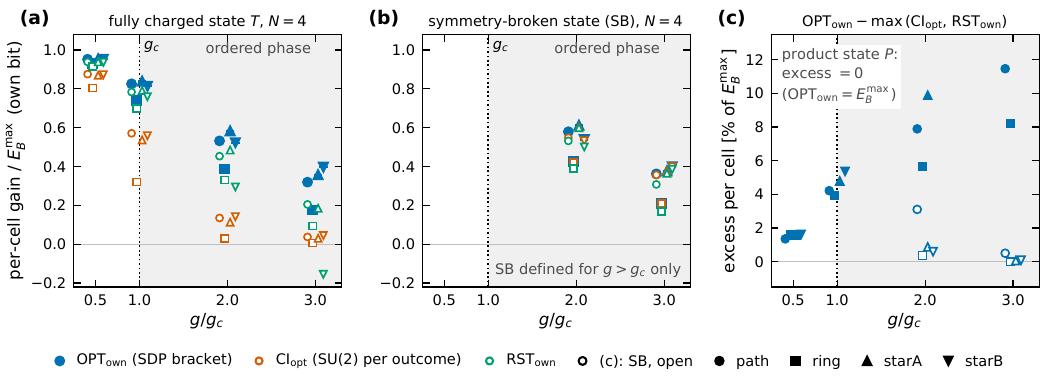}
\caption{\textbf{General own-bit optimum OPT$_{\rm own}$ from semidefinite programming} ($N=4$, $h=k=1$, four
topologies; marker = topology).
(a) Fully charged eigenstate $T$ (unique for $g\le g_c$, exact cat eigenstate above): per-cell OPT$_{\rm own}$
(filled blue; [primal, dual] brackets drawn as error bars, all narrower than \ensuremath{8.5\times10^{-8}}\,$h$), the optimal
outcome-dependent rotation CI$_{\rm opt}$ (open vermillion) and RST$_{\rm own}$ (open green), in units of
$E_B^{\max}$, at $g/g_c=0.5$, 1, 2 and 3.
(b) The same for the finite-$N$ SB state ($g>g_c$ only); at $N=4$ it is not an eigenstate (energy deficit up to
\ensuremath{0.038}\,$h$).
(c) Excess of the general completely positive optimum over the better of the two simple own-bit protocols,
OPT$_{\rm own}-\max({\rm CI}_{\rm opt},{\rm RST}_{\rm own})$, per cell in \% of $E_B^{\max}$: $T$ (filled)
\ensuremath{1.35}--\ensuremath{1.62}\,\% at $g_c/2$ and \ensuremath{3.93}--\ensuremath{5.37}\,\%
at $g_c$; SB (open) at most \ensuremath{3.10}\,\%. In $P$ the excess vanishes: OPT$_{\rm own}=E_B^{\max}$
(\ensuremath{0.1147476}\,$h$) for every topology and $g$. The same solver confirms Proposition~3 (RST$_{\rm nbr}$ equals the
dual bound of the neighbor-bit optimum to \ifmmode\mbox{machine precision (\ensuremath{<10^{-13}})}\else machine precision (\ensuremath{<10^{-13}})\fi\ for \ensuremath{160}\ receivers) and Theorem~1 (dual bound over all
$\mu$-independent maps: \ensuremath{0}\ in \ensuremath{64}\ cases).}
\label{fig:S7_sdp}\label{fig:S7}
\end{figure}

For the own bit, the maps on the receiver are a strict superset of rotations and of the measure-and-prepare map that prepares the top eigenvector of the conditional mean field. All brackets are narrower than \ensuremath{8.5\times10^{-8}}\,$h$ (Figure~\ref{fig:S7}). Table~\ref{tab:S3} lists the midpoints per cell at $N=4$, $h=k=1$. In $P$ the optimum is the single-cell value for every topology and $g$: ${\rm OPT_{own}}=E_B^{\max}=\ensuremath{0.1147476}\,h$, because the unobserved bits are uncorrelated with the receiver and the bond terms average to zero.

\begin{table}[h]
\centering
\caption{General own-bit optimum OPT$_{\rm own}$ per cell (SDP bracket midpoint, units of $h$), $N=4$, $h=k=1$. For $g>g_c$ both the exact cat eigenstate and the finite-$N$ SB state are listed; at $N=4$ the SB state is not an eigenstate (deficit \ensuremath{0.038}\,$h$ at $2g_c$).}
\label{tab:S3}
\begin{tabular}{lllllll}
\toprule
Topology & $g_c/2$ & $g_c$ & $2g_c$ (cat) & $2g_c$ (SB) & $3g_c$ (cat) & $3g_c$ (SB)\\
\midrule
Path & \ensuremath{0.109239} & \ensuremath{0.0947335} & \ensuremath{0.0610324} & \ensuremath{0.0664277} & \ensuremath{0.0366347} & \ensuremath{0.0415285}\\
Ring & \ensuremath{0.106645} & \ensuremath{0.0846501} & \ensuremath{0.0444306} & \ensuremath{0.0487190} & \ensuremath{0.0201688} & \ensuremath{0.0240554}\\
StarA & \ensuremath{0.109531} & \ensuremath{0.0963225} & \ensuremath{0.0669362} & \ensuremath{0.0703304} & \ensuremath{0.0410791} & \ensuremath{0.0432701}\\
StarB & \ensuremath{0.109285} & \ensuremath{0.0932714} & \ensuremath{0.0599172} & \ensuremath{0.0617484} & \ensuremath{0.0455297} & \ensuremath{0.0457845}\\
\bottomrule
\end{tabular}
\end{table}

The general map adds little over the better of the two simple own-bit protocols: on the fully charged eigenstate the excess ${\rm OPT_{own}}-\max({\rm CI_{opt}},{\rm RST_{own}})$ per cell is \ensuremath{1.35}--\ensuremath{1.62}\,\% of $E_B^{\max}$ at $g_c/2$ and \ensuremath{3.93}--\ensuremath{5.37}\,\% at $g_c$. On the SB state it is at most \ensuremath{3.10}\,\%.

The same solver confirms two structural results. Given the neighbor bits, the dual bound equals RST$_{\rm nbr}$ to \ifmmode\mbox{machine precision (\ensuremath{<10^{-13}})}\else machine precision (\ensuremath{<10^{-13}})\fi\ for \ensuremath{160}\ receivers, as Proposition~3 states; with no bits, the dual bound over all outcome-independent maps on the receivers is \ensuremath{0}\ in \ensuremath{64}\ cases, as Theorem~1 states. The finite-$N$ SB state, which is not an eigenstate, shows a small no-communication gain of up to \ensuremath{2.6\times10^{-5}}\,$h$; Theorem~1 does not apply to it (see the caveat of Section~\ref{sec:S4}).

{}

\begin{figure}[!htbp]
\centering
\includegraphics[width=\textwidth]{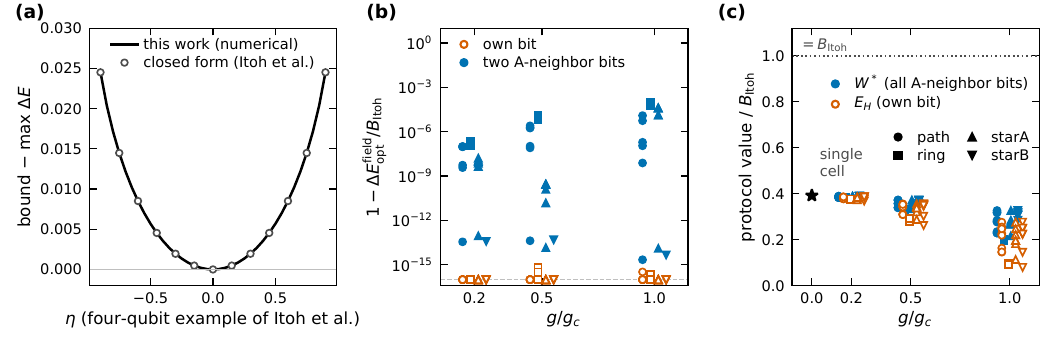}
\caption{\textbf{The feedback bound of Itoh, Masaki and Matsueda \cite{Itoh2026} evaluated on the fully charged
network} ($h=k=1$; $g/g_c=0.2$, 0.5, 1, where the state is unique; $N\le4$; four topologies).
(a) Validation on their four-qubit example: bound minus the largest energy gain reachable by feedback, $\max\Delta E$, versus $\eta$, from our
implementation (line) and from the closed forms of their Supplemental Material (circles).
(b) The bound $B_{\rm Itoh}$ applies to unitary feedback and a fixed local Hamiltonian; here it is applied to the
only term of $H_r^{\rm can}$ local to the receiver, the field term $-hZ_B$ (mirror $H\to-H$). Shown is
$1-\Delta E^{\rm field}_{\rm opt}/B_{\rm Itoh}$ for the own bit (open) and two $A$-neighbor bits (filled);
values below $10^{-16}$ are drawn on the dashed floor. The own-bit optimum saturates the bound to
\ifmmode\mbox{machine precision (\ensuremath{<10^{-13}})}\else machine precision (\ensuremath{<10^{-13}})\fi; with two neighbor bits the ratio is at least \ensuremath{0.99990}\ (\ensuremath{9/60}\ rows
tight to $10^{-12}$). No row violates the bound (\ensuremath{0}\ of \ensuremath{163}).
(c) Protocol values on $H_r^{\rm can}$ relative to the field-term bound for the same measured bits: the exact
neighbor-bit optimum $W^*=$\,RST$_{\rm nbr}$ (filled; \ensuremath{0.196}--\ensuremath{0.388}) and $E_H$ (open);
star: isolated cell, $E_H/B_{\rm Itoh}=\ensuremath{0.392}$. The bound does not constrain $W^*$ as stated ($W^*$ is
reached by a completely positive measure-and-prepare map on a Hamiltonian that contains the measured couplings);
the panel compares magnitudes only.}
\label{fig:S8_itoh}\label{fig:S8}
\end{figure}

Figure~\ref{fig:S8} is discussed in Section~\ref{sec:S11}; it is placed here to keep the figure numbering in document order.

{}
{}\section{Hub revisits}
\label{sec:S7}

Sequential schedules can visit the hub of a star repeatedly, one leaf bit at a time. By Lemma~1 (Section~\ref{sec:S2}) the outcome-averaged result of such a schedule depends only on the bits used and on the composed map, so that a sequence cannot exceed the optimum of one feed-forward step with the same bits.

\begin{figure}[!htbp]
\centering
\includegraphics[width=\textwidth]{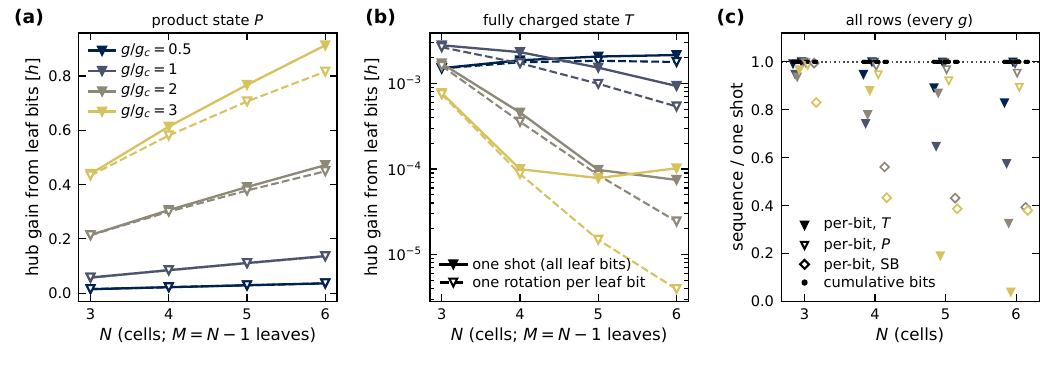}
\caption{\textbf{Sequential hub revisits on starB versus one feed-forward step} ($h=k=1$, $N=3$--6 with
$M=N-1$ leaves, $g/g_c=0.5$, 1, 2, 3; SU(2) feedback).
(a) Product state $P$ and (b) fully charged state $T$: gain of the hub $B_0$ from the leaf bits applied in one
outcome-dependent rotation (filled, solid) or as a sequence of rotations, one per leaf bit, each conditioned on its
own bit only (open, dashed).
(c) Ratio of sequence to one shot for every row: per-bit sequences ($T$ filled, $P$ open, SB diamonds) never
exceed the one-shot value; sequences in which each rotation may use all bits received so far (black dots)
reproduce it, as Lemma~1 states. No sequence exceeds the one-shot value: \ensuremath{32/32}\ rows ($T$ and $P$) and
\ensuremath{8/8}\ rows (SB), largest excess \ifmmode\mbox{machine precision (\ensuremath{<10^{-13}})}\else machine precision (\ensuremath{<10^{-13}})\fi. The SB rows ($g>g_c$) carry the finite-$N$ caveat of
Figure~\ref{fig:S7_sdp}.}
\label{fig:S9_hub}\label{fig:S9}
\end{figure}

We verify this for the hub $B_0$ of starB with $M=N-1$ leaves, $N=3$--6, $g/g_c=0.5$, 1, 2 and 3, $h=k=1$. Two kinds of sequences are compared with one outcome-dependent SU(2) rotation conditioned on all leaf bits (Figure~\ref{fig:S9}):
\begin{itemize}
\item[(i)] \textit{Per-bit sequences.} Each rotation uses only its own bit. In the $xz$ plane the angles add, $\varphi(\mathbf s)=\sum_j\varphi_j(s_j)$, so a sequence is the one-shot rotation restricted to angles that are additive in the bits. It stays at or below the one-shot value.
\item[(ii)] \textit{Adaptive sequences.} Each rotation may use all bits received so far. The last rotation can then implement any correction, and the sequence reproduces the one-shot value.
\end{itemize}
No sequence exceeds the one-shot value: this holds in \ensuremath{32/32}\ rows ($T$ and $P$) and in \ensuremath{8/8}\ rows (SB), with largest excess \ifmmode\mbox{machine precision (\ensuremath{<10^{-13}})}\else machine precision (\ensuremath{<10^{-13}})\fi. The SB rows, $g>g_c$, carry the finite-$N$ caveat of Section~\ref{sec:S4}. Thus a revisit is not a new resource. Differences between a revisit and a single step that appear in one measurement record are properties of that record (Section~6 of the main text).

{}
{}\section{Dependence on $(h,k)$ and robustness of rankings}
\label{sec:S8}

\subsection{Bulk values at three couplings}

Table~\ref{tab:S4} lists bulk feedback values in units of $E_B^{\max}(h,k)$ for the three couplings used throughout, with the values \ensuremath{0.114748}\,$h$, \ensuremath{0.0725728}\,$h$ and \ensuremath{0.0981833}\,$h$ and with critical points $g_c=\ensuremath{0.5}\,h$, \ensuremath{1}\,$h$ and \ensuremath{0.25}\,$h$ at $(h,k)=(1,1)$, $(1,0.5)$ and $(1,2)$, respectively. For $g\le g_c$ the state is unique, and all entries are values of the fully charged state.

\begin{table}[h]
\centering
\caption{Bulk values for $g\le g_c$ and the parity-even values at $2g_c$, in \% of $E_B^{\max}(h,k)$.}
\label{tab:S4}
\begin{tabular}{lllllllll}
\toprule
& \multicolumn{2}{c}{$g_c/2$} & \multicolumn{4}{c}{$g_c$} & \multicolumn{2}{c}{$2g_c$ (parity even)}\\
$(h,k)$ & $E_H$ & RST$_{\rm nbr}$ & $E_H$ & NET$_u$ & RST$_{\rm own}$ & RST$_{\rm nbr}$ & $E_H$ & RST$_{\rm nbr}$\\
\midrule
$(1,1)$ & \ensuremath{82.98} & \ensuremath{94.06} & \ensuremath{29.95} & \ensuremath{47.92} & \ensuremath{71.56} & \ensuremath{77.75} & \ensuremath{1.99} & \ensuremath{44.08}\\
$(1,0.5)$ & \ensuremath{71.62} & \ensuremath{79.38} & \ensuremath{16.19} & \ensuremath{18.20} & \ensuremath{-101.07} & \ensuremath{58.08} & \ensuremath{0.34} & \ensuremath{69.70}\\
$(1,2)$ & \ensuremath{86.09} & \ensuremath{98.51} & \ensuremath{37.00} & \ensuremath{62.89} & \ensuremath{93.21} & \ensuremath{93.48} & \ensuremath{4.50} & \ensuremath{79.27}\\
\bottomrule
\end{tabular}
\end{table}

\textit{What is universal.} At $g_c$ the dissipative neighbor-bit value RST$_{\rm nbr}$ far exceeds the coherent value $E_H={\rm CI_{opt}}$ for all three couplings. This is the statement that is robust across $(h,k)$.

\textit{What is not universal.}
\begin{itemize}
\item[(i)] The own-bit measure-and-prepare value RST$_{\rm own}$ is negative at $(1,0.5)$ for $g/g_c>\ensuremath{0.573}$ (\ensuremath{-101.07}\,\% at $g_c$, \ensuremath{-135.24}\,\% on the cat state at $2g_c$), i.e., worse than no feedback. Equation~\eqref{eq:si-RST-K} shows why: the reset erases correlations with unobserved neighbors, and at this coupling these carry a large part of $\braket{H_r^{\rm can}}$.
\item[(ii)] In the ordered phase, recovery of the dissipative value by the outcome-dependent rotation on the SB state holds at $(1,1)$ and $(1,2)$ only: the ratio ${\rm CI_{opt}(SB)}/{\rm RST_{nbr}}$ at $2g_c$ is \ensuremath{0.954}, \ensuremath{0.978}\ and \ensuremath{0.068}\ at $(1,1)$, $(1,2)$ and $(1,0.5)$. The neighbor-bit rotation on the SB state stays close at all three (\ensuremath{0.991}, \ensuremath{0.990}, \ensuremath{0.991}). Table~\ref{tab:S5} gives both states.
\item[(iii)] The location of the largest gap $\Gamma_{\rm nbr}={\rm RST_{nbr}}-{\rm CI_{opt}}$ depends on the state and the coupling. On the unique/SB branch it is largest at $g_c$ for $(1,1)$ (\ensuremath{47.80}\,\%) and $(1,2)$ (\ensuremath{56.48}\,\%). On the cat branch the maximum lies inside the ordered phase, \ensuremath{56.87}\,\% at $\ensuremath{1.218}\,g_c$ for $(1,1)$ and \ensuremath{76.48}\,\% at $\ensuremath{1.601}\,g_c$ for $(1,2)$. For $(1,0.5)$ it lies deep in the ordered phase, \ensuremath{77.80}\,\% at $\ensuremath{3.3}\,g_c$ (cat) and \ensuremath{77.33}\,\% at $\ensuremath{3.5}\,g_c$ (SB).
\item[(iv)] The entanglement pattern is also not universal. At $g_c$ and $h=k=1$ the bond pair is unentangled (Wootters function $\ensuremath{-7.04\times10^{-4}}<0$ \cite{Wootters1998}), with onset at $g=\ensuremath{0.5018}\,h$, i.e., $\ensuremath{1.004}\,g_c$. This coincidence does not persist: at $(1,0.5)$ the onset lies at $\ensuremath{0.201}\,g_c$, and the pair is entangled at $g_c$ (Wootters function \ensuremath{+0.195}). The bond-concurrence onset is not a marker of the transition.
\end{itemize}

\begin{table}[h]
\centering
\caption{Ordered phase, $g=2g_c$: both states, bulk, in \% of $E_B^{\max}(h,k)$. On the cat state CI$_{\rm opt}=E_H$ by parity (Section~\ref{sec:S2}).}
\label{tab:S5}
\begin{tabular}{lllll}
\toprule
$(h,k)$ & CI$_{\rm opt}$ (cat) & CI$_{\rm opt}$ (SB) & NET$_u$ (cat) & NET$_u$ (SB)\\
\midrule
$(1,1)$ & \ensuremath{1.99} & \ensuremath{42.06} & \ensuremath{11.16} & \ensuremath{43.67}\\
$(1,0.5)$ & \ensuremath{0.34} & \ensuremath{4.72} & \ensuremath{17.64} & \ensuremath{69.06}\\
$(1,2)$ & \ensuremath{4.50} & \ensuremath{77.54} & \ensuremath{35.53} & \ensuremath{78.46}\\
\bottomrule
\end{tabular}
\end{table}

\textit{Logarithmic singularity.} The analytic coefficient $b$ in ${\rm d}E_H/{\rm d}g=b\ln|g-g_c|+O(1)$ is \ensuremath{0.0887}\ at $(1,1)$, \ensuremath{0.0185}\ at $(1,0.5)$ and \ensuremath{0.1596}\ at $(1,2)$ (units of $h$ per unit $g$; no fit). It is not universal: the reduced coefficient $bg_c/E_B^{\max}$ equals \ensuremath{0.386}\ at $(1,1)$.

\subsection{Finite networks}

\begin{figure}[!htbp]
\centering
\includegraphics[width=\textwidth]{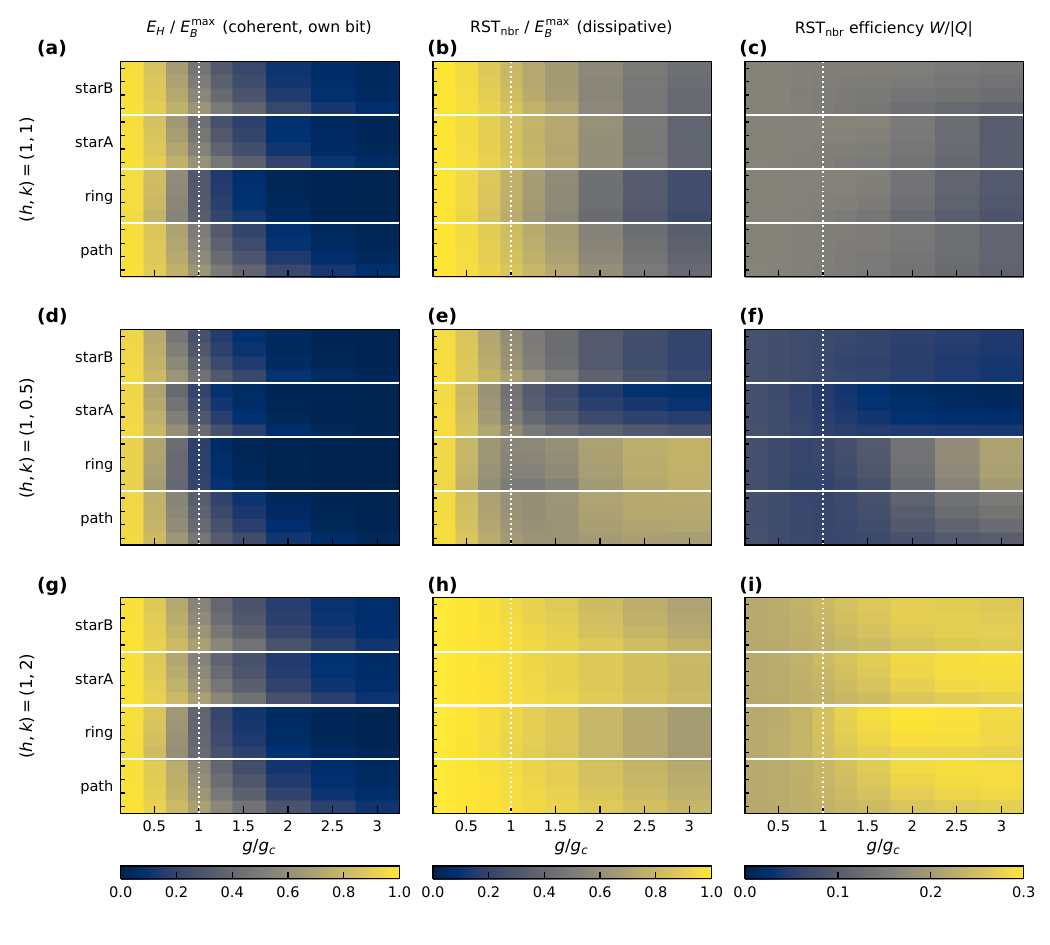}
\caption{\textbf{Finite networks for three couplings $(h,k)$} (ED, $N=3$--\ensuremath{6}, four topologies; fully
charged eigenstate, exact cat eigenstate for $g>g_c$). Rows: $(h,k)=(1,1)$, $(1,0.5)$ and $(1,2)$. Columns:
per-cell $E_H$ and RST$_{\rm nbr}$ in units of $E_B^{\max}(h,k)$, and the RST$_{\rm nbr}$ efficiency $W/|Q|$
($|Q|$: meter energy of measuring every $A$ qubit). Within each topology block the rows are $N=3$, 4, 5, 6 from
bottom to top; dotted white line: $g_c$. The three quantities are parity even. At $g_c$ and $N=6$ the coherent
value stays below the dissipative one for every topology and all three couplings (\ensuremath{12/12}), e.g.,
ring at $(1,0.5)$: $E_H=\ensuremath{0.170}$ against RST$_{\rm nbr}=\ensuremath{0.559}$. Topology orders
are not universal: \ensuremath{437/736}\ of the order comparisons differ from $(1,1)$, and the ring is last per cell
for RST$_{\rm nbr}$ in \ensuremath{36/36}\ cases at $(1,1)$, \ensuremath{12/36}\ at $(1,0.5)$ and \ensuremath{36/36}\ at
$(1,2)$.}
\label{fig:S10_hk}\label{fig:S10}
\end{figure}

Figure~\ref{fig:S10} maps per-cell $E_H$, RST$_{\rm nbr}$ and the efficiency $W/|Q|$ over $N=3$--\ensuremath{6}, $g$ and the four topologies, for the three couplings ($|Q|$: meter energy for measuring every $A$ qubit). All three quantities are parity even. At $g_c$ and $N=6$, $E_H<{\rm RST_{nbr}}$ holds for every topology and all three couplings (\ensuremath{12/12}); for example, the ring at $(1,0.5)$ has $E_H=\ensuremath{0.170}$ against ${\rm RST_{nbr}}=\ensuremath{0.559}$, in units of $E_B^{\max}$.

{}

\subsection{Topology rankings}

Rankings are not robust, and we state their scope explicitly. Over $N=3$--6, $T$ and SB, four quantities, per cell and per bond, \ensuremath{437/736}\ of the order comparisons differ from those at $(1,1)$. The best RST$_{\rm nbr}$ topology per cell differs from $(1,1)$ in \ensuremath{16/16}\ cases for $g\le g_c$ and in \ensuremath{20/20}\ cases for $g>g_c$ at $(1,0.5)$, and in \ensuremath{4/16}\ and \ensuremath{6/20}\ cases at $(1,2)$. Rankings at fixed coupling also change with $N$: at $h=k=1$ and $2g_c$, the per-cell $E_H$ order is \ifmmode\mbox{starB \ensuremath{>} path \ensuremath{>} starA \ensuremath{>} ring}\else starB \ensuremath{>} path \ensuremath{>} starA \ensuremath{>} ring\fi\ at $N=5$ and \ifmmode\mbox{starB \ensuremath{>} starA \ensuremath{>} path \ensuremath{>} ring}\else starB \ensuremath{>} starA \ensuremath{>} path \ensuremath{>} ring\fi\ at $N=6$.

The one pattern that survives at $(1,1)$ and $(1,2)$ is that the ring, the graph with the most bonds, has the smallest neighbor-bit value. At $h=k=1$, $N=3$--8, it is last for RST$_{\rm nbr}$ in \ensuremath{30/30}\ cases per cell and in \ensuremath{30/30}\ per bond, but only in \ensuremath{10/30}\ with the loss-per-bond normalization (\ensuremath{4/12}\ for $g\le g_c$). For $N=3$--6 it is last per cell in \ensuremath{36/36}\ cases at $(1,1)$ and \ensuremath{36/36}\ at $(1,2)$, but in only \ensuremath{12/36}\ at $(1,0.5)$. Any statement about topology must therefore name the normalization, the coupling and the range of $N$.
{}\section{Energy partition analysis}
\label{sec:S9}
\label{sec:S9-partition}

Per-cell energies in a coupled network depend on how the bond energy is assigned to the cells. A simple choice gives one half of every bond to each adjacent cell. Unlike the canonical local energy, this half-bond energy is not protected by Theorem~1. This section quantifies the difference.

\textit{Gauge.} With a fixed total $H$, a constant can be moved between terms: $H_A\to H_A-c$, $H_B\to H_B+c$. Then $\braket{H_B}_{\rm final}$ shifts by $c$ and ``exceeds the fully charged local energy'' changes meaning, whereas $\Delta\braket{H_B}$ does not. For the single cell at $h=k=1$, $\braket{H_B}$ after feedback equals \ensuremath{0.114748}\,$h$ ($c=0$), \ensuremath{0.064748}\,$h$ ($c=-0.05$), \ensuremath{-0.085252}\,$h$ ($c=-0.2$) and \ensuremath{0.414748}\,$h$ ($c=0.3$), while $\Delta\braket{H_B}=\ensuremath{0.114748}\,h$ throughout.

\textit{Definition.} The canonical local energy of Equation~\eqref{eq:si-Hcan} removes this freedom: it needs no split of $H$ into cell energies and bonds, and it is invariant under $H\to H+c$. We define
\begin{equation}
\Delta_B=\operatorname{Tr}[H_B^{\rm can}\rho_f]-\operatorname{Tr}[H_B^{\rm can}\rho_{\rm top}],\qquad
\epsilon_B=\frac{\Delta_B}{\lambda_{\max}(H_B^{\rm can})-\operatorname{Tr}[H_B^{\rm can}\rho_{\rm top}]}\in(-\infty,1] ,
\label{eq:si-DeltaB}
\end{equation}
and a receiver is supercharged when $\Delta_B>0$. Theorem~1 gives $\Delta_B\le0$ for every operation of the receiver without the record, so $\Delta_B>0$ certifies that classical communication was used. It does not certify entanglement. Supercharging is local: the total energy still obeys $\operatorname{Tr}[H\rho_f]\le\lambda_{\max}$.

\textit{Why full weight matters.} Two partial weights fail. (i) If half of the coupling is assigned to the receiver in the cell, the Hotta family gives $\Delta\braket{-hZ_B-kX_AX_B}=-\xi(1-\cos2\varphi)\le0$ for every $\varphi$, and no feedback can raise this energy (numerically, the maximum is zero to \ifmmode\mbox{machine precision (\ensuremath{<10^{-13}})}\else machine precision (\ensuremath{<10^{-13}})\fi\ for the family and to \ifmmode\mbox{machine precision (\ensuremath{<10^{-13}})}\else machine precision (\ensuremath{<10^{-13}})\fi\ for the branch-wise optimum): in each branch the receiver's state already maximizes $-hZ_B-ksX_B$. (ii) With the field term alone, a reset of the receiver without any communication raises the energy by $h-h^2/\xi$ (\ensuremath{0.292893}\,$h$ at $h=k=1$). Hence neither weight gives a meaningful signature; only $H_B^{\rm can}$ does.

\textit{Half-bond change for two cells.} In the two-cell bond protocol ($A_1$ measured, $B_0$ rotated), the computed values agree with the reference values of an independent analytic audit of the two-cell problem (at $g=0.1$, 0.3 and 1, for $T$ and $P$) to \ensuremath{3.4\times10^{-8}}\,$h$ for $\Delta_B$ and \ensuremath{4.2\times10^{-5}}\,$h$ for the half-bond quantity. From $T$ the half-bond change of cell 0 is negative while $\Delta_B>0$ at every scanned $g$ (\ensuremath{60/60}; Figure~\ref{fig:S15}a). For $P$, the half-bond change has the closed form $(E_B^{\rm opt})^2/\sqrt{\xi'^2+\eta^2}$ with $\eta=2gh/\xi$ and $\xi'=2\kappa_0$ (agreement \ifmmode\mbox{machine precision (\ensuremath{<10^{-13}})}\else machine precision (\ensuremath{<10^{-13}})\fi). It is not stationary at $\varphi_\uparrow$: the slope with respect to $\varphi$ lies between \ensuremath{-0.671}\ and \ensuremath{-0.0707}\ for $P$ and between \ensuremath{-0.489}\ and \ensuremath{-0.0703}\ for $T$ (units of $h$ per rad). It must therefore be evaluated at the analytic angle.

\textit{Networks.} For $N=4$, four topologies and $g=g_c/2$, $g_c$ and $2g_c$, a positive canonical gain with a negative half-bond share occurs for $T$, $P$ and SB alike (Figure~\ref{fig:S15}b): CI$_{\rm opt}$ in \ensuremath{48/48}, \ensuremath{48/48}\ and \ensuremath{4/16}\ of the cases, NET$_u$ in \ensuremath{48/48}, \ensuremath{47/48}\ and \ensuremath{4/16}, and RST$_{\rm nbr}$ in \ensuremath{44/48}, \ensuremath{47/48}\ and \ensuremath{4/16}. It is a property of the partition, not of the state. Both partitions satisfy the same sum rules to \ifmmode\mbox{machine precision (\ensuremath{<10^{-13}})}\else machine precision (\ensuremath{<10^{-13}})\fi. As an example, for the path with $N=4$, $g=2g_c$, exact cat eigenstate and NET$_u$, cell 0 changes by \ensuremath{-0.5136}\,$h$ in the canonical partition and by \ensuremath{-0.4840}\,$h$ in the half-bond partition (Figure~\ref{fig:S15}c).
{}\section{Certification: witness, noise, shots and circuits}
\label{sec:S10}

All noisy results of this section are simulations, with exact noise models or with the Qiskit Aer simulator and fake-backend noise models \cite{Qiskit2024}. None are data from quantum hardware.

\subsection{Witness and its soundness}

For a receiver register $R$, let $H_{\rm rest}=H-H_R^{\rm can}$ be the part of $H$ without receiver qubits. The witness is
\begin{equation}
W=\braket{H_R^{\rm can}}_f+\braket{H_{\rm rest}}_i-\lambda_{\max} ,
\label{eq:si-witness}
\end{equation}
where $i$ and $f$ denote the state before Alice's measurement and the state after the feedback. From the fully charged state, $\braket{H_R^{\rm can}}_i+\braket{H_{\rm rest}}_i=\lambda_{\max}$, so that $W$ equals the feedback work of Equation~\eqref{eq:si-additive}. The term $\braket{H_{\rm rest}}_i$ contains $-h\braket{Z_A}$, which requires a separate reference circuit.

\textbf{Proposition (soundness).} For every initial state $\rho_0$ and every CPTP map $\Lambda_R$ on the receivers that does not use the record, $W\le0$.

\textit{Proof.} The final state is $\Lambda_R(\mathcal D_S(\rho_0))$. By (F1), $\operatorname{Tr}[H_R^{\rm can}\Lambda_R\mathcal D_S(\rho_0)]=\operatorname{Tr}[H_R^{\rm can}\Lambda_R(\rho_0)]$. Since $H_{\rm rest}$ does not act on $R$ and $\Lambda_R$ is trace preserving, $\operatorname{Tr}[H_{\rm rest}\rho_0]=\operatorname{Tr}[H_{\rm rest}\Lambda_R(\rho_0)]$. Hence $W=\operatorname{Tr}[H\Lambda_R(\rho_0)]-\lambda_{\max}\le0$. \hfill$\square$

The witness does not refer to the prepared state, so a preparation error can only lower it. Its positivity certifies that the record was used, not entanglement, and the following assumptions must hold:
\begin{itemize}
\item[(a)] The measurement axis of Alice is exactly $X$. For an axis tilted by $\delta$ the no-record value stays $\le0$ for every scanned $\delta$ up to \ensuremath{0.5}\ rad (SDP bound on the top state and numerical worst case over states; \ensuremath{0}\ positive values on the grid).
\item[(b)] There is no record-dependent physical back-action on the receiver, such as measurement-induced Stark shifts or $ZZ$ crosstalk.
\item[(c)] No error acts on Alice's qubit between her measurement and the final re-read, up to a computed margin. If her qubit decays with probability $\gamma$ before the re-read, $X_A\to(1-\gamma)X_A+\gamma$ in every coupling to a receiver, and the exact record-independent maximum of $W$ is $\lambda_{\max}(H_\gamma)-\lambda_{\max}(H)$, with $H_\gamma$ the resulting effective Hamiltonian. In the single cell it stays negative for $\gamma<\ensuremath{2/3}$ (slope \ensuremath{-\sqrt{2}}\ in units of $h$ per unit $\gamma$); in the two-cell path the limit is \ensuremath{0.557}\ at $g_c/2$ and \ensuremath{0.462}\ at $g_c$.
\item[(d)] Readout mitigation is unbiased.
\item[(e)] Record errors only degrade the feedback: $\eta\to(1-2\varepsilon)\eta$ in Lemma~2.
\item[(f)] The same $\rho_0$ is prepared in the $Z$, $X$ and reference circuits, i.e., there is no drift.
\end{itemize}

\textit{Checks.} The ideal single cell gives $W=w-\kappa=\ensuremath{0.114748}\,h$. Over \ensuremath{300}\ random record-independent strategies (random isometry from the QR decomposition of a Gaussian matrix, not Haar distributed) the largest value is \ensuremath{-0.726}\,$h$ and the median \ensuremath{-2.92}\,$h$; positive values occur in \ensuremath{0/300}\ cases. The product state certifies nothing at large coupling, because the witness compares with $\lambda_{\max}$ of the coupled network: on the path with $N=200$, $W_P\le0$ above $g=\ensuremath{0.474}\,h$ for own-bit Hotta gains and above $g=\ensuremath{0.495}\,h$ for the exact optimum given neighbor bits.

\subsection{Single-cell noise thresholds}

\textit{Global depolarizing noise.} For $\rho\to(1-p)\rho+p\mathbb{I}/4$ on the cell before the protocol, $\braket{H_B^{\rm can}}_f\to(1-p)w$ and $-h\braket{Z_A}\to(1-p)h^2/\xi$, whereas the constant $-2\xi$ stays. With $2\xi-h^2/\xi=\kappa$ this gives $W(p)=(1-p)(w+h^2/\xi)-2\xi$ and
\begin{equation}
p^*=\frac{w-\kappa}{w+h^2/\xi},
\label{eq:si-pstar}
\end{equation}
which equals \ensuremath{0.03899}\ at $h=k=1$. Numerically, the thresholds at $h=k=1$ are \ensuremath{0.02848}\ for local depolarizing noise, \ensuremath{0.05271}\ for dephasing and \ensuremath{0.02077}\ for amplitude damping. For a state $\rho\propto e^{\beta H}$ (negative temperature with respect to $H$) $W$ turns positive only at large $\beta$, i.e., at a high population of the top state (threshold and population: data archive, \texttt{data/fig7\_witness\_cell.json}, entry \texttt{negT}).

\begin{figure}[!htbp]
\centering
\includegraphics[width=\textwidth]{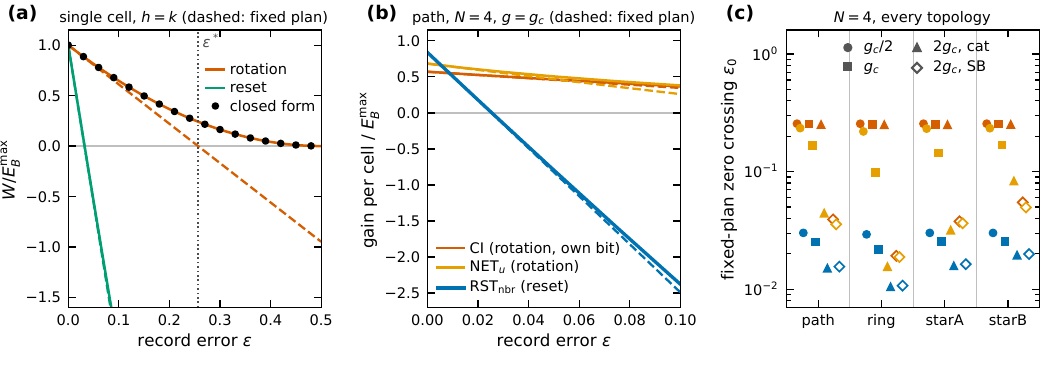}
\caption{\textbf{Robustness to errors of the classical record} (each transmitted bit flipped with probability
$\varepsilon$; exact numerics).
(a) Single cell ($h=k$): $W/E_B^{\max}$ versus $\varepsilon$ for the rotation (vermillion) and the conditional
reset (green), with the plan fixed at its $\varepsilon=0$ value (dashed) or re-optimized for the known $\varepsilon$
(solid). The fixed rotation reaches $W=0$ at $\varepsilon^*=\ensuremath{0.2566}$; the re-optimized rotation follows
its closed form (dots, agreement to \ifmmode\mbox{machine precision (\ensuremath{<10^{-13}})}\else machine precision (\ensuremath{<10^{-13}})\fi) and stays positive for every $\varepsilon<1/2$. At
$\varepsilon=0.02$: rotation \ensuremath{0.106}\,$h$ (fixed) and \ensuremath{0.106}\,$h$
(re-optimized), reset \ensuremath{0.0432}\,$h$ and \ensuremath{0.0435}\,$h$. The reset curves
continue below the frame.
(b) Path, $N=4$, $g=g_c$: per-cell gain of CI (rotation, own bit), NET$_u$ (rotation) and RST$_{\rm nbr}$
(reset) versus $\varepsilon$ (small-$\varepsilon$ window); dashed: fixed plan, solid: re-optimized.
(c) Record error at which the fixed plan gives $W=0$ (linear interpolation between computed $\varepsilon$), $N=4$,
four topologies, at $g_c/2$, $g_c$, $2g_c$ (cat) and $2g_c$ (SB, open; finite-$N$ caveat of
Figure~\ref{fig:S7_sdp}); colors as in (b). Dissipative feedback
is the most sensitive to record errors.}
\label{fig:S11_recorderror}\label{fig:S11}
\end{figure}

\textit{Record errors.} If each transmitted bit is flipped with probability $\varepsilon$, then $\eta\to(1-2\varepsilon)\eta$ in Equation~\eqref{eq:si-lemma2}. The rotation with the fixed angle $\varphi_\uparrow$ reaches $W=0$ when $1-2\varepsilon=\tan\varphi_\uparrow/\tan2\varphi_\uparrow$, that is, at
\begin{equation}
\varepsilon^*=\frac{1}{4\cos^2\varphi_\uparrow},
\label{eq:si-epsstar}
\end{equation}
which equals \ensuremath{0.2566}\ at $h=k=1$. The re-optimized rotation gives
\begin{equation}
W(\varepsilon)=\frac12\Big[\sqrt{\xi'^2+(1-2\varepsilon)^2\eta^2}-\xi'\Big]>0\qquad\text{for every }\varepsilon<\frac12
\label{eq:si-W-eps}
\end{equation}
(agreement with the numerics \ifmmode\mbox{machine precision (\ensuremath{<10^{-13}})}\else machine precision (\ensuremath{<10^{-13}})\fi). The conditional reset is far more sensitive. Preparing the top eigenvector of the field indicated by the received bit gives $W(\varepsilon)=w-\kappa-8k^2\varepsilon/w$, and preparing the top eigenvector of the mean field given the received bit gives $W(\varepsilon)=\sqrt{h^2+4k^2(1-2\varepsilon)^2}-\kappa$. At $\varepsilon=0.02$, $h=k=1$, the rotation gives \ensuremath{0.106}\,$h$ (fixed) and \ensuremath{0.106}\,$h$ (re-optimized), and the reset \ensuremath{0.0432}\,$h$ and \ensuremath{0.0435}\,$h$ (Figure~\ref{fig:S11}a). Dissipative feedback is the most sensitive to record errors also in networks (Figure~\ref{fig:S11}b,c).

{}

\subsection{Exact noise model and error budget}

The exact density-matrix model has no shot noise and treats outcomes and readout exactly. It consists of depolarizing gate noise ($p_1$ after each single-qubit gate, $p_2$ after each CX); mid-circuit measurement of Alice in $Z$ after a Hadamard gate, with record assignment errors $m_0$, $m_1$; idling with thermal relaxation ($T_1$, $T_2$) over $t_{\rm meas}+t_{\rm ff}$ for the receivers and over $t_{\rm ff}$ for the senders; the feedback; and final readout with assignment errors $e_0$, $e_1$, inverted exactly for mitigation. The conditional reset is modeled as the measure-and-prepare map
\begin{equation}
\begin{gathered}
\rho\mapsto\sum_b\braket{b|\rho|b}\Big[(1-\epsilon_b)\ket{\beta_{\mathbf s}}\bra{\beta_{\mathbf s}}+\epsilon_b\ket{\beta_{\mathbf s}^\perp}\bra{\beta_{\mathbf s}^\perp}\Big],\\
\epsilon_0=m_0,\qquad\epsilon_1=(1-\gamma)m_1+\gamma(1-m_1),\qquad\gamma=1-e^{-t_{\rm ff}/T_1} ,
\end{gathered}
\label{eq:si-reset}
\end{equation}
with the schedule ``concurrent'' (the reset of the receiver is measured in Alice's window) or ``sequential'' (a second mid-circuit window, in which all other qubits idle for $t_{\rm meas}+t_{\rm ff}$ more). Table~\ref{tab:S6} lists the two parameter sets. These are illustrative assumptions, not device calibrations.

\begin{table}[h]
\centering
\caption{Illustrative parameter sets of the exact noise model (inputs, not calibrations of any device).}
\label{tab:S6}
\begin{tabular}{lllllllll}
\toprule
Set & $p_1$ & $p_2$ & $e_0$, $e_1$ & $m_0=m_1$ & $T_1$ [$\mu$s] & $T_2$ [$\mu$s] & $t_{\rm meas}$ [$\mu$s] & $t_{\rm ff}$ [$\mu$s]\\
\midrule
Eagle-like & $3\times10^{-4}$ & 0.010 & 0.010, 0.020 & 0.015 & 220 & 150 & 1.3 & 1\\
Heron-like & $3\times10^{-4}$ & 0.004 & 0.008, 0.015 & 0.012 & 200 & 150 & 1.56 & 1\\
\bottomrule
\end{tabular}
\end{table}

For the single cell, $W$ falls linearly with the feed-forward latency: with slope \ensuremath{-0.0269}\,$h/\mu$s (zero at \ensuremath{3.73}\,$\mu$s; \ensuremath{0.0337}\,$h$ at $t_{\rm ff}=1\,\mu$s) for the Heron-like set and \ensuremath{-0.0255}\,$h/\mu$s (zero at \ensuremath{3.19}\,$\mu$s; \ensuremath{0.0239}\,$h$) for the Eagle-like set. The mid-circuit idle window dominates the budget: at $t_{\rm ff}=1\,\mu$s, idling costs the fraction \ensuremath{0.540}, gates \ensuremath{0.124}\ and the record \ensuremath{0.047}\ of $E_B^{\max}$ for the Heron-like set (all together \ensuremath{0.706}). For the Eagle-like set these are \ensuremath{0.462}, \ensuremath{0.277}, \ensuremath{0.058}\ and \ensuremath{0.791}.

\subsection{Aer simulations}

We run the witness circuits with qiskit-aer 0.17.2 and the noise models of FakeTorino, FakeBrisbane and FakeSherbrooke, as one job per circuit (see the batching artefact below) and with a noiseless cross-check of each circuit. At $t_{\rm ff}=1\,\mu$s and for the best qubit pair the mitigated values are $W=\ensuremath{0.0147}\pm\ensuremath{0.0037}$ (FakeTorino, pair \ifmmode\mbox{(92,99)}\else (92,99)\fi), $\ensuremath{0.0152}\pm\ensuremath{0.0037}$ (FakeBrisbane, pair \ifmmode\mbox{(112,126)}\else (112,126)\fi) and $\ensuremath{0.0543}\pm\ensuremath{0.0036}$ (FakeSherbrooke, pair \ifmmode\mbox{(104,103)}\else (104,103)\fi) in units of $h$, with \ensuremath{2\times10^{5}}\ shots per circuit. The corresponding raw (unmitigated) values are \ensuremath{-0.072}, \ensuremath{-0.062}\ and \ensuremath{-0.0030}\ in units of $h$. At this latency the raw $W$ is negative in \ensuremath{6/6}\ configurations, so that certification rests on readout mitigation. At $t_{\rm ff}=0$, in contrast, \ensuremath{1/6}\ configurations have raw $W>0$ (largest value \ensuremath{+0.014}\,$h$). The record-independent control stays negative in all \ensuremath{12}\ configurations (\ensuremath{-0.206}\ to \ensuremath{-0.139}\,$h$, mitigated).

The deferred-measurement circuit replaces the mid-circuit measurement and feed-forward by a controlled gate. It is an emulation, not LOCC, so that $W>0$ there certifies no classical communication. Its values, \ensuremath{0.0730}\,$\pm$\,\ensuremath{0.0036}, \ensuremath{0.0329}\,$\pm$\,\ensuremath{0.0037}\ and \ensuremath{0.0589}\,$\pm$\,\ensuremath{0.0036}\ in units of $h$ (exact Heron-like model: \ensuremath{0.0828}\,$h$), should not be read as a demonstration of the protocol.

\subsection{Shot budgets}

\begin{figure}[!htbp]
\centering
\includegraphics[width=\textwidth]{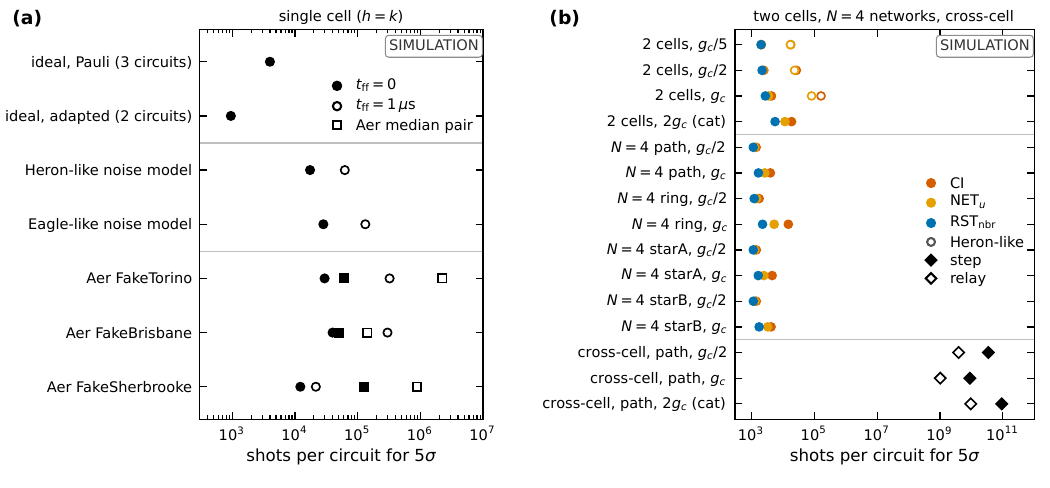}
\caption{\textbf{Shot budgets for a $5\sigma$ witness $W>0$} (simulations; $N_{5\sigma}=25\sum_s{\rm Var}_s/W^2$
per circuit, Aer rows from the observed standard error). Cases with $W\le0$ have no finite budget and are not
drawn.
(a) Single cell ($h=k$): ideal, \ensuremath{3987}\ shots with the Pauli estimator (3 circuits) and
\ensuremath{949}\ with the adapted estimator (2 circuits); exact noise models at $t_{\rm ff}=1\,\mu$s
(open): \ensuremath{6.24\times10^{4}}\ (Heron-like) and \ensuremath{1.33\times10^{5}}\ (Eagle-like); Aer fake backends (best pair
circles, median pair squares; $t_{\rm ff}=0$ filled, 1\,$\mu$s open). Over the \ensuremath{6}\ Aer
configurations at $t_{\rm ff}=1\,\mu$s the budget ranges from \ensuremath{10^{4}}\ to \ensuremath{10^{6}}\ shots;
this is an order of magnitude only, because the least significant mitigated $W$ lies
\ensuremath{1.5}\,$\sigma$ from zero.
(b) Two cells (five-CX ansatz) at $g/g_c=0.2$, 0.5, 1, 2 (cat), ideal (filled) and Heron-like noise (open), for
CI, NET$_u$ and RST$_{\rm nbr}$; $N=4$ networks (ideal) at $g_c/2$ and $g_c$; cross-cell feedback in the direction
without a bond containing $X_A$, path $N=4$ (single step $0\to1$: filled diamonds; relay $0\to1\to2\to3$: open), ideal,
with the variance of the full network observable. The cross-cell gain is tiny ($W=\ensuremath{2.0\times10^{-4}}\,h$ for
the step at $g_c$) and needs \ensuremath{8.9\times10^{9}}\ shots per circuit (relay: \ensuremath{1.0\times10^{9}}).}
\label{fig:S12_shots}\label{fig:S12}
\end{figure}

The budget for a $5\sigma$ witness is $N_{5\sigma}=25\sum_s{\rm Var}_s/W^2$ shots per circuit (settings $s$). For the Aer rows we use the observed standard error. In the ideal single cell (Figure~\ref{fig:S12}a) the Pauli estimator with three circuits needs \ensuremath{3987}\ shots per circuit, and the adapted estimator with two circuits needs \ensuremath{949}. The adapted estimator is biased under noise, so that it is used in the ideal case only. With the exact noise models at $t_{\rm ff}=1\,\mu$s the Pauli estimator needs \ensuremath{6.24\times10^{4}}\ (Heron-like) and \ensuremath{1.33\times10^{5}}\ (Eagle-like) shots. Over the \ensuremath{6}\ Aer configurations at $t_{\rm ff}=1\,\mu$s the budget ranges from \ensuremath{10^{4}}\ to \ensuremath{10^{6}}\ shots per circuit, as an order of magnitude only: the least significant mitigated $W$ lies only \ensuremath{1.5}\,$\sigma$ from zero.

Cross-cell feedback in the direction without a bond containing $X_A$ is very weak (ideal, path $N=4$, re-optimized Hotta family, variance of the full-network observable). Table~\ref{tab:S7} shows that it would need at least \ensuremath{1.0\times10^{9}}\ shots per circuit even without noise.

\begin{table}[h]
\centering
\caption{Ideal cross-cell feedback from $T$ in the cross-cell direction without a bond containing $X_A$ (path, $N=4$): gain $W$ (units of $h$) and $5\sigma$ shots per circuit, for a single step $0\to1$ and the relay $0\to1\to2\to3$. At $2g_c$: exact cat eigenstate.}
\label{tab:S7}
\begin{tabular}{lllll}
\toprule
$g$ & Step $W$ & Step shots & Relay $W$ & Relay shots\\
\midrule
$g_c/2$ & \ensuremath{9.5\times10^{-5}} & \ensuremath{3.5\times10^{10}} & \ensuremath{2.8\times10^{-4}} & \ensuremath{3.9\times10^{9}}\\
$g_c$ & \ensuremath{2.0\times10^{-4}} & \ensuremath{8.9\times10^{9}} & \ensuremath{5.9\times10^{-4}} & \ensuremath{1.0\times10^{9}}\\
$2g_c$ & \ensuremath{6.5\times10^{-5}} & \ensuremath{9.3\times10^{10}} & \ensuremath{2.0\times10^{-4}} & \ensuremath{9.5\times10^{9}}\\
\bottomrule
\end{tabular}
\end{table}

{}

\subsection{Coherent versus dissipative feedback on a circuit}

The conditional reset needs a second mid-circuit window. With the Heron-like $p_2=\ensuremath{0.004}$ and \ensuremath{1.2}\,\% record error the reset is never simultaneously positive and above the best rotation (\ensuremath{0/52}\ cases over $g$, schedule and $p_2$); it can exceed the rotation only where both give $W<0$. With perfect records and the same $p_2$ the gap between reset and rotation at $g_c/2$ is \ensuremath{+0.130}\,$h$ (concurrent) and \ensuremath{+0.0845}\,$h$ (sequential); the ideal two-cell gaps are \ensuremath{0.00606}\,$h$ at $g_c/2$ and \ensuremath{0.0196}\,$h$ at $g_c$. The record error at which the gap closes depends on which five-CX angle solution is compiled (same ideal state), so we quote ranges and regard them as indicative: \ensuremath{0.80}--\ensuremath{0.86}\,\% (concurrent) and \ensuremath{0.51}--\ensuremath{0.57}\,\% (sequential) at $g_c/2$, and \ensuremath{0.75}--\ensuremath{0.77}\,\% and \ensuremath{0.47}--\ensuremath{0.49}\,\% at $g_c$. A record-error threshold of this size lies below the assumed \ensuremath{1.2}\,\%. On one four-qubit line of FakeTorino ($g=g_c/2$, $t_{\rm ff}=1\,\mu$s, mitigated), the product state gives $W=\ensuremath{-0.0793}\pm\ensuremath{0.0035}$ (rotation) and $\ensuremath{-0.0648}\pm\ensuremath{0.0035}$ (reset), and the five-CX state $\ensuremath{-0.135}\pm\ensuremath{0.0036}$ and $\ensuremath{-0.0635}\pm\ensuremath{0.0035}$, in units of $h$. These verdicts hold for that line only.

\textit{Two cells and larger networks.} Noisy values for the true two-cell top state (five CX gates) are indicative for the same reason. For the Heron-like set, the best of rotation and reset is \ensuremath{0.025}\,$h$ at $g_c/10$ and \ensuremath{0.0063}\,$h$ at $g_c/2$ (range \ensuremath{0.0051}--\ensuremath{0.0159}\,$h$ over angle solutions). The value is never positive at $g\ge\ensuremath{0.4}\,h$ in either noise model, and the Eagle-like set is negative at every $g$ (\ensuremath{7/7}). Even with a noiseless preparation, for the path with $N=4$ and Heron-like noise the total $W$ falls from the ideal values \ensuremath{0.4018}, \ensuremath{0.4192}\ and \ensuremath{0.4386}\ (CI, NET, RST at $g_c/2$) to \ensuremath{+0.128}, \ensuremath{+0.142}\ and \ensuremath{-0.0624}, and from \ensuremath{0.2620}, \ensuremath{0.3139}\ and \ensuremath{0.3852}\ to \ensuremath{-0.0138}, \ensuremath{+0.0265}\ and \ensuremath{-0.139}\ at $g_c$ (units of $h$). The true multi-cell fully charged state is therefore not certifiable at these error rates.

\subsection{A batching artefact of the simulator}

\begin{figure}[!htbp]
\centering
\includegraphics[width=\textwidth]{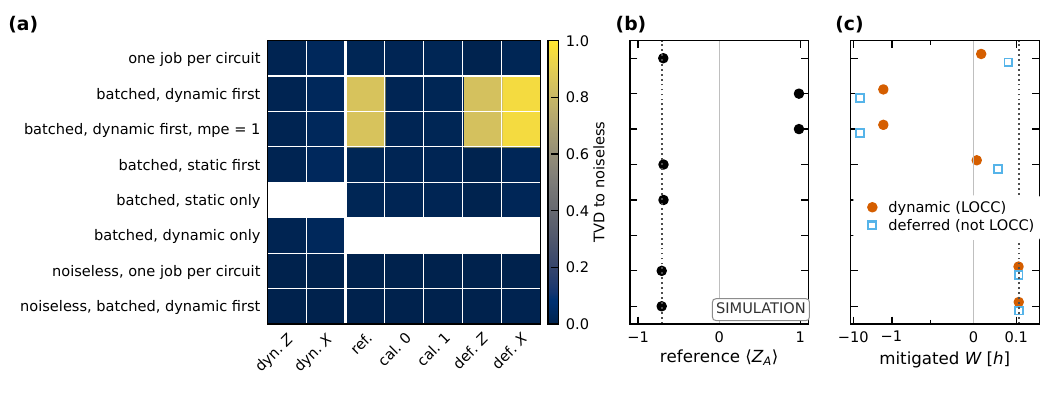}
\caption{\textbf{A batching artefact of the qiskit-aer simulator} (version 0.17.2, FakeTorino noise model, one
qubit pair, single-cell witness circuits; simulation). Circuits: dynamic $Z$ and $X$ settings (mid-circuit
measurement and feed-forward), reference circuit for $\langle Z_A\rangle$, two readout-calibration circuits, and
the deferred-measurement (not LOCC) $Z$ and $X$ circuits. Rows: submission as one job per circuit, or as one
batched job in the stated order (mpe: maximum number of parallel experiments).
(a) Total-variation distance of each circuit's output distribution to the noiseless one-job-per-circuit run.
(b) Reference $\langle Z_A\rangle$; dotted: exact value \ensuremath{-0.7071}.
(c) Mitigated $W$ of the dynamic (LOCC) and deferred (not LOCC) circuits; dotted: exact $W=E_B^{\max}$;
symmetric logarithmic axis.
When a dynamic circuit is the first circuit of a batch, every following static circuit is corrupted (reference
$\langle Z_A\rangle=\ensuremath{+0.983}$ instead of \ensuremath{-0.690}\ with one job per circuit), and the
mitigated $W$ becomes large and negative. All Aer results in this work were therefore run as one job per
circuit.}
\label{fig:S13_aer}\label{fig:S13}
\end{figure}

When dynamic and static circuits share one job in qiskit-aer 0.17.2 and a dynamic circuit comes first, every following static circuit is effectively executed as the identity (Figure~\ref{fig:S13}). The reference expectation value then becomes $\braket{Z_A}=\ensuremath{+0.983}$ instead of \ensuremath{-0.690}\ with one job per circuit (exact value \ensuremath{-0.7071}; FakeTorino noise model, \ensuremath{4\times10^{4}}\ shots per circuit). The total-variation distance of the static circuits from their correct distributions is \ensuremath{0.956}, and the mitigated $W$ becomes large and negative (deferred-measurement circuit: \ensuremath{-6.83}\,$h$). We report this as a property of the version used, under the conditions stated; the simulator raises no warning in this configuration. All Aer results in this work were therefore run as one job per circuit, with a noiseless total-variation check of every circuit.

{}

\subsection{Preparation ansatz}

\begin{figure}[!htbp]
\centering
\includegraphics[width=\textwidth]{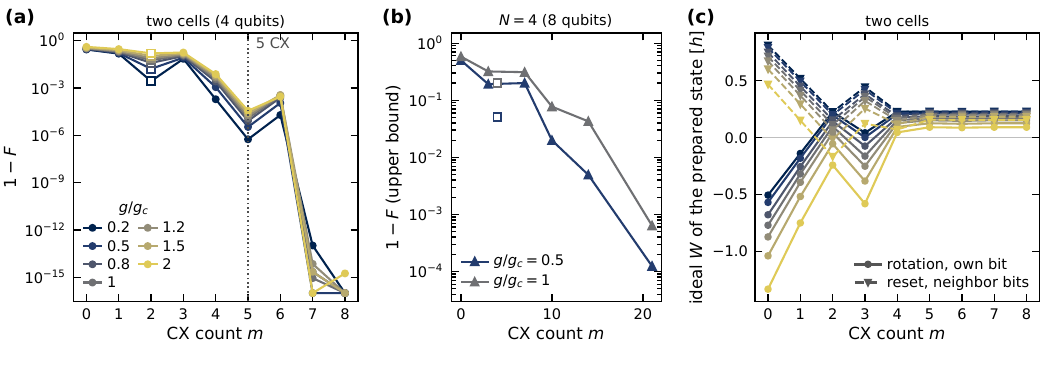}
\caption{\textbf{Preparing the fully charged state with few CX gates} (ideal circuits; $h=k=1$).
(a) Two cells (4 qubits): infidelity $1-F$ of the best ansatz with $m$ CX gates versus $m$ for $g/g_c=0.2$--2
(cat eigenstate above $g_c$); open squares: the product state $P$ at its CX count; dotted: the five-CX ansatz used
in the simulations of Figure~7, with $F=\ensuremath{0.9999966}$ ($g_c/2$), \ensuremath{0.9999878}\ ($g_c$) and
\ensuremath{0.9999642}\ ($2g_c$); seven CX gates prepare the state exactly ($1-F$ \ensuremath{<10^{-12}}). The product
state has $F=\ensuremath{0.9837}$ ($g_c/2$) and \ensuremath{0.9429}\ ($g_c$). Values below $10^{-16}$ are drawn
at $10^{-16}$.
(b) $N=4$ (8 qubits) at $g_c/2$ and $g_c$: unconverged multi-start optimum, so $1-F$ is an upper bound; with 21 CX
gates $F\ensuremath{\geq 0.9998}$ ($g_c/2$) and $F\ensuremath{\geq 0.999}$ ($g_c$). Open squares: product state.
(c) Ideal witness $W$ of the prepared two-cell state versus $m$, own-bit rotation (solid) and neighbor-bit reset
(dashed); colors as in (a).}
\label{fig:S14_prep}\label{fig:S14}
\end{figure}

The two-cell path is prepared with a real brick ansatz: $R_Y$ on every qubit, then $m$ blocks [CX, $R_Y$, $R_Y$] cycling through $(A_0,B_0)$, $(A_1,B_1)$, $(B_0,A_1)$. This is a line, which needs no SWAP gates on heavy-hex or square lattices. The fidelity $F=|\braket{T|\psi(\theta)}|^2$ is maximized for $m=0,\dots,8$ with L-BFGS-B from random restarts with a fixed seed (Figure~\ref{fig:S14}a). With five CX gates, $F=\ensuremath{0.9999966}$ ($g_c/2$), \ensuremath{0.9999878}\ ($g_c$) and \ensuremath{0.9999642}\ ($2g_c$, cat eigenstate); seven CX gates prepare the state exactly ($1-F$ \ensuremath{<10^{-12}}). The product state has $F=\ensuremath{0.9837}$ at $g_c/2$ and \ensuremath{0.9429}\ at $g_c$. For $N=4$ (8 qubits) the multi-start optimum with 21 CX gates is not converged, so that its fidelities are lower bounds: $F\ensuremath{\geq 0.9998}$ ($g_c/2$) and $F\ensuremath{\geq 0.999}$ ($g_c$).

{}

{}\begin{figure}[!htbp]
\centering
\includegraphics[width=\textwidth]{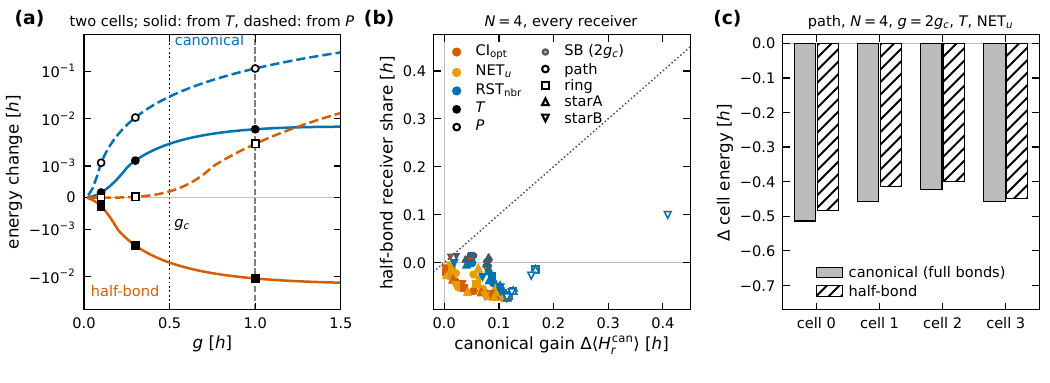}
\caption{\textbf{Per-cell energies depend on the partition of the bond energy} ($h=k=1$). Canonical receiver
energy $H_r^{\rm can}$ (local terms plus every bond touching the receiver) against the half-bond partition
(each bond split equally between its two cells).
(a) Two cells, bond protocol ($A_1$ measured, $B_0$ rotated): canonical gain $\Delta\langle H_B^{\rm can}\rangle$
(blue) and half-bond change of cell 0 (vermillion) versus $g$, from $T$ (solid) and $P$ (dashed); markers: values
of the two-cell analytic audit, Section~\ref{sec:S9-partition} (agreement to \ensuremath{3.4\times10^{-8}}\,$h$); symmetric logarithmic axis. From $T$
the half-bond change is negative while the canonical gain is positive at every scanned $g$ (\ensuremath{60/60}).
(b) $N=4$, four topologies, $g=g_c/2$, $g_c$ and $2g_c$: half-bond share versus canonical gain of every receiver
for CI$_{\rm opt}$, NET$_u$ and RST$_{\rm nbr}$ (SB at $2g_c$: finite-$N$ caveat of Figure~\ref{fig:S7_sdp}); dotted: equal shares. A positive canonical gain with a negative
half-bond share occurs for $T$, $P$ and SB alike (CI$_{\rm opt}$: \ensuremath{48/48}, \ensuremath{48/48},
\ensuremath{4/16}; NET$_u$: \ensuremath{48/48}, \ensuremath{47/48}, \ensuremath{4/16}; RST$_{\rm nbr}$: \ensuremath{44/48},
\ensuremath{47/48}, \ensuremath{4/16}): it is a property of the partition, not of the state. Both partitions
satisfy the same sum rules to \ifmmode\mbox{machine precision (\ensuremath{<10^{-13}})}\else machine precision (\ensuremath{<10^{-13}})\fi.
(c) Example, path $N=4$, $g=2g_c$, exact cat eigenstate, NET$_u$: change of each cell energy in the canonical
partition (grey; cell 0: \ensuremath{-0.5136}\,$h$) and the half-bond partition (hatched; \ensuremath{-0.4840}\,$h$).}
\label{fig:S15_partition}\label{fig:S15}
\end{figure}

Figure~\ref{fig:S15} belongs to the partition analysis of Section~\ref{sec:S9-partition} and is placed here to keep the figure numbering in document order.
{}\section{Relation to the feedback bound of Itoh, Masaki and Matsueda}
\label{sec:S11}

Ref.~\cite{Itoh2026} bounds the energy extractable by feedback for a pure state on a feedback system $S$, a measured system $A$ and an environment $E$, with a rank-one projective measurement on $A$, unitary feedback on $S$ and a fixed local Hamiltonian $H_S$:
\begin{equation}
E_{\rm ext}\le\frac{D(\rho_S\|\sigma_S)+I_{\rm QC}}{\beta_{\rm eff}}\le\frac{D(\rho_S\|\sigma_S)+E_{SA}}{\beta_{\rm eff}},
\label{eq:si-itoh}
\end{equation}
with $\sigma_S$ a thermal state with effective inverse temperature $\beta_{\rm eff}$ such that its entropy equals the entanglement of formation between $S$ and $A$ (the minimal average conditional entropy).

\textit{Scope.} The hypotheses of the bound do not cover $W^*$: $W^*$ is reached by a CPTP measure-and-prepare map, and $H_r^{\rm can}$ contains the couplings to the measured qubits. The only term of $H_r^{\rm can}$ that is local to $S=B_r$ is the field term $-hZ_B$. Raising it is the $H\to-H$ mirror of extracting $H_S'=+hZ_B$, and the bound applies to that task. We report a comparison, not a validation of $W^*$.

\textit{Computation.} We validate our implementation on the four-qubit example of Ref.~\cite{Itoh2026} (Figure~\ref{fig:S8}a, closed forms of their Supplemental Material). We then evaluate the bound on the fully charged network for $h=k=1$, $g/g_c=0.2$, 0.5 and 1, where the state is unique, $N\le4$, four topologies: \ensuremath{102}\ own-bit rows, \ensuremath{60}\ rows with two neighbor bits (the starB hub with three or more neighbors is skipped) and the isolated cell, in total \ensuremath{163}\ rows. We do not extend the comparison to $g>g_c$.

\textit{Results.}
\begin{itemize}
\item[(i)] \textit{Isolated cell.} The conditional states are pure, so $\beta_{\rm eff}=\infty$ and the bound equals the field ceiling, \ensuremath{0.292893}\,$h$. The field-term optimum reaches it, whereas $E_H=W^*=E_B^{\max}$ is lower by a ratio $E_H/B_{\rm Itoh}=\ensuremath{0.392}$.
\item[(ii)] \textit{Tightness for the field term} (Figure~\ref{fig:S8}b). The own-bit optimum of $-hZ_B$ saturates the bound to \ifmmode\mbox{machine precision (\ensuremath{<10^{-13}})}\else machine precision (\ensuremath{<10^{-13}})\fi. With two neighbor bits the ratio is at least \ensuremath{0.99990}\ (\ensuremath{9/60}\ rows are tight to $10^{-12}$, largest shortfall \ensuremath{1.03\times10^{-4}}). No row violates the bound (\ensuremath{0}\ of \ensuremath{163}).
\item[(iii)] \textit{Magnitudes for $W^*$} (Figure~\ref{fig:S8}c). For receivers whose measured set consists of all their $A$ neighbors (\ensuremath{96}\ rows), the bound lies above $W^*$ by a factor \ensuremath{2.57}--\ensuremath{5.11}. For the own-bit Hotta value, $E_H/B_{\rm Itoh}$ lies in \ensuremath{0.0787}--\ensuremath{0.386}, falling with $g$: \ensuremath{0.368}--\ensuremath{0.386}\ at $g_c/5$, \ensuremath{0.261}--\ensuremath{0.356}\ at $g_c/2$ and \ensuremath{0.0787}--\ensuremath{0.276}\ at $g_c$.
\end{itemize}

\textit{Reading.} The feedback bound concerns unitary feedback and a fixed local Hamiltonian. Applied to the receiver's local field term in the fully charged network it is essentially saturated. The optimum $W^*$, which also involves the bonds to the measured qubits and a non-unitary map, lies a factor \ensuremath{2.57}--\ensuremath{5.11}\ below it for the stated parameters. The bound and the coherent--dissipative gap of this work therefore address different objectives.

\clearpage

\end{document}